%% file: main.tex
\documentclass[11pt]{article}
\usepackage[margin=1in]{geometry}
\usepackage{amsmath,amssymb,amsthm,mathtools}
\usepackage{enumitem}
\usepackage{algorithm}
\usepackage{bbm}
\floatname{algorithm}{Protocol}
\usepackage[hidelinks]{hyperref}
\allowdisplaybreaks[2]
\usepackage{microtype}
\usepackage{url}
\usepackage{tikz}
\usetikzlibrary{arrows.meta,positioning,calc,fit}

\usepackage{refcount}

\newtheorem{theorem}{Theorem}
\newtheorem{lemma}{Lemma}[section]
\newtheorem{proposition}[lemma]{Proposition}
\newtheorem{corollary}[lemma]{Corollary}
\newtheorem{citedtheorem}[lemma]{Theorem} 
\theoremstyle{definition}
\newtheorem{definition}[lemma]{Definition}
\newtheorem{construction}[lemma]{Construction}
\theoremstyle{remark}
\newtheorem{remark}[lemma]{Remark}
\theoremstyle{plain}

\makeatletter
\newtheorem*{porrestatedinner}{\porRestatedName~\porRestatedNumber}
\newenvironment{restated}[4][]{%
	\def\porRestatedName{#2}%
	\def\porRestatedNumber{\ref{#3}}%
	\if\relax\detokenize{#1}\relax\begin{porrestatedinner}\else\begin{porrestatedinner}[#1]\fi
	\phantomsection\edef\@currentlabel{\getrefnumber{#3}}\label{#4}%
}{\end{porrestatedinner}}
\makeatother
\input{macros.tex}

\definecolor{icolor}{RGB}{255, 0, 255}
\definecolor{ncolor}{RGB}{255, 0, 0}

\title{Cryptographic Characterization of Randomness Certification}
\author{
	Ilya Merkulov\thanks{Email: \texttt{ilya.merkulov@weizmann.ac.il}}
	\quad and \quad
	Noam Avidan\thanks{Email: \texttt{noam.cohen-avidan@weizmann.ac.il}}
	\\
	\\
	\normalsize The Center for Quantum Science and Technology, \\
	\normalsize Weizmann Institute of Science, Rehovot, Israel
}
\date{\today}
\begin{document}
\maketitle

\begin{abstract}
	Certifying randomness from a single quantum device requires a computational assumption: a classical device with unbounded computation can fix its coins in advance and pass every test that an honest quantum device passes.
	Existing protocols each rely on a specific assumption, such as the hardness of learning with errors, a conjecture about random circuits, or an idealized oracle.
	We ask which cryptographic assumption is necessary and sufficient.
	We show that robust proofs of randomness, with a classical verifier that is efficient during the interaction but may take unbounded time to reach its decision, and with entropy certified against an eavesdropper entangled with the prover, exist if and only if post-quantum one-way puzzles exist.
	Together with the characterization of inefficiently verifiable quantum advantage by classically secure one-way puzzles, due to Morimae, Shirakawa and Yamakawa, this shows that the gap between certifying quantumness and certifying randomness is exactly the gap between classical and post-quantum security of one-way puzzles.

	For sufficiency, we introduce inefficient-verifier qubit tests, which abstract hidden-qubit CHSH tests, construct them from arbitrary post-quantum one-way puzzles using post-quantum interactive hashing, and compile every qubit test into a proof of randomness.
	For necessity, we turn every proof of randomness into a distributional one-way puzzle with one-bit solutions, and amplify it into a one-way puzzle with a black-box argument that holds against uniform adversaries, quantum circuits and quantum advice.
	As a consequence, post-quantum one-way functions suffice for certified randomness, and so do primitives that may exist even if one-way functions do not, such as pseudorandom states.
\end{abstract}

\clearpage
\tableofcontents
\clearpage

\section{Introduction}\label{sec:intro}
	Randomness is a fundamental resource in modern cryptography.
	Encryption schemes, digital signatures, authentication protocols and most other cryptographic primitives rely on fresh secret randomness for their security~\cite{Rol15,goldreich2001foundations,katz_lindell}.
	This randomness is not optional: an adversary can carry out any computation that has no random input, so without randomness there is nothing left to keep secret~\cite{GM84,DOPS04}.
	By Kerckhoffs's principle, a scheme should remain secure even when everything about it except its key is public~\cite{Ker83}, so its security rests entirely on the randomness from which the key is chosen.
	Generating trustworthy randomness is therefore a basic requirement of cryptographic security~\cite{STK22}.

	At a first glance, generating randomness may look like a statistical problem: produce bits that pass tests of randomness.
	For cryptography this is not enough.
	A public sequence can pass every standard statistical test~\cite{IRS+10} and still be perfectly predictable to anyone who holds a copy.
	What matters is that the output remains unpredictable given all the information available to an adversary.
	Classical processes cannot guarantee this by themselves.
	A deterministic algorithm only stretches a seed, and the output of a classical physical process is fixed by its initial conditions, which an adversary may know or influence.
	Classical randomness thus reflects a lack of knowledge, not a property of the process.

	Quantum mechanics offers a natural solution, because it is probabilistic in nature.
	The outcome of measuring a quantum system in superposition is not determined in advance, even by a complete description of the system; the theory specifies only its probability~\cite{epr35,Bel64}.
	Quantum measurements can therefore produce randomness whose unpredictability is guaranteed by physics.
	Moreover, such randomness can be certified: the violation of a Bell inequality~\cite{chsh69,BCP+14,Sca19,aspect2022nobel} by quantum correlations shows that the outcomes are unpredictable~\cite{PAM+10}, even to an adversary holding quantum side information~\cite{VV12,CY14,MS17,APVW16,AM16,Arnon-Friedman2018,AFRV19,kessler2020device,brown2021randomness,AF20}.

	Bell tests, however, require at least two devices that are prevented from communicating and whose inputs are chosen independently~\cite{scarani2019formalizing,hall2011,barrett2011,putz2014,putz2016mdl,scarani2019mdl}.
	This is demanding in practice and impossible when only one device is available (a single device has no one not to communicate with).
	Nonlocality is then out of reach, and without it nothing a single device does, quantum or otherwise, rules out a classical, deterministic explanation: any behavior it exhibits could equally come from a classical device whose outputs are fixed in advance.
	Physical assumptions, such as bounds on the device's energy or dimension, can exclude such explanations~\cite{VWC+17,VP19,RPPT25,hahn2026randomness,randomness_eat}; absent them, no observation of the device alone certifies randomness.
	Concretely, a computationally unbounded classical device can simulate an honest quantum device: it computes the distribution of the honest answers and samples from it with coins fixed in advance.
	It then passes every test that the honest device passes, while its outputs are fully predictable to anyone who knows its coins (Proposition~\ref{prop:unbounded-impossibility}).
	If we assume nothing about the device's physics, certifying randomness from a single device must therefore rest on the device being computationally bounded.

	This restriction suffices: a classical verifier can certify randomness produced by a single efficient quantum device, as shown by Brakerski, Christiano, Mahadev, Vazirani and Vidick~\cite{BCM+21}.
	Their protocol is a \poq{}: an efficient quantum prover convinces a classical verifier, over a classical channel, that it performed a task that no efficient classical prover can perform.
	Under the post-quantum hardness of learning with errors~\cite{regev09}, the same protocol certifies that the prover's answers contain entropy that no adversary holding quantum side information (even a computationally unbounded one) can predict.
	It has been followed by a large line of works~\cite{MVV22,BGKM+23,MA25,MA26cbi,brakerski2020simpler,liu2022depth}, including protocols based on random circuit sampling~\cite{AH23,BBF+26,aaronson2018talk}, random oracles~\cite{YZ24,KRT26,CKM+26,JMR26}, and statistically hiding commitments~\cite{MA26shbc}.
	Both approaches have been demonstrated experimentally, with randomness certified from nonlocality~\cite{PAM+10,BKG+18,LZL+18,experimental_randomness4,experimental_randomness3} and from bounded computation~\cite{LSN+25}, and proofs of quantumness and verification protocols have been run on current hardware~\cite{ZKML+23,stricker2022towards}.

	Whereas certification from Bell tests relies on a single physical assumption, no-signaling, the computational protocols above replace it with a pair of assumptions that only work together: the prover is computationally bounded, and some task is hard for every such prover.
	The first is common to all of them; the second is specific to each: a specific algebraic problem, such as learning with errors~\cite{regev09,BCM+21}, factoring~\cite{KCVY22} or isogeny-based group actions~\cite{AMR22}, a conjecture about random circuits~\cite{AH23,BBF+26}, an idealized random oracle~\cite{qrom_boneh,YZ24,CKM+26}, or a specific primitive~\cite{MA26shbc}.
	This raises a natural question:
	\begin{center}
		\emph{Which cryptographic assumption is necessary and sufficient for certified randomness?}
	\end{center}

	For quantum advantage, the analogous question was recently answered by Morimae, Shirakawa and Yamakawa~\cite{MSY25}.
	They consider \ivpoqs{}, in which the verifier is efficient during the interaction but may take unbounded time to reach its final decision.
	They show that these exist if and only if \csowpuzzs{} exist.
	A \owpuzz{}, introduced by Khurana and Tomer~\cite{KT24}, consists of an efficient quantum sampler, which outputs puzzle--solution pairs, and a possibly inefficient verification predicate.
	It is one-way if no efficient adversary, given the puzzle, can find a solution that the predicate accepts, and classically secure if this is required only of efficient classical adversaries.

	Certifying randomness is at least as hard as certifying quantumness.
	A classical device can fix its random coins in advance and share them with the adversary without changing its behavior, and its outputs are then fully predictable to the adversary.
	A protocol that certifies randomness must therefore reject every efficient classical device, so every \por{} is also a proof of quantumness (Proposition~\ref{prop:entropy-implies-poq}).
	With~\cite{MSY25}, it follows that \csowpuzzsshort{} are necessary for certified randomness, which hints that one-way puzzles are the right primitive.
	Their classical security, however, says nothing about the device itself, which is quantum.
	An efficient quantum device may simply invert a classically secure puzzle, as Shor's algorithm does for puzzles based on factoring~\cite{shor_1997}.\footnote{Assuming that factoring is still classically hard when you read this.}
	If no task is hard for the device, interacting with it is as if interacting with the unbounded deterministic device discussed above, which produces no randomness.
	\emph{One cannot expect certified randomness from classical hardness alone.}
	This suggests requiring the puzzle to be hard for quantum adversaries as well, that is, a \pqowpuzz{}.

	\subsection{Our results}\label{sec:intro-results}
	We show that post-quantum security is exactly the right assumption.

	\begin{restated}[Main result, informal]{Corollary}{cor:characterization}{cor:intro-main}
		\Ivpors{} exist if and only if \pqowpuzzs{} exist.
	\end{restated}

	Together with~\cite{MSY25}, Corollary~\ref{cor:characterization} shows that, with inefficient verification, the gap between certifying quantumness and certifying randomness is exactly the gap between classical and post-quantum security of one-way puzzles:
	\begin{equation*}
		\ivpoqshort\iff\csowpuzzshort~\text{\cite{MSY25}} \; ,
		\qquad
		\IVPoR\iff\pqowpuzzshort~\text{(Corollary~\ref{cor:characterization})} \; .
	\end{equation*}
	In particular, post-quantum one-way functions suffice for certified randomness, and so do several quantum primitives that may exist even if one-way functions do not (Section~\ref{sec:intro-consequences}).
	Efficiently verifiable proofs of randomness are known from structured assumptions~\cite{BCM+21,KCVY22,MA26cbi}, and we view our result as a step towards characterizing them (Section~\ref{sec:open}).

	The notions in Corollary~\ref{cor:characterization} are the following.
	In a \por{}, a classical verifier interacts over a classical channel with a single efficient quantum prover, which may be entangled with an eavesdropper, Eve.
	Soundness requires that whenever an efficient prover is accepted often enough, its answers are unpredictable to Eve, even after she learns the verifier's private coins.
	In an \ivpor{}, as in~\cite{MSY25}, the verifier is efficient during the interaction but may take unbounded time to reach its final decision.
	We consider \emph{robust} protocols, in which the honest prover is accepted noticeably more often than the level at which randomness is guaranteed, and the guaranteed randomness is noticeable (Definition~\ref{def:robust}).
	A \pqowpuzz{} is a one-way puzzle that no efficient quantum adversary can solve (Definition~\ref{def:puzzle}).
	Post-quantum one-way functions are a special case.

\begin{figure}[t]
		\centering
		\begin{tikzpicture}[
			box/.style={inner sep=4pt,align=center},
			imp/.style={-{Stealth[length=2.2mm]},thick},
			lab/.style={font=\scriptsize,align=center,fill=white,inner sep=1.5pt,midway,sloped},
		]
			\def\linkover#1#2{%
				\node[fit=(#1.north east)(#1.north west)(#1.south east)(#1.south west),inner sep=0pt] (#1-fit) {};
				\path let \p1=($(#1-fit.north east)-(#1-fit.south west)$) in
					node[inner sep=0pt] at (#1-fit.center) {\hyperref[#2]{\rule{0pt}{\y1}\hspace*{\x1}}};}
			\node[box] (qt)   at (5,1.5)    {\ivqtshort};
			\node[box] (por)  at (0,0)      {\IVPoR};
			\node[box] (pq)   at (10,0)     {\pqowpuzzshort};
			\node[box] (dist) at (5,-1.5)   {\DistOWPuzz};
			\node[box] (poq)  at (0.8,-3.2) {\IVPoQ};
			\node[box] (cs)   at (9.2,-3.2) {\CSOWPuzz};

			\draw[imp] (pq) to[bend right=12] node[lab] (l-qt) {Thm.~\ref*{thm:main}} (qt.east);
			\draw[imp] (qt.west) to[bend right=12] node[lab] (l-qtpor) {Thm.~\ref*{thm:qubit-por}} (por);
			\draw[imp] (por) to[bend right=12] node[lab] (l-rev) {Thm.~\ref*{thm:reverse}} (dist.west);
			\draw[imp] (dist.east) to[bend right=12] node[lab] (l-amp) {Thm.~\ref*{thm:amplification}} (pq);

			\draw[imp] (pq) -- node[lab] {by def.} (cs);
			\draw[imp] (por) -- node[lab] (l-def) {Def.~\ref*{def:por}} (poq);

			\linkover{l-qt}{thm:main}
			\linkover{l-qtpor}{thm:qubit-por}
			\linkover{l-rev}{thm:reverse}
			\linkover{l-amp}{thm:amplification}
			\linkover{l-def}{def:por}

			\draw[{Stealth[length=2.2mm]}-{Stealth[length=2.2mm]},thick] (poq) -- node[lab] {\cite{MSY25}} (cs);
		\end{tikzpicture}
		\caption{\footnotesize Relations between the notions studied in this paper. Each arrow is labeled by the result proving it. The cycle \pqowpuzzshort{}~$\Rightarrow$~\ivqtshort{}~$\Rightarrow$~\IVPoR{}~$\Rightarrow$~\DistOWPuzz{}~$\Rightarrow$~\pqowpuzzshort{} makes the four notions equivalent (Corollary~\ref{cor:characterization}). The equivalence \ivpoqshort{}~$\Leftrightarrow$~\csowpuzzshort{} is due to~\cite{MSY25}. PQ-OWPuzz: post-quantum one-way puzzle; CS-OWPuzz: classically secure one-way puzzle; DistOWPuzz: distributional one-way puzzle; IV-QT: inefficient-verifier qubit test; IV-PoR and IV-PoQ: inefficient-verifier proof of randomness and of quantumness.}
		\label{fig:relations}
	\end{figure}
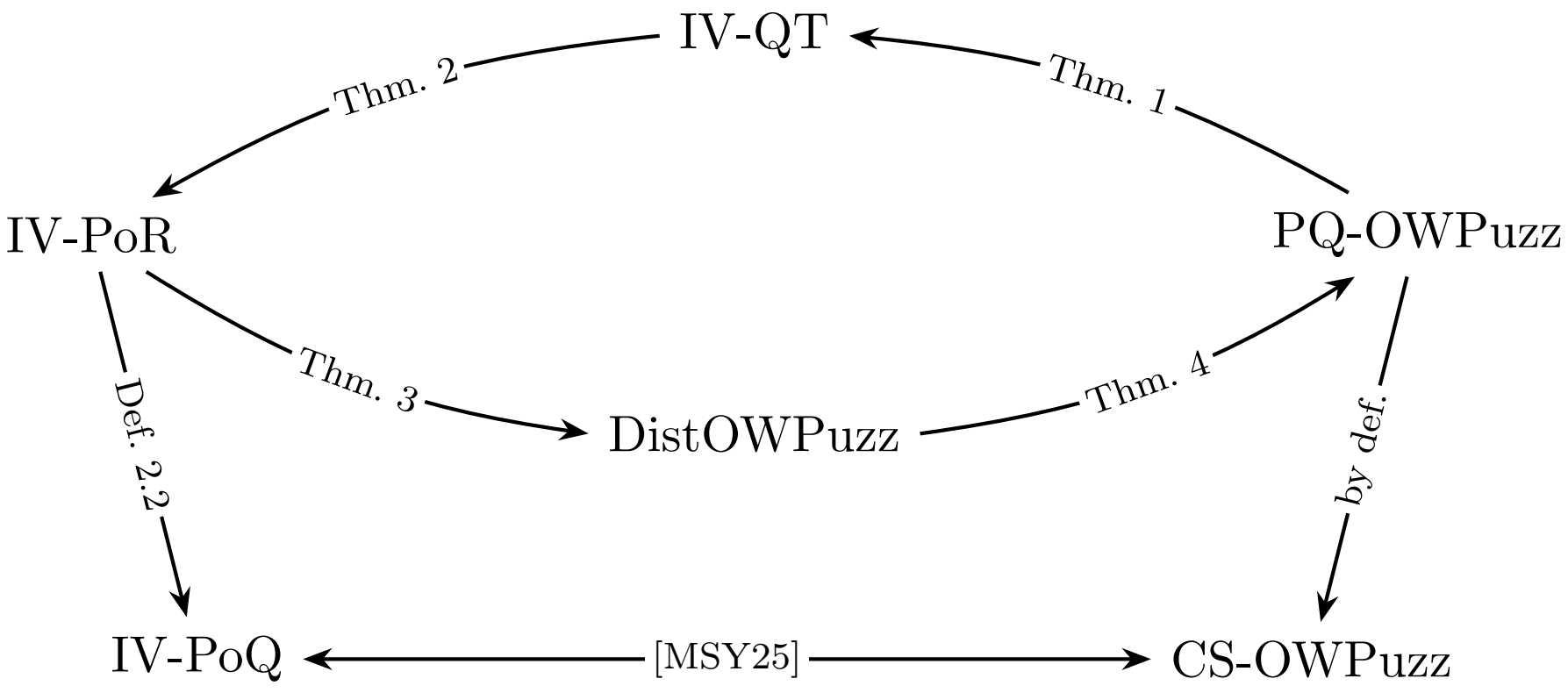

	We prove Corollary~\ref{cor:characterization} through the cycle of four implications in Figure~\ref{fig:relations}.
	Sufficiency goes through a new intermediate notion, a qubit test with an inefficient verifier, and necessity through a weak, distributional form of one-way puzzles.

	\paragraph{Sufficiency.}
	Several protocols that certify quantumness or randomness from a single device follow the same pattern~\cite{BGKM+23,MA26shbc}.
	The prover is made to prepare a qubit whose basis depends on a bit hidden from it, and the qubit is then tested in a round of the CHSH game~\cite{chsh69}.
	Hiding the bit from the prover plays the role that no-signaling plays in a Bell test.
	An \ivqt{} (Definition~\ref{def:qubit-test}) abstracts this pattern.
	The honest prover wins the CHSH round noticeably more often than the classical value $3/4$, and no efficient quantum algorithm can guess the hidden bit from the prover's state.

	\begin{theorem}[Qubit tests from one-way puzzles, informal]\label{thm:intro-qt}
		\Pqowpuzzs{} imply \ivqts{}.
	\end{theorem}

	The construction works for an arbitrary puzzle, whose solutions cannot be checked efficiently and whose puzzles may follow any distribution.
	Its security proof uses the recent post-quantum interactive hashing theorem of Chevalier, Holin and Vu~\cite{CHV26}.

	\begin{theorem}[Qubit tests certify randomness, informal]\label{thm:intro-qubit-por}
		Every \ivqt{} can be compiled into an \IVPoR{}.
	\end{theorem}

	The compiler is generic, and the randomness it certifies survives conditioning on acceptance.
	That hiding the bit certifies randomness is known from computational Bell inequalities~\cite{MA26cbi,MA26shbc}; Theorem~\ref{thm:qubit-por} gives a single-shot guarantee at every noticeable violation (Remark~\ref{rem:qt-prior}).

	\paragraph{Necessity.}
	A \dowpuzz{} (Definition~\ref{def:distpuzzle}) has no verification predicate.
	It only requires that no efficient algorithm, given a puzzle, samples a solution with approximately the right distribution.

	\begin{theorem}[Necessity of distributional one-wayness, informal]\label{thm:intro-reverse}
		Every \IVPoR{} yields a \dowpuzzshort{} with one-bit solutions.
	\end{theorem}

	Distributional one-wayness is a weak form of hardness, and the last step of the cycle amplifies it.
	Chung, Goldin and Gray~\cite{CGG24} prove this amplification against nonuniform quantum circuits without quantum advice, with a non-constructive argument.
	We give a black-box proof that also covers quantum advice and uniform adversaries.

	\begin{theorem}[Amplifying distributional puzzles, informal]\label{thm:intro-amplification}
		Every \dowpuzzshort{} implies a \pqowpuzzshort{}.
		This holds against \qpt{} adversaries with quantum advice, against nonuniform quantum circuits, and against uniform \qpt{} adversaries.
	\end{theorem}

	Theorems~\ref{thm:main}--\ref{thm:amplification} close the cycle of Figure~\ref{fig:relations}, which proves Corollary~\ref{cor:characterization}.
	They also show that \ivqts{} and \dowpuzzs{} exist under the same condition.

	\paragraph{Adversary models.}
	Our main model allows nonuniform quantum adversaries with quantum advice, and Eve may be arbitrarily entangled with the prover.
	The characterization also holds against nonuniform quantum circuits and against uniform adversaries (Remark~\ref{rem:other-models}).
	By contrast, the characterization of~\cite{MSY25} is stated for uniform adversaries, and its puzzles are weak, because the amplification of \csowpuzzsshort{} is not known; ours are strong, with negligible inversion probability.

	\subsection{Consequences}\label{sec:intro-consequences}
	Combined with known results on one-way puzzles, Corollary~\ref{cor:characterization} gives the following.\footnote{The implications quoted in this section are stated in the cited works under their own adversary conventions, which do not always include quantum advice.}
	\begin{itemize}[leftmargin=*,itemsep=2pt]
		\item \emph{One-way functions suffice.}
		A \pqowf{} gives a \pqowpuzzshort{}, and hence an \IVPoR{} (Corollary~\ref{cor:owf}).
		Previous protocols in the standard model relied on trapdoor claw-free functions~\cite{BCM+21,MVV22}, on conjectures about random circuit sampling~\cite{AH23,BBF+26}, or on post-quantum statistically hiding commitments~\cite{MA26shbc}.
		The last are known from post-quantum one-way permutations, since the commitment of~\cite{NOVY98} is then binding against quantum senders~\cite{DLM+26,CWX26}~\cite[Corollary~1.2]{CHV26}.
		They are not known from arbitrary one-way functions: the classical construction from any one-way function~\cite{shbc_from_owf} is not known to be binding against quantum senders.
		This answers, for inefficient verifiers, a question left open in~\cite{MA26shbc} (Section~\ref{sec:intro-related}).

		\item \emph{Below one-way functions.}
		One-way puzzles are implied by pseudorandom states and one-way state generators with pure outputs~\cite{JLS18,MY22a,MY22b,KT24}, by commitments and key exchange with classical communication~\cite{GMMY24}, and by public-key quantum money mini-schemes~\cite[Corollary~1.1]{KT24b}, and hence by quantum lightning~\cite{Zha19}, so each of these yields an \IVPoR{}.
		Zhandry~\cite{Zha19} observed that quantum lightning itself yields publicly verifiable randomness, though with a guarantee that follows from the uniqueness of bolts rather than one against an entangled eavesdropper.
		One-way puzzles exist relative to oracles under which one-way functions do not~\cite{Kre21,KQST23,KQT25}, so certified randomness may not require classical one-wayness at all.

		\item \emph{Equivalent formulations.}
		One-way puzzles are equivalent to state puzzles~\cite{KT24b}, to nonuniform QEFID pairs~\cite{CGG24}, and to the average-case hardness of a meta-complexity problem~\cite{CGGH25}, so each of these is equivalent to the existence of an \IVPoR{}.

		\item \emph{Necessary conditions.}
		An \IVPoR{} implies EFI pairs, and hence quantum bit commitments and quantum multiparty computation~\cite{KT24,BCQ23}.
		It cannot exist if $\mathsf{BQP}=\mathsf{PP}$~\cite{GMMY24}.

		\item \emph{Quantum advantage assumptions.}
		Assumptions such as the average-case $\#\mathsf{P}$-hardness of computing output probabilities of random circuits limit only classical computation, and together with $\mathsf{P}^{\#\mathsf{P}}\not\subseteq\mathsf{ioBPP}^{\mathsf{NP}}$ they give \ivpoqsshort{}~\cite[Theorems~1.3 and~1.4]{MSY25}.
		By Corollary~\ref{cor:characterization}, whether they also give certified randomness is the question of whether they give \pqowpuzzs{}, which~\cite{MSY25} leaves open.
		Khurana and Tomer~\cite{KT24b} construct \pqowpuzzs{} from such assumptions together with $\mathsf{P}^{\#\mathsf{P}}\not\subseteq(\mathsf{io})\mathsf{BQP}/\mathsf{qpoly}$, which therefore yield an \IVPoR{}.
	\end{itemize}

	\subsection{Related work}\label{sec:intro-related}

	\paragraph{Characterizations of quantum advantage.}
	Our work is modeled on~\cite{MSY25}, and Section~\ref{sec:msy-comparison} compares the two characterizations in detail.
	Tomer and Zhandry~\cite{TZ25} consider an \ivpoqshort{} whose classical soundness follows, by a black-box reduction, from a falsifiable assumption that is hard for quantum algorithms with quantum advice.
	They show that such a protocol implies \pqowpuzzs{}, through a next-message distributional puzzle: for a random $j$, the first $j-1$ messages of the honest interaction are the puzzle and the $j$-th message is the solution.
	There, the quantum security of the puzzle comes from the assumed reduction.
	Here it comes from the protocol itself, through the entropy condition and the threshold prover.
	Their theorem does not seem to imply Theorem~\ref{thm:reverse}.
	Our security condition involves a non-communicating Eve and is not a single-adversary falsifiable game, and folding Eve into the prover makes the game easy for the honest prover.
	Hhan, Morimae, Okinaka and Yamakawa~\cite{HMOY25} show that inefficient-verifier proofs of quantum memory imply \pqowpuzzs{} secure against \qpt{} adversaries with quantum advice.
	By Corollary~\ref{cor:characterization}, such proofs therefore also yield an \IVPoR{}.
	Kaleoglu et al.~\cite{kaleoglu2026equivalence} relate certified randomness to classically verifiable position verification: in the quantum random oracle model, certified randomness protocols of certain forms compile into position verification, and position verification implies a weak form of certified randomness.

	\paragraph{Randomness without side information.}
	Cavalar, Goldin, Gray, Hiroka, Hsieh and Morimae~\cite{CGGHHM25} show that certified randomness with an inefficient verifier exists without any assumption, even with a classical prover, under a weaker security notion.
	In their notion the prover sends a single message, security holds against uniform \qpt{} adversaries, and the output of an accepted adversary must have high min-entropy on its own, with no side information.
	Definition~\ref{def:por} instead measures entropy relative to Eve, who may share the prover's initial state.
	Against such an Eve a classical prover certifies nothing, since Eve may hold its coins, and Theorem~\ref{thm:reverse} shows that \pqowpuzzs{} are necessary.

	\paragraph{Hardness amplification.}
	Canetti, Halevi and Steiner~\cite{CHS05} extended direct-product amplification from one-way functions to weakly verifiable puzzles, whose generator can check solutions, and gave a counterexample, with solutions of unbounded length, for puzzles that are not weakly verifiable.
	Kondapaneni, Lu, Tyner and Wichs~\cite{KLTW26} give counterexamples to direct-product amplification for efficiently sampled, inefficiently verified puzzles with solutions of polynomially bounded length.
	In their examples one copy is hard with probability $1/2$, but many independent copies can all be solved with probability close to $1/2$.
	This does not affect Theorem~\ref{thm:amplification} or~\cite{CGG24}, since neither amplifies a weak search puzzle by repetition.
	Both start from \emph{distributional} one-wayness and go through KL-hardness and pseudoentropy, and the verification predicate of the resulting puzzle is new, not a conjunction of copies of an old one.
	It also indicates that amplifying inefficient-verifier protocols, such as proofs of randomness, by repetition requires care.

	\paragraph{Computational Bell tests and qubit certification.}
	\cite{BGKM+23} showed that a class of simple tests of quantumness also certifies a qubit, and bounded the winning probability of every efficient quantum prover in these tests.
	A special case is the proof of quantumness of~\cite{KCVY22}, in which every efficient classical prover that always passes the preimage test wins the CHSH test with probability at most $3/4+\negl(\porSecurityParameter)$, while an honest quantum prover wins it with probability at least $0.85$.
	The framework of computational Bell inequalities~\cite{MA26cbi} treats a virtual input hidden from the prover as a Bell setting, with hiding in place of no-signaling.
	Beyond CHSH, every nonlocal game can be compiled into a single-prover protocol~\cite{KLVY23,BKM+24}.
	For the compiler of~\cite{KLVY23}, efficient quantum provers cannot exceed the Tsirelson bound of CHSH~\cite{NZ23} or the quantum value of XOR games~\cite{BVBDMS25}, and the quantum commuting-operator value of a two-player game bounds the quantum value of its compiled version~\cite{KMPSW25}.
	\cite{MA26shbc} distinguishes classical virtual-input hiding, which gives proofs of quantumness, from quantum virtual-input hiding, which gives certified randomness.
	Definition~\ref{def:qubit-test} abstracts the second notion.
	Efficient verification of qubits requires structure similar to key agreement in some regimes~\cite{BS26}.

	\paragraph{Statistically hiding commitments.}
	Merkulov and Arnon~\cite{MA26shbc} certify randomness from post-quantum statistically hiding bit commitments (PQ-SHBC), with binding required only in a weak, double-opening sense.
	Such commitments imply post-quantum one-way functions (Proposition~\ref{prop:shbc-owf}), so Corollary~\ref{cor:characterization} subsumes the existence result of~\cite{MA26shbc} for inefficient verifiers, and answers a question left open there: arbitrary post-quantum one-way functions suffice.
	The protocol-level results of~\cite{MA26shbc} are not superseded.
	Instantiated with trapdoor claw-free functions, its verifier is efficient, and it certifies a constant amount of von Neumann entropy per round, hence smooth min-entropy linear in the number of rounds through entropy accumulation.
	Our construction follows its computational CHSH approach for the hidden qubit; Remark~\ref{rem:qt-prior} compares the two soundness analyses.
	Conversely, no construction of PQ-SHBC from arbitrary post-quantum one-way functions is known, and one-way puzzles exist relative to oracles without one-way functions~\cite{KQST23,KQT25}, so the assumption of~\cite{MA26shbc} is plausibly strictly stronger than ours.

	\subsection{Technical overview}\label{sec:intro-overview}
	We now sketch the proofs of Theorems~\ref{thm:main}--\ref{thm:amplification}.
	We first state the two central definitions more precisely.

	\paragraph{Proofs of randomness.}
	A proof of randomness (Definition~\ref{def:por}) is an interaction over a classical channel between a \qpt{} prover and a \ppt{} online verifier.
	After the interaction, an offline verifier, which sees the transcript $\porTranscript$ and the verifier's private random tape $\porVerifierRandomTape$, accepts or rejects.
	The prover's initial state may be entangled with a register $\porSideInformation$ held by an eavesdropper, Eve, who does not communicate with the prover during the protocol.
	Soundness requires that any efficient prover that is accepted often enough generates randomness.
	Formally, there is a threshold $\porCompletenessThreshold$ such that if an efficient prover is accepted with probability at least $\porCompletenessThreshold$, then its transcript $\porTranscript$ satisfies
	\begin{equation*}
		\porMinEntropy(\porTranscript\mid\porSideInformation\porVerifierRandomTape)\geq\porEntropyThreshold>0 \; .
	\end{equation*}
	The conditional min-entropy $\porMinEntropy(\porTranscript\mid\porSideInformation\porVerifierRandomTape)$ measures how unlikely Eve, represented by the register $\porSideInformation$, is to guess $\porTranscript$ correctly, even after learning the verifier's private coins $\porVerifierRandomTape$; the higher it is, the worse her best guess~\cite{KRS09}.
	We also require soundness against classical provers, so that every proof of randomness is a proof of quantumness.
	In an \ivpor{} the offline verifier is unbounded; in an \evpor{} it is efficient.
	Our characterization concerns \emph{robust} protocols (Definition~\ref{def:robust}).
	In these, the honest prover is accepted with probability at least $\porCompletenessThreshold+\porCompletenessSlack$, and both the slack $\porCompletenessSlack$ and the entropy threshold $\porEntropyThreshold$ are at least inverse polynomial.
	Robustness holds whenever entropy is guaranteed at an acceptance threshold that the honest prover exceeds by an inverse polynomial (Remark~\ref{rem:robust-slack}).
	It is used in the necessity direction, where a cheating prover imitates the honest one only up to inverse-polynomial errors.

	\paragraph{Qubit tests.}
	In an \ivqtshort{} (Definition~\ref{def:qubit-test}), the prover prepares a qubit whose basis is determined by a bit $\porVirtualInput$, the \emph{virtual input}, which is hidden from the prover.
	A final CHSH round tests the qubit.
	The verifier sends a uniform challenge bit $\porCHSHChallenge$, the prover answers with a bit $\porOutputBit$, and the round is won if $\porOutputBit\oplus\porVirtualOutput=\porVirtualInput\porCHSHChallenge$.
	After the interaction, the offline verifier computes the virtual input $\porVirtualInput$ and the \emph{virtual output} $\porVirtualOutput$ from its private coins and from the part of the transcript that precedes the CHSH round, so that neither depends on the challenge or the answer, and then checks whether the round is won.
	In a Bell test, no-signaling is enforced by spatial separation; here, hiding $\porVirtualInput$ takes its place~\cite{MA26cbi}.
	The offline verifier also computes a bit $\CE$, the \emph{continuation event}, which indicates whether the prefix succeeded in preparing the hidden qubit; only executions with $\CE=1$ count towards the test.
	How $\CE$ is decided depends on the protocol, and the prover is not told its value.
	Completeness requires an inverse-polynomial CHSH violation on continuing executions:
	\begin{equation*}
		\Pr[\CE=1,\ \win=1]-\frac34\Pr[\CE=1]\geq\frac{1}{\poly(\porSecurityParameter)} \; ,
	\end{equation*}
	where $3/4$ is the classical value of the CHSH game.
	Soundness, called \emph{virtual-input hiding}, requires that no efficient quantum predictor, acting on the prover's state before the final round, guesses $\porVirtualInput$ on continuing executions with more than negligible advantage.

	\paragraph{From one-way puzzles to qubit tests (Theorem~\ref{thm:main}).}
	We show that every \pqowpuzzshort{} yields an \ivqtshort{} (Theorem~\ref{thm:main}).
	Morimae and Yamakawa~\cite{MY24} construct \ivpoqsshort{} from classically secure one-way functions, and~\cite{MA26shbc} upgrades a commitment-based variant of their protocol to certified randomness.
	Starting from a \pqowpuzzshort{} instead raises three difficulties.
	First, solutions cannot be checked efficiently, neither by the verifier during the interaction nor by a security reduction.
	Second, the distribution of puzzles is arbitrary: it need not be uniform or regular, and the probability of a given puzzle cannot be estimated efficiently.
	Third, the sufficiency proof of~\cite{MSY25} does not transfer: it goes through a dichotomy whose first branch is empty against quantum adversaries (Section~\ref{sec:msy-comparison}).
	We therefore construct a qubit test directly from the puzzle (Protocol~\ref{protocol:por}).

	The prover runs the puzzle sampler coherently and prepares $\sum_{\porSampleOutcome}\porAmplitude_\porSampleOutcome\ket{\porSampleOutcome}$.
	Here $\porSampleOutcome$ contains the puzzle $\porPuzzle(\porSampleOutcome)$, its solution and the sampler's workspace.
	The verifier guesses the scales of the puzzle probability and of the outcome probability $\porAmplitude_\porSampleOutcome^2$, among polynomially many powers of two, and sends a random hash of the puzzle to a matching number of bits.
	The parties run interactive hashing~\cite{OVY93,NOV06} on the hashed puzzle, which the prover holds in superposition.
	Running interactive hashing coherently in this way goes back to Morimae and Yamakawa~\cite{MY23}, who used it to obtain proofs of quantumness from trapdoor permutations.
	This leaves a superposition over the outcomes whose hashed puzzle is one of two values $\porHashedPuzzle_0,\porHashedPuzzle_1$ fixed by the transcript.
	A second hash, of the whole outcome, is measured by the prover and isolates one outcome on each side.
	Ideally, the state becomes proportional to $\porAmplitude_{\porSampleOutcome_0}\ket{\porSampleOutcome_0}+\porAmplitude_{\porSampleOutcome_1}\ket{\porSampleOutcome_1}$.
	The prover encodes this superposition into a hidden qubit, as in~\cite{BGKM+23,MA26shbc}.
	Given random strings $r_0,r_1$, it computes $r_b\cdot\porSampleOutcome_b$ on branch $b$ into a fresh qubit, and measures the $\porSampleOutcome$ register in the Hadamard basis.
	If $\porVirtualInput=(r_0\cdot\porSampleOutcome_0)\oplus(r_1\cdot\porSampleOutcome_1)$ is $0$, the qubit is left in a computational-basis state.
	Otherwise it is left in a superposition of both basis states, with nearly balanced amplitudes and a relative phase known to the offline verifier.
	A final CHSH round tests the qubit.

	All checks are made by the offline verifier, which computes the exact probabilities and amplitudes of the sampler.
	It decides after the interaction whether the isolation succeeded, which defines $\CE$, and computes $\porVirtualInput$ and $\porVirtualOutput$, including the relative sign of the two amplitudes.
	The honest prover never needs to know whether its execution continues.
	With inverse-polynomial probability the verifier's guesses are right and the isolation succeeds (Lemma~\ref{lem:iso}).
	On continuing executions the honest prover then wins the CHSH round with probability at least $0.82$, compared with the classical value $0.75$.

	Soundness is virtual-input hiding (Lemma~\ref{lem:hiding}).
	A predictor for $\porVirtualInput$ predicts the inner product of $\porSampleOutcome_0\concat\porSampleOutcome_1$ with the uniform string $r_0\concat r_1$.
	Quantum Goldreich--Levin decoding~\cite{AC02,KK12} turns it into an algorithm that outputs both $\porSampleOutcome_0$ and $\porSampleOutcome_1$ from a single copy of the prover's state.
	This algorithm is a cheating sender in the interactive hashing protocol, which opens both of its outputs $\porHashedPuzzle_0$ and $\porHashedPuzzle_1$.
	The witnesses belong to a relation $\porHardRelation$ that consists of outcomes with a valid solution and the guessed probability scales.
	Binding of interactive hashing turns such a sender into an algorithm that, given a uniformly random hash value, finds a witness for it in $\porHardRelation$.
	Classically this follows by rewinding~\cite{NOV06}, which is not available against quantum senders~\cite{ARU14}.
	We use the recent post-quantum interactive hashing theorem of Chevalier, Holin and Vu~\cite{CHV26}, which applies to an arbitrary relation and needs no membership test for it.
	This is essential here, because membership in $\porHardRelation$ involves the inefficient predicate $\Ver$ and the probabilities of the sampler.
	Finally, inverting $\porHardRelation$ on uniform hash values inverts the original puzzle (Lemma~\ref{lem:relation}).
	Puzzles in the guessed bucket have probability at least half of what a uniform challenge assigns to their hash value, so an inverter for uniform challenges inverts real puzzles up to a factor of two.
	The hash of a sampled puzzle need not be close to uniform.
	The construction uses the circuit of the sampler, and not only black-box access to it.

	\paragraph{From qubit tests to certified randomness (Theorem~\ref{thm:qubit-por}).}
	We show that every \ivqtshort{} can be compiled into an \IVPoR{} (Theorem~\ref{thm:qubit-por}).
	For a prover in an \ivqtshort{}, let
	\begin{equation*}
		\porWeightedViolation=\Pr[\CE=1,\ \win=1]-\frac34\Pr[\CE=1]
	\end{equation*}
	be its weighted CHSH violation.
	Let $\porGuessingError$ be Eve's error in guessing the final answer $\porOutputBit$, given the earlier transcript and the verifier's coins.
	Lemma~\ref{lem:entropy} shows that $2\porWeightedViolation\leq\sqrt{2\porGuessingError}+\negl(\porSecurityParameter)$ for every efficient prover.
	The argument is a computational version of the monogamy of CHSH correlations.
	Suppose that Eve guesses the answer to the challenge $\porCHSHChallenge=0$ well.
	Then measuring the prover's observable for this challenge barely disturbs the prover's state, because Eve's observable commutes with it and is strongly correlated with it.
	An efficient predictor can therefore measure the prover's observables for both challenges in sequence.
	When both answers are correct, their XOR equals $\porVirtualInput$.
	A violation $\porWeightedViolation$ makes both answers correct often enough to contradict virtual-input hiding.
	To obtain an \IVPoR{}, the offline verifier accepts unconditionally with probability $1/2$, using a private flag.
	Otherwise it accepts if $\win=1$ on continuing executions, and with probability $3/4$ on the others.
	The acceptance probability is then $7/8+\porWeightedViolation/2$, affine in the violation, and the flag ensures that the entropy survives conditioning on acceptance.
	The compiler uses only virtual-input hiding, and the entropy bound holds even if Eve is given the transcript before the final answer.
	Computational Bell inequalities~\cite{MA26cbi,MA26shbc} obtain certified randomness from virtual-input hiding through per-round entropy bounds and entropy accumulation~\cite{dupuis_2019,metger2022generalised,reyni_eat,eat_marginal}; Lemma~\ref{lem:entropy} instead bounds the guessing probability of a single execution directly (Remark~\ref{rem:qt-prior}).
	Composing Theorems~\ref{thm:main} and~\ref{thm:qubit-por} gives an \IVPoR{} from any \pqowpuzzshort{}, with explicit inverse-polynomial parameters (Remark~\ref{rem:composed}).

	\paragraph{From certified randomness to distributional puzzles (Theorem~\ref{thm:reverse}).}
	We show that every \IVPoR{} yields a \dowpuzzshort{} with one-bit solutions (Theorem~\ref{thm:reverse}).
	A \dowpuzzshort{} is a sampler of pairs $(\porSolution,\porPuzzle)$ with no verification predicate.
	Its security requires that, for a fixed polynomial $p$, no efficient algorithm given $\porPuzzle$ outputs $\porSolution'$ such that $(\porSolution',\porPuzzle)$ is within total variation distance $1/p$ of $(\porSolution,\porPuzzle)$.
	We adapt an idea that goes back to Ostrovsky~\cite{Ost91} and underlies the necessity proof of~\cite{MSY25}: an algorithm that samples the next prover message given a transcript prefix lets a cheating prover imitate the honest one.
	Our puzzle is a uniformly random position $i$ among the honest prover's bits, together with the public transcript before it.
	The solution is the honest prover's $i$-th bit (Construction~\ref{con:nextbit}).
	An algorithm that samples this bit with the right conditional distribution lets a cheating prover imitate the honest one bit by bit, and be accepted almost as often.
	In~\cite{MSY25}, the corresponding cheating prover is classical, which contradicts soundness against classical provers.
	Here the cheating prover is quantum, and this alone contradicts nothing.
	Its coins, possibly quantum, are unknown to Eve, and its transcript may well contain entropy.
	We therefore make the prover's randomness available to Eve (Construction~\ref{con:threshold}).
	Before the interaction, the prover draws a uniform threshold for every position, from a fine grid, and Eve receives a copy.
	At each position, the prover estimates from polynomially many runs of the inverter the probability that the next bit is $1$, and sends $1$ if and only if its threshold lies below the estimate.
	The verifier does not see the thresholds, so the transcript looks nearly honest to it, and the prover is accepted almost as often as the honest one.
	Eve holds the thresholds and is given the verifier's coins, so she can predict every bit, except when a threshold falls close to the estimated probability, which is unlikely.
	Both losses are inverse polynomial, and robustness absorbs them.
	The slack $\porCompletenessSlack$ covers the loss in acceptance, and the entropy threshold $\porEntropyThreshold$ exceeds Eve's error.
	One-bit solutions make each step a Bernoulli sample, which a single threshold determines.

	\paragraph{Amplification (Theorem~\ref{thm:amplification}).}
	We show that every \dowpuzzshort{} implies a \pqowpuzzshort{} (Theorem~\ref{thm:amplification}).
	The puzzle of Theorem~\ref{thm:reverse} is only distributionally hard, with inverse-polynomial distance.
	We amplify it using the uniform characterization of pseudoentropy of Vadhan and Zheng~\cite{VZ12}.
	An arbitrary \dowpuzzshort{} is first reduced to one with one-bit solutions (Lemma~\ref{lem:amp-next-bit}).
	The new puzzle asks for a uniformly random bit of an encoding of the solution, given the original puzzle and the preceding bits.
	An algorithm that samples each bit correctly can be run bit by bit to sample the whole solution, and a hybrid argument loses only a polynomial factor in distance.
	By Pinsker's inequality, distributional hardness of the bit gives KL-hardness for sampling.
	That is, the output of every efficient sampler, given the puzzle, has inverse-polynomial KL divergence from the true bit.
	By the binary case of~\cite[Theorem~3.21]{VZ12}, which we prove for quantum algorithms (Lemma~\ref{lem:pseudoentropy}), KL-hardness gives conditional pseudoentropy.
	That is, given the puzzle, the bit is indistinguishable from a bit with inverse-polynomially more Shannon entropy.
	For a bit the conditional law given the puzzle is described by a single score, the log odds of the bit being $1$.
	The proof of Lemma~\ref{lem:pseudoentropy} starts from a fair coin and repeatedly moves this score towards zero, which raises entropy, and adds a correction learned from the test, which lowers the KL divergence to the true bit (Appendix~\ref{app:pseudoentropy}).
	The value of a quantum test cannot be computed by fixing its coins, so the correction is estimated from independent runs of the test on classical inputs.
	Repetition then converts the entropy gap into a gap between statistical and computational distance from uniform.
	The solutions of many independent copies, hashed to the right length, are statistically far from uniform but computationally indistinguishable from uniform.
	A one-way puzzle encodes a random key in the choice between these two distributions, coordinate by coordinate.
	The right length depends on the unknown conditional entropy, so the construction tries every level of a polynomial-size grid, and the inefficient verifier checks only the levels at which decoding is correct.
	The pseudoentropy witness may depend on the test, so a separate test for each level would give a separate witness.
	Instead, a single test (Lemma~\ref{lem:amp-hybrid}) picks a random level and a random hybrid position, and its advantage against every witness is at least the square of the inverter's advantage at the good level, divided by a polynomial.
	Every step uses the adversary as a black box, through polynomially many independent runs.
	The proof therefore holds for uniform adversaries, for circuits and, with polynomially many copies of the advice, for quantum advice.

	\subsection{Organization}\label{sec:intro-organization}
	Section~\ref{sec:defs} defines proofs of quantumness and of randomness, qubit tests and one-way puzzles, and collects the tools we use.
	Section~\ref{sec:results} states the main results formally.
	Section~\ref{sec:construction} constructs a qubit test from a \pqowpuzzshort{} (Theorem~\ref{thm:main}).
	Section~\ref{sec:qubit-tests} turns every qubit test into an \IVPoR{} (Theorem~\ref{thm:qubit-por}).
	Section~\ref{sec:necessity} proves the converse.
	Section~\ref{sec:reverse} constructs a one-bit \dowpuzzshort{} from an \IVPoR{} (Theorem~\ref{thm:reverse}), and Section~\ref{sec:amplification} amplifies it to a \pqowpuzzshort{} (Theorem~\ref{thm:amplification}).
	Section~\ref{sec:discussion} derives the instantiations from one-way functions and statistically hiding commitments, compares our characterization with that of~\cite{MSY25}, discusses inefficient verification, and lists open questions.
	Appendix~\ref{app:pseudoentropy} proves the binary case of the pseudoentropy theorem of~\cite{VZ12} for quantum algorithms.
	Appendix~\ref{qvz:section}, which our results do not use, extends it to solutions from a polynomial-size alphabet.

\section{Preliminaries and definitions}\label{sec:defs}
	\paragraph{Adversarial model.}
		All honest algorithms are uniform and use the standard circuit model with a fixed finite algebraic gate set.
		Classical and quantum adversarial algorithms may be nonuniform.
		A quantum adversary may have polynomial-size quantum advice independent of the verifier's fresh randomness or of a puzzle challenge.
		For randomness certification its initial state may be arbitrarily entangled or classically correlated with a register $\porSideInformation$, of unrestricted dimension, held by an eavesdropper, \emph{Eve}, who has no other access to the protocol; in particular, randomness shared with Eve before the interaction is allowed.
		The register $\porSideInformation$ does not communicate with the prover during the protocol and is never given the prover's residual state afterwards.
		Classical strategies use only classical computation, classical advice and classical randomness.
		The same security convention is used for all primitives in our own reductions; results quoted from the literature are qualified where their advice convention is not explicit.

	\paragraph{Distances and divergences.}
		All logarithms are base $2$ unless written $\ln$.
		For distributions $P,Q$ on a finite set $\mathcal{X}$, the total variation distance is $\porDistance(P,Q)=\max_{S\subseteq\mathcal{X}}|P(S)-Q(S)|=\tfrac12\sum_x|P(x)-Q(x)|$.
		For jointly distributed classical random variables $(X,Y)$, $\vne(X\mid Y)=-\sum_{x,y}\Pr[X=x,Y=y]\log\Pr[X=x\mid Y=y]$ is the conditional Shannon entropy.
		The \emph{Kullback--Leibler (KL) divergence} of $P$ from $Q$ is
		\begin{equation}
			\porKL(P\,\|\,Q)=\sum_{x\in\mathcal{X}}P(x)\log\frac{P(x)}{Q(x)} \; ,
			\label{eq:kl-def}
		\end{equation}
		with the conventions $0\log\frac{0}{q}=0$ and $\porKL(P\|Q)=\infty$ if $P(x)>0=Q(x)$ for some $x$.
		For random variables we write $\porKL(X\|Y)$ for the divergence of their laws.
		It is nonnegative, zero exactly when $P=Q$, jointly convex, and not symmetric.
		If $(Z,A)$ and $(Z,B)$ have the same marginal on $Z$, the chain rule gives $\porKL\big((Z,A)\,\|\,(Z,B)\big)=\E_{z\leftarrow Z}\,\porKL\big(A_{\mid Z=z}\,\|\,B_{\mid Z=z}\big)$.
		We use Pinsker's inequality in bits:
		\begin{equation}
			\porKL(P\,\|\,Q)\geq\frac{2}{\ln 2}\,\porDistance(P,Q)^2 \; .
			\label{eq:pinsker}
		\end{equation}

	\paragraph{Interaction and entropy.}
		For an interacting prover $\porProver$ and online verifier $\porOnlineVerifier$, write
		\begin{equation}
			(\porTranscript,\porVerifierRandomTape)\leftarrow
			\porJointExecution(1^\porSecurityParameter) \; ,
		\end{equation}
		where $\porTranscript$ is the complete exchanged transcript and $\porVerifierRandomTape$ the full private random tape of the verifier, including independent coins used in offline verification.
		The deterministic offline verifier outputs an acceptance bit $\porAcceptanceEvent=\porOfflineVerifier(1^\porSecurityParameter,\porTranscript,\porVerifierRandomTape)$.
		A randomized offline verifier can equivalently use the extra coins included in $\porVerifierRandomTape$.
		All interactive messages, round counts and coin lengths are bounded by polynomials; termination and message lengths can be encoded and padded in a standard fixed schedule.
		The cq state $\porQuantumState$ denotes the state after the interaction.
		For any classical register $\porTranscript$,
		\begin{equation}
			\porMinEntropy(\porTranscript\mid\porSideInformation\porVerifierRandomTape)_{\porQuantumState}
			=-\log_2\pg(\porTranscript\mid\porSideInformation\porVerifierRandomTape)_{\porQuantumState} \; ,
		\end{equation}
		with the optimization over all guessing measurements, not only efficient measurements.
		The state $\porQuantumState_{\mid\porAcceptanceEvent=1}$ denotes the normalized state on acceptance.
		Unless explicitly indicated otherwise, entropy statements refer to the unconditioned state.

		\begin{definition}[Proof of quantumness]\label{def:poq}
			A $(\porCompletenessThreshold,\porSoundnessThreshold)$-\poq{} is a triplet $(\porProver,\porOnlineVerifier,\porOfflineVerifier)$ in the \qccc{} model, where $\porProver$ is \qpt{}, $\porOnlineVerifier$ is \ppt{}, and $\porOfflineVerifier$ is classical.
			The following conditions hold, with the asymptotic quantifiers specified separately:
			\begin{enumerate}[label=(\roman*)]
				\item \emph{Completeness:} for all sufficiently large $\porSecurityParameter$, $\Pr[\porAcceptanceEvent=1]\geq\porCompletenessThreshold(\porSecurityParameter)$ in the honest execution.
				\item \emph{Classical soundness:} for every admissible \ppt{} prover $\porClassicalProver$, there exists a cutoff $\porSecurityCutoff(\porClassicalProver)$ such that, for every $\porSecurityParameter\geq\porSecurityCutoff(\porClassicalProver)$, $\Pr[\porAcceptanceEvent=1]\leq\porSoundnessThreshold(\porSecurityParameter)$ in its interaction with $\porOnlineVerifier$.
					The prover includes its entire nonuniform advice family; the cutoff need not be uniform over provers.
				\item \emph{Gap:} for all sufficiently large $\porSecurityParameter$, $0\leq\porSoundnessThreshold<\porCompletenessThreshold\leq1$ and $\porCompletenessThreshold-\porSoundnessThreshold\geq1/\poly(\porSecurityParameter)$.
			\end{enumerate}
			The proof is an \evpoq{} if $\porOfflineVerifier$ is \ppt{}, and an \ivpoq{} if no time bound is imposed on $\porOfflineVerifier$.
		\end{definition}

		\begin{definition}[Proof of randomness]\label{def:por}
			A $(\porCompletenessThreshold,\porSoundnessThreshold,\porEntropyThreshold)$-\por{} is a $(\porCompletenessThreshold,\porSoundnessThreshold)$-\poq{} with the following additional property.
			For every admissible \qpt{} prover $\porMaliciousProver$ and every admissible (possibly mixed) family of initial prover--Eve states $\porInitialState$, there exists a cutoff $\porSecurityCutoff(\porMaliciousProver,\porInitialState)$ such that for every $\porSecurityParameter\geq\porSecurityCutoff(\porMaliciousProver,\porInitialState)$ the following pointwise implication holds:
			\begin{equation}
				\label{eq:por-def}
				\Pr[\porAcceptanceEvent=1]\geq\porCompletenessThreshold(\porSecurityParameter)
				\quad\Longrightarrow\quad
				\porMinEntropy(\porTranscript\mid\porSideInformation\porVerifierRandomTape)_{\porQuantumState}
				\geq\porEntropyThreshold(\porSecurityParameter)>0 \; .
			\end{equation}
			We call a \por{} \emph{weak} if it satisfies only the requirements above, with no quantitative requirements on its parameters.
			That is, the certified entropy $\porEntropyThreshold$ need only be positive and may be negligible, and the honest prover need not be accepted with probability noticeably above $\porCompletenessThreshold$.
			Definition~\ref{def:robust} adds both requirements.
			Independently of this, the prefix records the efficiency of the offline verifier: it is a weak \evpor{} if $\porOfflineVerifier$ is \ppt{}, and a weak \ivpor{} if no efficiency requirement is imposed on $\porOfflineVerifier$.
		\end{definition}

		\begin{remark}[Definitional inclusion]\label{rem:por-poq}
			We define a \por{} as a special case of a \poq{} for convenience.
			This may look restrictive, but it is not: by Proposition~\ref{prop:entropy-implies-poq}, the entropy requirement already implies classical soundness. In particular, a robust \por{} (Definition~\ref{def:robust}) is a $(\porCompletenessThreshold+\porCompletenessSlack,\porCompletenessThreshold)$-\poq{} even without the \poq{} requirement, because its honest acceptance probability is at least $\porCompletenessThreshold+\porCompletenessSlack$ and every prover accepted with probability at least $\porCompletenessThreshold$ produces entropy.
		\end{remark}

		\begin{definition}[Proof of randomness with robustness]\label{def:robust}
			A weak proof of randomness is \emph{robust} if $\porEntropyThreshold\geq1/\poly(\porSecurityParameter)$ and its honest acceptance probability satisfies
			\begin{equation}
				\label{eq:robust}
				\porHonestAcceptance\geq\porCompletenessThreshold+\porCompletenessSlack \; ,
				\qquad \porCompletenessSlack\geq1/\poly(\porSecurityParameter) \; ,
			\end{equation}
			for all sufficiently large $\porSecurityParameter$.
			A robust weak \ivpor{} is called an \ivpor{}, and a robust weak \evpor{} an \evpor{}.
		\end{definition}
		Thus \ivpor{} and \evpor{} always include the robustness conditions of Definition~\ref{def:robust}; we say \emph{weak} when they are dropped.

		\begin{remark}[Where the slack comes from]\label{rem:robust-slack}
			Both conditions of Definition~\ref{def:robust} are used in Section~\ref{sec:reverse}, whose cheating prover approximates the honest execution only to inverse-polynomial precision.
			If entropy is guaranteed already at the soundness threshold $\porSoundnessThreshold$, with $\porCompletenessThreshold-\porSoundnessThreshold\geq1/\poly(\porSecurityParameter)$, the slack comes for free: the completeness parameter $\porCompletenessThreshold'=(\porSoundnessThreshold+\porCompletenessThreshold)/2$ keeps the entropy guarantee and gives slack $(\porCompletenessThreshold-\porSoundnessThreshold)/2$.
			The entropy threshold must still satisfy $\porEntropyThreshold\geq1/\poly(\porSecurityParameter)$.
			Known entropy proofs need not guarantee entropy at $\porSoundnessThreshold$, however.
			For example, for the computational CHSH test of~\cite{MA26cbi} with negligible leakage, the classical value is $0.75$, so the test is a proof of quantumness at every asymptotic winning probability above $0.75$~\cite[Figure~7]{MA26cbi}.
			The single-round min-entropy bound of~\cite[Figure~8]{MA26cbi} for the same test, on the prover's answer for fixed inputs, is zero at winning probability $0.82$ and positive only above it, up to the Tsirelson value $\cos^2(\pi/8)\approx0.85$.
			These entropy bounds are lower bounds and are not proven tight, so the true threshold for entropy may be lower.
			With the known proofs, the slack must then come from honest acceptance strictly above the entropy threshold $\porCompletenessThreshold$.
		\end{remark}

		\begin{proposition}[Entropy soundness implies classical soundness]\label{prop:entropy-implies-poq}
			Let $(\porProver,\porOnlineVerifier,\porOfflineVerifier)$ be an arbitrary \qccc{} protocol (not necessarily a \poq{}), where $\porProver$ is \qpt{}, $\porOnlineVerifier$ is \ppt{}, and $\porOfflineVerifier$ is classical. Suppose that the honest prover is accepted with probability at least $\porCompletenessThreshold$ for all sufficiently large $\porSecurityParameter$.

			Suppose there exists a threshold $0\leq\porSoundnessThreshold<\porCompletenessThreshold$ such that, for every admissible \qpt{} prover and every admissible family of initial prover--Eve states, the following implication holds for all sufficiently large $\porSecurityParameter$:
			\begin{equation}
				\Pr[\porAcceptanceEvent=1]\geq\porSoundnessThreshold
				\quad\Longrightarrow\quad
				\porMinEntropy(\porTranscript\mid\porSideInformation\porVerifierRandomTape)>0 \; .
			\end{equation}

			Then the protocol has classical soundness $\porSoundnessThreshold$. In particular, if
			\begin{equation}
				\porCompletenessThreshold-\porSoundnessThreshold
				\geq\frac{1}{\poly(\porSecurityParameter)}
			\end{equation}
			for all sufficiently large $\porSecurityParameter$, then the protocol is a $(\porCompletenessThreshold,\porSoundnessThreshold)$-\poq{}.
		\end{proposition}

		\begin{proof}
			Suppose there exists a $\ppt{}$ prover that is accepted with probability greater than $\porSoundnessThreshold$ for infinitely many security parameters.

			Since the prover is classical, its randomness can be sampled before the interaction and shared with the adversary $\porSideInformation$, without changing its acceptance probability.
			The resulting deterministic prover, whose initial state is classically correlated with $\porSideInformation$, is admissible by the adversarial model of Section~\ref{sec:defs}.
			Conditioned on the random tapes of the prover and the verifier, the interaction between the two parties is entirely deterministic.

			Consequently, the adversary can reconstruct the entire transcript $\porTranscript$ with certainty given $\porVerifierRandomTape$, and therefore
			\begin{equation}
				\pg(\porTranscript\mid\porSideInformation\porVerifierRandomTape)=1 \; ,
			\end{equation}
			implying
			\begin{equation}
				\porMinEntropy(\porTranscript\mid\porSideInformation\porVerifierRandomTape)=0 \; .
			\end{equation}

			Since classical computation is a special case of quantum computation, this constitutes an admissible \qpt{} prover that is accepted with probability greater than $\porSoundnessThreshold$ while generating zero conditional min-entropy, for infinitely many security parameters.
			This contradicts the assumed entropy guarantee.
			Hence, the protocol has classical soundness $\porSoundnessThreshold$; in fact, since the implication is triggered at $\Pr[\porAcceptanceEvent=1]\geq\porSoundnessThreshold$, every \ppt{} prover is eventually accepted with probability strictly below $\porSoundnessThreshold$.
		\end{proof}

		\begin{proposition}[Unbounded provers defeat entropy soundness]\label{prop:unbounded-impossibility}
			Let $(\porProver,\porOnlineVerifier,\porOfflineVerifier)$ be a \qccc{} protocol, and let $\porSecurityParameter$ be any security parameter at which its honest execution satisfies $\Pr[\porAcceptanceEvent=1]\geq\porCompletenessThreshold(\porSecurityParameter)$.
			Then there exists a computationally unbounded deterministic classical prover $\porUnboundedProver$ such that, in its interaction with $\porOnlineVerifier$,
			\begin{equation}
				\Pr[\porAcceptanceEvent=1]\geq\porCompletenessThreshold(\porSecurityParameter)
				\qquad\text{and}\qquad
				\porMinEntropy(\porTranscript\mid\porSideInformation\porVerifierRandomTape)_{\porQuantumState}=0 \; ,
				\label{eq:unbounded-impossibility}
			\end{equation}
			and the entropy also vanishes on the accepted state.
			Since completeness holds for all sufficiently large $\porSecurityParameter$, such a prover exists at every sufficiently large $\porSecurityParameter$.
			Consequently, the entropy condition \eqref{eq:por-def} of Definition~\ref{def:por} cannot be extended to computationally unbounded provers: any \por{} relies on a computational restriction on quantum adversaries.
		\end{proposition}

		\begin{proof}
			Fix $\porSecurityParameter$ and the padded fixed message schedule.
			Since all communication is classical and the prover does not see $\porVerifierRandomTape$, the honest prover's observable behavior is characterized by the conditional response probabilities (conditioned on the public prefix, the next prover message is independent of $\porVerifierRandomTape$; see Lemma~\ref{lem:public-prefix})
			\begin{equation}
				p_{\porRoundIndex}(\porProverMessage\mid\porTranscriptPrefix)
				:=\Pr[\porProverMessageRV=\porProverMessage\mid\porTranscriptPrefixRV=\porTranscriptPrefix] \; ,
			\end{equation}
			where $\porProverMessageRV$ is the prover's $\porRoundIndex$-th message and $\porTranscriptPrefixRV$ the preceding transcript, including the verifier's messages.
			The set of prefixes is finite.
			Sample, independently for every round $\porRoundIndex$ and every prefix $\porTranscriptPrefix$, a response according to $p_{\porRoundIndex}(\cdot\mid\porTranscriptPrefix)$.
			This fixes a deterministic response table $\porDeterministicProver$, drawn from a distribution $\porStrategyDistribution$, and sampling $\porStrategyIndex\leftarrow\porStrategyDistribution$ before the interaction and then running $\porDeterministicProver$ reproduces the honest joint distribution of $(\porTranscript,\porVerifierRandomTape)$.
			By linearity of the acceptance probability,
			\begin{align}
				\porCompletenessThreshold(\porSecurityParameter)
				&\leq\Pr[\porAcceptanceEvent=1]_{\porProver}
				=\sum_{\porStrategyIndex}\porStrategyDistribution(\porStrategyIndex)\Pr[\porAcceptanceEvent=1]_{\porDeterministicProver}
				\leq\max_{\porStrategyIndex}\Pr[\porAcceptanceEvent=1]_{\porDeterministicProver} \; .
			\end{align}
			Let $\porUnboundedProver$ be a maximizing table; an unbounded prover can find it by exhaustive enumeration of all tables and verifier random tapes.
			Since $\porUnboundedProver$ is deterministic, the transcript is a deterministic function of the verifier's random tape, $\porTranscript=\porTranscriptMap(\porVerifierRandomTape)$.
			As in the proof of Proposition~\ref{prop:entropy-implies-poq}, even with trivial $\porSideInformation$ one has $\pg(\porTranscript\mid\porSideInformation\porVerifierRandomTape)_{\porQuantumState}=1$, hence
			\begin{equation}
				\porMinEntropy(\porTranscript\mid\porSideInformation\porVerifierRandomTape)_{\porQuantumState}
				=-\log_2\pg(\porTranscript\mid\porSideInformation\porVerifierRandomTape)_{\porQuantumState}
				=0 \; .
			\end{equation}
			Acceptance $\porAcceptanceEvent=\porOfflineVerifier(1^\porSecurityParameter,\porTranscript,\porVerifierRandomTape)$ is itself determined by $\porVerifierRandomTape$, so the relation $\porTranscript=\porTranscriptMap(\porVerifierRandomTape)$ persists on the accepted state.
			Finally, a deterministic classical prover is a special case of a quantum prover, which gives \eqref{eq:unbounded-impossibility} and the consequence.
		\end{proof}

		\begin{remark}[Computational foundations of randomness certification]\label{rem:unbounded-impossibility}
			Proposition~\ref{prop:unbounded-impossibility} is independent of any particular cryptographic primitive.
			A proof of quantumness requires a computational separation between efficient classical and efficient quantum provers.
			A proof of randomness additionally requires that efficient quantum provers cannot implement an accepting deterministic strategy of the kind constructed above.
			In this sense, randomness certification in the \qccc{} model necessarily relies on computational hardness against quantum adversaries, which motivates the post-quantum puzzle assumptions below.
		\end{remark}

	\paragraph{Inefficient-verifier qubit tests.}
		The protocol of Section~\ref{sec:construction} has the shape of the hidden-qubit tests of~\cite{BGKM+23,MA26shbc}.
		The prover prepares a qubit whose basis is a virtual input hidden from it, and a final CHSH round tests the qubit, with all checks made offline.
		The following definition abstracts this structure.

		\begin{definition}[Inefficient-verifier qubit test]\label{def:qubit-test}
			An \ivqt{} is a \qccc{} protocol $(\porProver,\porOnlineVerifier,\porOfflineVerifier)$, where $\porProver$ is \qpt{}, $\porOnlineVerifier$ is \ppt{} and $\porOfflineVerifier$ is classical with no time bound, with the following properties.
			\begin{enumerate}[label=(\roman*)]
				\item \emph{Structure.}
				The transcript is $\porTranscript=(\porPrefixTranscript,\porCHSHChallenge,\porOutputBit)$: after a prefix $\porPrefixTranscript$, the online verifier sends a uniformly random bit $\porCHSHChallenge$, independent of everything before it, and the prover answers with a bit $\porOutputBit$.
				The verifier's tape is $\porVerifierRandomTape=(\porVerifierRandomTape_{\mathrm{pre}},\porCHSHChallenge,\porVerifierRandomTape_{\mathrm{off}})$, where $\porVerifierRandomTape_{\mathrm{pre}}$ holds the coins used in the prefix and $\porVerifierRandomTape_{\mathrm{off}}$ holds offline coins independent of the execution.
				From $(\porPrefixTranscript,\porVerifierRandomTape_{\mathrm{pre}})$, the offline verifier computes a continuation-event bit $\CE$, a virtual input $\porVirtualInput$ and a virtual output $\porVirtualOutput$, all in $\{0,1\}$.
				It outputs $\CE$ and $\win=\ind\{\porOutputBit\oplus\porVirtualOutput=\porVirtualInput\porCHSHChallenge\}$.
				The continuation event $\CE$ indicates whether the prefix succeeded in preparing the hidden qubit, and only executions with $\CE=1$ count towards the test below.
				How it is decided depends on the protocol; in Protocol~\ref{protocol:por}, it is the success of an isolation step (step~\ref{step:ce}).
				It is computed after the interaction, and the prover is not told its value.

				\item \emph{Completeness.}
				There is an inverse polynomial $\porHonestViolation$ such that, for all sufficiently large $\porSecurityParameter$, the honest execution satisfies
				\begin{equation}
					\Pr[\CE=1,\ \win=1]-\frac34\Pr[\CE=1]\geq\porHonestViolation \; .
					\label{eq:qt-completeness}
				\end{equation}

				\item \emph{Virtual-input hiding.}
				For every admissible \qpt{} prover $\porMaliciousProver$, every admissible family of initial prover--Eve states, and every \qpt{} predictor $\porVirtualInputPredictor$ that acts on the prover's residual state after $\porPrefixTranscript$ and on $\porPrefixTranscript$ and outputs a bit,
				\begin{equation}
					\Pr[\porVirtualInputPredictor=\porVirtualInput,\ \CE=1]\leq\frac12\Pr[\CE=1]+\negl(\porSecurityParameter) \; ,
					\label{eq:qt-hiding}
				\end{equation}
				where the negligible function may depend on $\porMaliciousProver$, the initial states and $\porVirtualInputPredictor$.
			\end{enumerate}
		\end{definition}
		The left-hand side of~\eqref{eq:qt-completeness} is the CHSH violation above the classical value $3/4$, weighted by the probability of continuation.

		\begin{definition}[Post-quantum one-way puzzle]\label{def:puzzle}
			A \pqowpuzz{} consists of a uniform \qpt{} sampler $\Samp$ and a deterministic, possibly inefficient, classical verification predicate $\Ver$.
			For $(\porSolution,\porPuzzle)\leftarrow\Samp(1^\porSecurityParameter)$, it satisfies
			\begin{align}
				\Pr[\Ver(1^\porSecurityParameter,\porSolution,\porPuzzle)=1]&\geq 1-\negl(\porSecurityParameter) \; ,\\
				\Pr[\Ver(1^\porSecurityParameter,\porPuzzleAdversary(1^\porSecurityParameter,\porPuzzle),\porPuzzle)=1]&\leq\negl(\porSecurityParameter)
			\end{align}
			where correctness holds for all sufficiently large security parameters, and the second inequality holds for every nonuniform \qpt{} algorithm $\porPuzzleAdversary$ with polynomial-size quantum advice independent of the challenge, with a negligible function and a cutoff that may depend on that adversary.
			We henceforth suppress $1^\porSecurityParameter$ in the notation.
		\end{definition}

		A \csowpuzz{} has the same syntax and correctness, with the security condition imposed only on classical \ppt{} adversaries.
		In particular, \pqowpuzz~$\Rightarrow$~\csowpuzz{} under compatible conventions.

		\begin{remark}[Quantum sampler]\label{rem:quantum-sampler}
			The sampler $\Samp$ is quantum.
			If it were \ppt{}, a one-way puzzle would be equivalent to a one-way function, as observed by Khurana and Tomer~\cite[Section~1]{KT24}.
			A one-way function $f$ gives the puzzle $(x,f(x))$, and conversely the map from the coins of $\Samp$ to its puzzle is one-way.
			A quantum sampler has no such coins to pull out, and one-way puzzles may exist even if one-way functions do not~\cite{KQST23,KQT25}.
		\end{remark}

		\begin{definition}[Distributional one-way puzzle]\label{def:distpuzzle}
			A \dowpuzz{} is a uniform \qpt{} sampler $(\porSolution,\porPuzzle)\leftarrow\Samp(1^\porSecurityParameter)$ such that there is a polynomial $\poly(\porSecurityParameter)$ for which, for every admissible \qpt{} algorithm $\porPuzzleAdversary$ and all sufficiently large $\porSecurityParameter$,
			\begin{equation}
				\porDistance\big((\porSolution,\porPuzzle),(\porPuzzleAdversary(1^\porSecurityParameter,\porPuzzle),\porPuzzle)\big)
				\geq 1/\poly(\porSecurityParameter) \; .
			\end{equation}
			Here $\porDistance$ denotes total variation distance.
			Distributional puzzles are post-quantum by convention and require no verification algorithm.
			A \dowpuzz{} has \emph{one-bit solutions} if $\porSolution\in\{0,1\}$ for every output $(\porSolution,\porPuzzle)$ of $\Samp(1^\porSecurityParameter)$.
		\end{definition}

		\begin{proposition}\label{prop:puzzle-dist}
			\pqowpuzz~$\Rightarrow$~\dowpuzz{} in the same adversarial model.
		\end{proposition}
		\begin{proof}
			Let $(\Samp,\Ver)$ be a \pqowpuzz{}.
			The \dowpuzz{} is the same sampler $\Samp$, with $\Ver$ discarded.
			We show that it satisfies Definition~\ref{def:distpuzzle} with distance bound $1/2$.

			Fix an admissible algorithm $\porPuzzleAdversary$ and consider two distributions on pairs:
			the \emph{honest pair} $(\porSolution,\porPuzzle)\leftarrow\Samp$, and the \emph{reconstructed pair} $(\porPuzzleAdversary(\porPuzzle),\porPuzzle)$, where $\porPuzzle$ is drawn from $\Samp$ and $\porSolution$ is discarded.
			Let $E$ be the set of pairs on which $\Ver$ accepts.
			By correctness, the honest pair lies in $E$ with probability at least $1-\negl(\porSecurityParameter)$.
			By security against $\porPuzzleAdversary$, the reconstructed pair lies in $E$ with probability at most $\negl(\porSecurityParameter)$.
			The total variation distance between two distributions is at least the difference between the probabilities they assign to any set, so
			\begin{equation*}
				\porDistance\big((\porSolution,\porPuzzle),(\porPuzzleAdversary(\porPuzzle),\porPuzzle)\big)
				\geq\big(1-\negl(\porSecurityParameter)\big)-\negl(\porSecurityParameter)
				\geq\frac12
			\end{equation*}
			for all sufficiently large $\porSecurityParameter$.
			The set $E$ is used only in this analysis and is never computed, so it does not matter that $\Ver$ may be inefficient.
		\end{proof}

	\paragraph{Distributional-to-ordinary puzzle reductions.}
		Chung, Goldin and Gray~\cite[Theorem~33 of the full version]{CGG24} prove that inverse-polynomial distributional one-wayness implies strong one-way puzzles, using KL-hardness and security amplification.
		They consider nonuniform \qpt{} adversaries and do not treat quantum advice, and their argument uses a non-constructive quantum min-max theorem~\cite{CCLVW17}.
		We give a different proof in Section~\ref{sec:amplification}, based on the uniform characterization of pseudoentropy of Vadhan and Zheng~\cite{VZ12,VZ13}.
		It uses the adversary only as a black box, through polynomially many independent runs.
		It therefore holds against uniform adversaries, against nonuniform circuits, and against adversaries with polynomial-size quantum advice.

	\paragraph{Interactive hashing.}
		Interactive hashing goes back to~\cite{OVY93}.
		Theorem~\ref{thm:main} uses the multi-output interactive hashing protocol of~\cite{NOV06}, in the form analysed by Chevalier, Holin and Vu~\cite[Protocol~3.2]{CHV26}, specialised to two outputs.

		\begin{algorithm}[H]
			\caption{Two-output interactive hashing $\langle\sender,\receiver\rangle$~\cite[Protocol~3.2]{CHV26}}
			\label{protocol:ih}

			\vspace{0.25cm}

			Fix an input length $\porPuzzleBucketIndex\geq2$. The sender $\sender$ has private input $\porHashedPuzzle\in\{0,1\}^\porPuzzleBucketIndex$.
			For $0\leq\porRowIndex\leq\porPuzzleBucketIndex-2$, the $\porRowIndex$-th row $\porHashRow_\porRowIndex$ of the hashing matrix is drawn from the set
			\begin{equation*}
				\porIHRowSet_\porRowIndex=\big\{0^\porRowIndex1\porHashRowTail:\porHashRowTail\in\{0,1\}^{\porPuzzleBucketIndex-\porRowIndex-1}\big\}\subseteq\{0,1\}^\porPuzzleBucketIndex
			\end{equation*}
			of strings whose first one is in position $\porRowIndex$.
			All inner products are over $\field_2$.

			\vspace{0.25cm}

			\textbf{Interaction}

			\vspace{-0.15cm}

			\begin{enumerate}
				\item
				For $\porRowIndex=0,1,\ldots,\porPuzzleBucketIndex-2$, in this order:
				\begin{enumerate}
					\item
					The receiver $\receiver$ samples $\porHashRow_\porRowIndex\leftarrow\porIHRowSet_\porRowIndex$ uniformly, independently of all previous messages, and sends $\porHashRow_\porRowIndex$ to the sender.

					\item
					The sender sends a bit $\porIHResponses_\porRowIndex\in\{0,1\}$ to the receiver.
					The honest sender sends $\porIHResponses_\porRowIndex=\porHashRow_\porRowIndex\cdot\porHashedPuzzle$.
				\end{enumerate}
			\end{enumerate}

			\vspace{-0.15cm}

			\textbf{Output}

			\vspace{-0.15cm}

			\begin{enumerate}[resume]
				\item
				Let $\porIHMatrix$ be the $(\porPuzzleBucketIndex-1)\times\porPuzzleBucketIndex$ matrix with rows $\porHashRow_0,\ldots,\porHashRow_{\porPuzzleBucketIndex-2}$, and $\porIHResponses=(\porIHResponses_0,\ldots,\porIHResponses_{\porPuzzleBucketIndex-2})$.

				\item
				The common output is the ordered pair $(\porHashedPuzzle_0,\porHashedPuzzle_1)$ of solutions of $\porIHMatrix\porHashedPuzzle'=\porIHResponses$, where $\porHashedPuzzle_\porBranchIndex$ is the solution whose last bit is $\porBranchIndex$.

				\item
				The honest sender's private output is the last bit $\porBranchIndex$ of its input, so that $\porHashedPuzzle=\porHashedPuzzle_\porBranchIndex$.
			\end{enumerate}
		\end{algorithm}

		The leading one of $\porHashRow_\porRowIndex$ is in position $\porRowIndex$, so $\porIHMatrix$ has rank $\porPuzzleBucketIndex-1$ and its only free coordinate is the last one.
		Hence $\porIHMatrix\porHashedPuzzle'=\porIHResponses$ has exactly two solutions, one for each value of the last bit, and the output in step~3 is well defined for every transcript, including transcripts produced by a cheating sender.
		The receiver's messages are uniform and independent of the sender's replies, so the protocol is public-coin.
		The honest sender's input is one of the two output points, and for a uniform input its index $\porBranchIndex$ is uniform and independent of the receiver's view~\cite[Definition~3.1]{CHV26}.

		Binding says that a sender cannot hold witnesses for both outputs of Protocol~\ref{protocol:ih}.
		Fix a relation $\porHardRelation\subseteq\{0,1\}^\porPuzzleBucketIndex\times\{0,1\}^*$, and let $\porHardRelation_\porHashedPuzzle=\{\porIHWitness:(\porHashedPuzzle,\porIHWitness)\in\porHardRelation\}$ be the set of witnesses for $\porHashedPuzzle$.
		To illustrate the definition, the classical use of interactive hashing in~\cite{NOVY98}, based on a one-way permutation $f$, takes the relation $\{(f(x),x)\}$: the sender's input is an image $\porHashedPuzzle=f(x)$, and a witness for $\porHashedPuzzle$ is a preimage.
		This is only an example and is not the relation we use.
		Our construction applies binding to the relations $\porHardRelation^{\porPuzzleBucketIndex,\porOutcomeBucketIndex,\porPuzzleHash}$ of~\eqref{eq:relation}, which are built from the puzzle and whose membership is not efficiently decidable.
		A cheating sender $\sender^*$ runs Protocol~\ref{protocol:ih} with the honest receiver, which fixes the two outputs $\porHashedPuzzle_0,\porHashedPuzzle_1$.
		It then applies an output procedure to its residual state and measures once, obtaining two \emph{openings} $(\porIHWitness_0,\porBranchIndex_0)$ and $(\porIHWitness_1,\porBranchIndex_1)$.
		The opening $(\porIHWitness_k,\porBranchIndex_k)$ claims that $\porIHWitness_k$ is a witness for the output $\porHashedPuzzle_{\porBranchIndex_k}$, and it is valid if $\porIHWitness_k\in\porHardRelation_{\porHashedPuzzle_{\porBranchIndex_k}}$.
		The sender \emph{opens both outputs} if $\porBranchIndex_0\neq\porBranchIndex_1$ and both openings are valid, that is, if it produces a witness for $\porHashedPuzzle_0$ and a witness for $\porHashedPuzzle_1$.
		The receiver's rows are uniformly random, so the sender cannot steer the pair $(\porHashedPuzzle_0,\porHashedPuzzle_1)$.
		Two-opening binding makes this quantitative: a sender that opens both outputs with noticeable probability can be turned into an algorithm that finds a witness for a uniformly random $\porHashedPuzzle$.

		\begin{definition}[Two-opening binding~{\cite[Definition~3.1]{CHV26}}]\label{def:two-opening}
			Protocol~\ref{protocol:ih} is \emph{post-quantum two-opening binding} if there are an absolute constant $\porIHConstant>0$ and a \qpt{} oracle algorithm $\porIHExtractor$ such that the following holds for every \qpt{} sender $\sender^*$, every relation $\porHardRelation$ and every inverse-polynomial $\porInversionProbability\in(0,1]$.
			If $\sender^*$ opens both outputs with probability greater than $\porInversionProbability$, that is,
			\begin{equation}
				\Pr\big[\porBranchIndex_0\neq\porBranchIndex_1,\ \porIHWitness_0\in\porHardRelation_{\porHashedPuzzle_{\porBranchIndex_0}},\ \porIHWitness_1\in\porHardRelation_{\porHashedPuzzle_{\porBranchIndex_1}}\big]>\porInversionProbability \; ,
				\label{eq:two-opening-hyp}
			\end{equation}
			where the probability is over the receiver's rows and the measurements of $\sender^*$, then
			\begin{equation}
				\Pr_{\porHashedPuzzle\leftarrow\{0,1\}^\porPuzzleBucketIndex}\big[\porIHExtractor^{\sender^*}(\porHashedPuzzle,1^\porPuzzleBucketIndex,\porInversionProbability)\in\porHardRelation_\porHashedPuzzle\big]>\frac12\Big(\frac{\porInversionProbability}{\porPuzzleBucketIndex}\Big)^{\porIHConstant} \; .
				\label{eq:two-opening-concl}
			\end{equation}
			That is, given a uniformly random $\porHashedPuzzle$, the extractor outputs a single witness for $\porHashedPuzzle$.
			It does so by running $\sender^*$ so that $\porHashedPuzzle$ becomes one of the two outputs, and using the sender's opening of that output.
			The extractor receives the initial state of $\sender^*$ and accesses $\sender^*$ only through its next-message unitaries, their inverses, and its output procedure.
		\end{definition}
		The general definition of~\cite{CHV26} has an output index of length $k$ and the bound $2^{-k}(\porInversionProbability/\porPuzzleBucketIndex)^{\porIHConstant}$; Definition~\ref{def:two-opening} is the case $k=1$.
		The implication is stated for each fixed input length, inverse polynomial $\porInversionProbability$ and sender, so it can be applied separately at each security parameter.

		\begin{citedtheorem}[{\cite[Theorem~4.1 and Proposition~4.12]{CHV26}}]\label{thm:chv}
			Protocol~\ref{protocol:ih} is post-quantum two-opening binding.
			Moreover, the extractor of~\cite[Construction~4.8]{CHV26} succeeds with probability $\Omega(\porInversionProbability^2/\porPuzzleBucketIndex^2)$: this is the ideal bound of~\cite[Proposition~4.12]{CHV26}, which the proof of~\cite[Theorem~4.1]{CHV26} carries over to the efficient implementation of its rewinding and recording subroutines.
		\end{citedtheorem}

		\begin{remark}[Classical interactive hashing]\label{rem:ih-classical}
			Theorem~\ref{thm:chv} is the post-quantum analogue of the classical binding property of interactive hashing.
			In~\cite{NOVY98}, the sender's input is an image $f(x)$ of a one-way permutation $f$, and a witness for an output is a preimage under $f$.
			A sender that opens both outputs is turned into an inverter for $f$ by rewinding: the reduction plants a random challenge image as one of the two outputs, by choosing the receiver's rows and restarting the sender from an earlier point of the interaction, and reads off the sender's opening of that output.
			Nguyen, Ong and Vadhan~\cite{NOV06} extended interactive hashing from one-way permutations to arbitrary one-way functions, and Protocol~\ref{protocol:ih} is the two-output case of their protocol.
			These rewinding arguments copy the sender's state and rerun it, which a quantum sender does not allow: its state cannot be cloned, and measuring its answers disturbs it.
			The extractor of~\cite{CHV26} instead rewinds a quantum sender through its unitaries and their inverses.
			Morimae and Yamakawa~\cite{MY23}, who run the protocol of~\cite{NOVY98} coherently to obtain proofs of quantumness, left its security against quantum senders open; it was settled by~\cite{CHV26} and, for the commitment of~\cite{NOVY98}, by~\cite{DLM+26,CWX26}.
		\end{remark}

		\begin{remark}[Use in this paper]\label{rem:chv-use}
			We apply Theorem~\ref{thm:chv} to a sender built from a cheating prover, and use the following four features.
			\begin{itemize}
				\item \emph{Only the success probability matters.}
				We use only that the extractor succeeds with inverse-polynomial probability whenever $\porInversionProbability$ is inverse polynomial.
				The extractor never tests membership in $\porHardRelation$, so the theorem applies to the relation we use, which is not efficiently decidable.
				\item \emph{The reduction uses the prover's circuit.}
				The extractor runs the sender's next-message unitaries and their inverses, so it needs the circuit of the sender and not only its input--output behavior.
				This is available, since the reduction is built from a fixed efficient prover.
				\item \emph{Quantum advice entangled with Eve is allowed.}
				The extractor receives the sender's initial state $\sigma_{\mathrm{in}}$ as part of its input~\cite[Construction~4.8]{CHV26}.
				The analysis fixes an arbitrary purification of $\sigma_{\mathrm{in}}$ and acts as the identity on the purifying system~\cite[Sections~4.1.1 and~4.2.2]{CHV26}.
				Hence the theorem applies verbatim when the initial state is polynomial-size quantum advice, possibly entangled with a register the extractor cannot access, such as Eve's.
				\item \emph{One copy suffices.}
				The extractor uses a single copy of the initial state.
				The parameters and an inverse-polynomial lower bound on the success probability can be hardwired into the nonuniform reduction.
			\end{itemize}
			Below we refer to this as the \emph{single-state form} of Theorem~\ref{thm:chv}.
		\end{remark}

	\paragraph{Quantum Goldreich--Levin.}
		We use the following single-copy form of the quantum Goldreich--Levin theorem~\cite{GL89,AC02}, and include its proof for completeness.
		Kasher and Kempe obtain the same recovery bound for a uniform challenge in a one-way protocol with prior entanglement~\cite[proof of Lemma~3.2]{KK12}.

		\begin{lemma}[Single-state inner-product extraction]\label{lem:gl}
			Let $\porHiddenString\in\{0,1\}^\porSecretLength$ be fixed, $\porQuantumState$ a state independent of uniform $\porExtractionChallenge\in\{0,1\}^\porSecretLength$, and $\porInnerProductPredictor_\porExtractionChallenge$ a coherently implementable binary predictor using $\porQuantumState$.
			If its average success in predicting $\porExtractionChallenge\cdot \porHiddenString$ is $1/2+\porPredictionBias$, a single copy of $\porQuantumState$ suffices to recover $\porHiddenString$ with probability at least $4\porPredictionBias^2$ in polynomial time.
		\end{lemma}
		\begin{proof}
			Purify $\porQuantumState$ to $\ket\porPurification$ using an inaccessible reference.
			Include zero workspaces in $\ket\porPurification$.
			Implement the predictor coherently by $\porPredictionUnitary_\porExtractionChallenge$ and define the phase operation $\porPredictionPhaseOperator_\porExtractionChallenge=\porPredictionUnitary_\porExtractionChallenge^\dagger \porOutputPauliZ\porPredictionUnitary_\porExtractionChallenge$, acting as identity on the reference.
			Prepare a uniform superposition of $\porExtractionChallenge$, apply controlled $\porPredictionPhaseOperator_\porExtractionChallenge$, apply Hadamards to the $\porExtractionChallenge$ register, and measure it.
			The amplitude vector for result $\porHiddenString$ is
			\begin{equation}
				\ket\porExtractionAmplitude=2^{-\porSecretLength}\sum_\porExtractionChallenge(-1)^{\porExtractionChallenge\cdot \porHiddenString}\porPredictionPhaseOperator_\porExtractionChallenge\ket\porPurification \; .
			\end{equation}
			Since $\bra\porPurification \porPredictionPhaseOperator_\porExtractionChallenge\ket\porPurification=\E[(-1)^{\porInnerProductPredictor_\porExtractionChallenge}]$, we have $\bra\porPurification\porExtractionAmplitude\rangle=2\porPredictionBias$.
			Therefore the success probability is $\norm{\ket\porExtractionAmplitude}^2\geq4\porPredictionBias^2$.
			The operations never access the reference and do not require preparing or reflecting about the unknown state.
			Measurement records and any adaptivity of the predictor are implemented coherently in $\porPredictionUnitary_\porExtractionChallenge$.
		\end{proof}

\section{Main results}\label{sec:results}
	This section states the four implications of Figure~\ref{fig:relations} formally and derives the characterization from them.
	Theorems~\ref{thm:main} and~\ref{thm:qubit-por} give sufficiency: a \pqowpuzz{} yields an \ivqt{}, and every \ivqt{} can be compiled into an \IVPoR{}.
	Theorems~\ref{thm:reverse} and~\ref{thm:amplification} give necessity: every \IVPoR{} yields a \dowpuzz{} with one-bit solutions, and every \dowpuzz{} yields a \pqowpuzz{}.
	Corollary~\ref{cor:characterization} combines the four.
	Theorem~\ref{thm:qubit-por} refines earlier work on computational Bell inequalities (Remark~\ref{rem:qt-prior}); the other three implications are new.
	The main model is the quantum-advice model, in which adversaries are nonuniform \qpt{} algorithms with polynomial-size quantum advice that may be entangled with Eve.
	Remark~\ref{rem:other-models} shows that the characterization also holds for uniform adversaries and for nonuniform circuits without quantum advice.
	The proofs are in Sections~\ref{sec:construction}, \ref{sec:qubit-tests}, \ref{sec:reverse} and~\ref{sec:amplification}, respectively.

	\begin{restated}[Qubit tests from one-way puzzles]{Theorem}{thm:intro-qt}{thm:main}
		\pqowpuzz~$\Rightarrow$~\ivqt{} in the quantum-advice model.
		More precisely, Protocol~\ref{protocol:por} of Section~\ref{sec:construction} has an efficiently computable inverse-polynomial function $\porHonestContinuationLowerBound$, and it is an \ivqt{} with completeness parameter $\porHonestViolation=0.07\porHonestContinuationLowerBound$.
	\end{restated}

	\begin{restated}[Qubit tests certify randomness]{Theorem}{thm:intro-qubit-por}{thm:qubit-por}
		\ivqt{}~$\Rightarrow$~\IVPoR{}.
		More precisely, let $(\porProver,\porOnlineVerifier,\porOfflineVerifier)$ be an \ivqt{} with completeness parameter $\porHonestViolation$, and let $\porViolationLowerBound<\porHonestViolation$ be an inverse polynomial with $\porHonestViolation-\porViolationLowerBound\geq1/\poly(\porSecurityParameter)$.
		Let $\porOnlineVerifier'$ run $\porOnlineVerifier$ and also sample a flag $\porAcceptanceFlag$ and two fallback bits, uniform, independent and never sent.
		Let $\porOfflineVerifier'$ accept if $\porAcceptanceFlag=0$; if $\porAcceptanceFlag=1$ and $\CE=1$, accept if and only if $\win=1$; and if $\porAcceptanceFlag=1$ and $\CE=0$, accept unless both fallback bits are $1$.
		Then $(\porProver,\porOnlineVerifier',\porOfflineVerifier')$ is an \IVPoR{} with
		\begin{equation}
			\porCompletenessThreshold=\frac78+\frac{\porViolationLowerBound}{2} \; ,\qquad
			\porSoundnessThreshold=\frac78+\frac{\porViolationLowerBound}{4} \; ,\qquad
			\porEntropyThreshold=\frac{\porViolationLowerBound^2}{16} \; ,\qquad
			\porCompletenessSlack=\frac{\porHonestViolation-\porViolationLowerBound}{2} \; .
			\label{eq:qt-thresholds}
		\end{equation}
		It certifies entropy for every efficient strategy whose acceptance probability is at least $\porSoundnessThreshold$, even after conditioning on acceptance and giving Eve the transcript before the final prover response.
	\end{restated}

	\begin{remark}[Relation to computational Bell inequalities]\label{rem:qt-prior}
		The principle behind Theorem~\ref{thm:qubit-por} is not new.
		In the framework of computational Bell inequalities~\cite{MA26cbi}, a virtual input hidden from the prover plays the role of a Bell setting.
		If the virtual input is hidden from quantum predictors, a CHSH violation certifies randomness; in this way~\cite[Section~4.4]{MA26cbi} certifies randomness against quantum side information for protocols in canonical form, a class that includes the protocol of~\cite{KCVY22} (see~\cite[Section~3.5.1]{MA26cbi}).
		Definition~\ref{def:qubit-test} is the interface of~\cite[Definitions~2.16--2.20]{MA26shbc}: a protocol in canonical form, with a binary virtual input that is hidden from quantum predictors in the weighted sense of~\eqref{eq:qt-hiding}.
		For its commitment-based protocol, \cite[Theorem~2]{MA26shbc} lower-bounds the conditional von Neumann entropy of the final answer in a single round, and entropy accumulation then gives smooth min-entropy for sequential repetitions.
		Theorem~\ref{thm:qubit-por} differs from these results in two ways.
		\begin{itemize}
			\item \emph{Single-shot entropy.}
			Lemma~\ref{lem:entropy} bounds the probability of guessing the final answer of a single execution, given the earlier transcript, the verifier's coins and Eve's register.
			This is the min-entropy that Definition~\ref{def:por} requires.
			By Fano's inequality, a single answer bit with positive conditional von Neumann entropy also has positive min-entropy given the same side information.
			\item \emph{Every violation.}
			Lemma~\ref{lem:entropy} applies to every inverse-polynomial weighted violation above the classical value $3/4$.
			The bound of~\cite[Theorem~2]{MA26shbc} is stated for winning probabilities $\cos^2(\pi/8)-\varepsilon$ close to the Tsirelson value, and the single-round min-entropy bound of~\cite[Figure~8]{MA26cbi} is zero at winning probability $0.82$ (Remark~\ref{rem:robust-slack}).
			On continuing executions, Protocol~\ref{protocol:por} guarantees the honest prover a winning probability of only $0.82$ (Lemma~\ref{lem:honest}).
		\end{itemize}
		The proofs also differ.
		\cite[Appendix~B]{MA26shbc} analyzes the prover's observables for the two challenges: it decomposes them into two-dimensional blocks with Jordan's lemma, shows that hiding makes them nearly anticommute on most blocks, and turns this into von Neumann entropy with an entropic uncertainty relation.
		The proof of Lemma~\ref{lem:entropy} does not analyze the observables and is a direct reduction to hiding.
		If Eve guesses the answer to challenge~$0$ well, then measuring that answer barely disturbs the prover's state.
		An efficient predictor can therefore measure the answers to both challenges in sequence and output their XOR, which equals the virtual input whenever both answers are correct.
		This bounds the guessing probability at every violation, at the cost of an entropy of order $\porWeightedViolation^2$ instead of a constant.
		The constant entropy rate and the linear smooth min-entropy of~\cite{MA26shbc} are not superseded (Section~\ref{sec:intro-related}).
	\end{remark}

	\begin{restated}[Necessity of distributional one-wayness]{Theorem}{thm:intro-reverse}{thm:reverse}
		\IVPoR~$\Rightarrow$~\dowpuzz{} with one-bit solutions, where the soundness of the \IVPoR{} and the one-wayness of the \dowpuzz{} are both taken against nonuniform \qpt{} adversaries with polynomial-size quantum advice.
	\end{restated}

	\begin{restated}[Amplifying distributional puzzles]{Theorem}{thm:intro-amplification}{thm:amplification}
		A \dowpuzz{} implies a \pqowpuzz{}.
		This holds when both are taken against nonuniform \qpt{} adversaries with polynomial-size quantum advice.
		It holds equally against uniform \qpt{} adversaries, and against nonuniform polynomial-size quantum circuits without quantum advice.
	\end{restated}

	\begin{corollary}[Characterization of inefficient-verifier randomness certification]\label{cor:characterization}
		In the quantum-advice model,
		\begin{equation}
			\pqowpuzz\Longrightarrow\ivqtshort\Longrightarrow\IVPoR\Longrightarrow\dowpuzz\text{ with one-bit solutions}\Longrightarrow\pqowpuzz \; ,
			\label{eq:chain}
		\end{equation}
		and hence
		\begin{equation}
			\boxed{\ivqtshort\ \Longleftrightarrow\ \IVPoR\ \Longleftrightarrow\ \pqowpuzz\ \Longleftrightarrow\ \dowpuzz \; .}
			\label{eq:characterization}
		\end{equation}
		The equivalence of \pqowpuzzs{} and \dowpuzzs{} against nonuniform \qpt{} adversaries without quantum advice is~\cite[Theorem~33 of the full version]{CGG24}.
	\end{corollary}
	\begin{proof}
		The four implications in~\eqref{eq:chain} are Theorems~\ref{thm:main}, \ref{thm:qubit-por}, \ref{thm:reverse} and~\ref{thm:amplification}.
		Every \pqowpuzz{} is a \dowpuzz{} (Proposition~\ref{prop:puzzle-dist}), and Theorem~\ref{thm:amplification} turns every \dowpuzz{} into a \pqowpuzz{}, which gives~\eqref{eq:characterization}.
	\end{proof}

	\begin{remark}[Other adversary models]\label{rem:other-models}
		The characterization~\eqref{eq:characterization} also holds in two other models.
		In the first, all adversaries are uniform \qpt{} algorithms.
		In the second, all adversaries are nonuniform polynomial-size quantum circuits without quantum advice.
		In both models, the prover's initial marginal in Definition~\ref{def:por} is required to be preparable by an algorithm of the same class, and $\porSideInformation$ holds an arbitrary purification.
		\begin{itemize}
			\item Theorems~\ref{thm:qubit-por}, \ref{thm:reverse} and~\ref{thm:amplification} hold verbatim.
			\item For circuits, Theorem~\ref{thm:main} holds because the extractor of~\cite{CHV26} is applied to a sender that starts from a fixed state.
			\item For uniform adversaries, the reductions in Lemmas~\ref{lem:relation} and~\ref{lem:hiding} average over the verifier's choice of $(\porPuzzleBucketIndex,\porOutcomeBucketIndex,\porPuzzleHash)$ instead of hardwiring a good choice.
			Draw $(\porPuzzleBucketIndex,\porOutcomeBucketIndex,\porPuzzleHash)$ as in steps~1 and~\ref{step:phi} of Protocol~\ref{protocol:por}, and let $\porUniformInversionProbability(\porPuzzleBucketIndex,\porOutcomeBucketIndex,\porPuzzleHash)$ be the inversion probability of Lemma~\ref{lem:relation} for an algorithm that also receives $(\porPuzzleBucketIndex,\porOutcomeBucketIndex,\porPuzzleHash)$.
			An inverter that samples this triple itself and then proceeds as in the proof of Lemma~\ref{lem:relation} succeeds with probability at least $\E[\porUniformInversionProbability(\porPuzzleBucketIndex,\porOutcomeBucketIndex,\porPuzzleHash)]/2$, so this average is negligible.
			Now suppose that the advantage $\porWeightedPredictionAdvantage$ in the proof of Lemma~\ref{lem:hiding} is at least an inverse polynomial $\porHidingAdvantageBound$ for infinitely many $\porSecurityParameter$.
			Every conditional advantage is at most $1/2$, so the conditional advantage is at least $\porHidingAdvantageBound/2$ with probability at least $\porHidingAdvantageBound$ over the triple.
			For each such triple, Steps~2 and~3 of that proof give a sender, described uniformly from the triple, whose two-opening probability is at least $\porHidingAdvantageBound^2$.
			The extractor of~\cite[Definition~3.1]{CHV26}, a uniform \qpt{} oracle algorithm, run with $\porInversionProbability=\porHidingAdvantageBound^2/2$ and the prover's initial state, which in this model is prepared by a uniform algorithm, then outputs an element of $\porHardRelation^{\porPuzzleBucketIndex,\porOutcomeBucketIndex,\porPuzzleHash}_\porHashedPuzzle$ for a uniform $\porHashedPuzzle$ with probability greater than $\frac12(\porInversionProbability/\porPuzzleBucketCount)^{\porIHConstant}$.
			Hence $\E[\porUniformInversionProbability(\porPuzzleBucketIndex,\porOutcomeBucketIndex,\porPuzzleHash)]>\frac{\porHidingAdvantageBound}2\big(\porHidingAdvantageBound^2/(2\porPuzzleBucketCount)\big)^{\porIHConstant}$ for infinitely many $\porSecurityParameter$, a contradiction.
		\end{itemize}
	\end{remark}

	\begin{remark}[One-way puzzles as one-way relations]\label{rem:relational-view}
		A \pqowpuzz{} defines the relation $\{(\porPuzzle,\porSolution):\Ver(\porSolution,\porPuzzle)=1\}$, whose solved instances are efficiently samplable and whose sampled instances are hard to solve.
		This reading is already implicit in~\cite{KT24}.
		For a \ppt{} sampler the two properties give a one-way function (Remark~\ref{rem:quantum-sampler}), because the coins of the sampler are an efficiently checkable witness.
		A quantum sampler has no coins, and the only remaining witness is the solution, whose membership in the relation need not be efficiently decidable.
		A \pqowpuzz{} is thus a one-way function with the efficient map from preimages to images replaced by a jointly samplable relation without an efficient membership test.
		Quantum-computable one-way functions~\cite{KQT25} lie in between: they keep a map from preimages to images, computed by a \qpt{} algorithm, so their membership test is efficient but quantum.
		\begin{itemize}
			\item \emph{What the proof of Theorem~\ref{thm:main} uses.}
			Only this relational structure.
			Lemma~\ref{lem:relation} turns the puzzle into the relations $\porHardRelation^{\porPuzzleBucketIndex,\porOutcomeBucketIndex,\porPuzzleHash}$ of~\eqref{eq:relation}, which are hard to satisfy on uniformly random challenges $\porHashedPuzzle$.
			This is the property that a one-way permutation provides in the interactive hashing argument of~\cite{NOVY98}, where a witness for $\porHashedPuzzle$ is a preimage.
			The extractor of~\cite{CHV26} never tests membership (Remark~\ref{rem:chv-use}), so a relation without an efficient membership test can take the place of the permutation.
			\item \emph{Where the missing test reappears.}
			The offline verifiers of \ivqts{} and \ivpors{} are inefficient because they must decide the membership that the puzzle does not decide efficiently.
			By Corollary~\ref{cor:characterization}, this inefficiency is inherent to the whole class, not an artifact of the construction.
			\item \emph{A caution.}
			The analogy with one-way functions holds only for arguments that never test membership.
			Kondapaneni, Lu, Tyner and Wichs~\cite{KLTW26} show that direct-product amplification, which holds for one-way functions, fails for efficiently sampled, inefficiently verified puzzles.
		\end{itemize}
	\end{remark}

\section{From post-quantum one-way puzzles to qubit tests}\label{sec:construction}
	We prove Theorem~\ref{thm:main}.
	Starting from an arbitrary puzzle of Definition~\ref{def:puzzle}, the following construction gives an \ivqt{} without assuming an efficiently verifiable relation, a regular puzzle distribution or a uniform puzzle marginal.
	All inefficient checks are deferred until after the interaction.
	Section~\ref{sec:completeness} proves completeness and Section~\ref{sec:soundness} proves virtual-input hiding, which together give Theorem~\ref{thm:main}.
	Section~\ref{sec:qubit-tests} then turns every \ivqt{}, and in particular this one, into an \IVPoR{}.
	\subsection{Building blocks}

		\paragraph{Interactive hashing.}
			Phase~A1 of Protocol~\ref{protocol:por} runs Protocol~\ref{protocol:ih} coherently, with input length $\porPuzzleBucketIndex$ and the hashed puzzle as the sender's input.
			We use its security through Theorem~\ref{thm:chv}, in the single-state form of Remark~\ref{rem:chv-use}: for any relation $\porHardRelation\subseteq\{0,1\}^\porPuzzleBucketIndex\times\{0,1\}^{\porOutcomeLength}$, if an efficient sender produces witnesses for both output points with probability at least an inverse polynomial $\porInversionProbability$, then the extractor, on a uniform input $\porHashedPuzzle$, outputs a witness in $\porHardRelation_\porHashedPuzzle$ with probability greater than $\frac12(\porInversionProbability/\porPuzzleBucketIndex)^{\porIHConstant}$.

		\paragraph{Coherent sampler.}
			Let $(\Samp,\Ver)$ be the \pqowpuzz{} of Definition~\ref{def:puzzle}.
			The sampler $\Samp(1^\porSecurityParameter)$ is a quantum circuit.
			Defer all of its intermediate measurements to the end, by the principle of deferred measurement: each one is replaced by a CNOT onto a fresh record qubit, and all working registers are retained.
			If needed, realify the circuit by representing the real and imaginary parts of the amplitudes in one extra qubit.
			The result is a unitary $\porSamplerUnitary$ on $\porOutcomeLength=\porOutcomeLength(\porSecurityParameter)=\poly(\porSecurityParameter)$ qubits.
			$\Samp$ is equivalent to applying $\porSamplerUnitary$ to $\ket{0^\porOutcomeLength}$ and then measuring all qubits in the computational basis.
			Just before this measurement the state is
			\begin{equation}
				\ket\porSamplerState=\porSamplerUnitary\ket{0^\porOutcomeLength}=\sum_{\porSampleOutcome\in\{0,1\}^\porOutcomeLength}\porAmplitude_\porSampleOutcome\ket \porSampleOutcome \; ,
				\qquad \porAmplitude_\porSampleOutcome\in\mathbb R \; ,\qquad\sum_\porSampleOutcome\porAmplitude_\porSampleOutcome^2=1 \; .
				\label{eq:psi}
			\end{equation}
			Each basis string $\porSampleOutcome$ consists of the contents $\porSolution(\porSampleOutcome)$ of the solution output register of $\Samp$, the contents $\porPuzzle(\porSampleOutcome)$ of its puzzle output register, and the contents of all remaining registers (measurement records, workspace and the realification qubit).
			Write $\porPuzzleLength=|\porPuzzle(\porSampleOutcome)|$ for the length of the puzzle register.
			Measuring $\ket\porSamplerState$ yields $\porSampleOutcome$ with probability
			\begin{equation}
				\porOutcomeProbability(\porSampleOutcome)=\porAmplitude_\porSampleOutcome^2 \; ,
			\end{equation}
			and $\Samp$ outputs $(\porSolution(\porSampleOutcome),\porPuzzle(\porSampleOutcome))$; neither deferring the measurements nor realification changes this output distribution.
			Hence the puzzle marginal of the honest sampler is
			\begin{equation}
				\porPuzzleProbability(\porPuzzle)=\Pr_{(\porSolution',\porPuzzle')\leftarrow\Samp(1^\porSecurityParameter)}[\porPuzzle'=\porPuzzle]=\sum_{\porSampleOutcome:\porPuzzle(\porSampleOutcome)=\porPuzzle}\porOutcomeProbability(\porSampleOutcome) \; .
			\end{equation}
			Thus $\porOutcomeProbability(\porSampleOutcome)\leq \porPuzzleProbability(\porPuzzle(\porSampleOutcome))$.
			All gates in the realified circuit have algebraic entries.
			Exact simulation of the finite circuit and comparisons of real algebraic numbers are computable classically without a time bound.
			This is important: neither probability bucketing nor amplitude-sign computation is performed by $\porOnlineVerifier$.
			For the completeness analysis we first consider an exact execution of the specified algebraic circuit, including the final measurement.
			If the physical gate convention requires approximation, compile the honest circuit to negligible total implementation error $\porImplementationError=\negl(\porSecurityParameter)$ in trace distance (and hence in total variation distance of the complete classical execution, including the verifier tape).
			This follows by the hybrid bound for polynomially many operations with negligible per-operation error.
			The offline verifier continues to use the exact algebraic circuit to define its probability buckets and predicates in both executions.
			All comparisons between exact and implemented executions below are made at the level of joint event probabilities; no uniform conditional approximation on rare individual transcripts is assumed.

			\begin{lemma}[No heavy puzzle]\label{lem:heavy}
				The maximum puzzle probability $\max_\porPuzzle \porPuzzleProbability(\porPuzzle)$ is negligible.
			\end{lemma}
			\begin{proof}
				An adversary independently samples $(\porSolution',\porPuzzle')$ and returns $\porSolution'$ on challenge $\porPuzzle$.
				Its success is at least
				\begin{align}
					\Pr[\porPuzzle=\porPuzzle',\ \Ver(\porSolution',\porPuzzle')=1]
					&\geq\Pr[\porPuzzle=\porPuzzle']-\Pr[\Ver(\porSolution',\porPuzzle')=0]\\
					&\geq\sum_\porPuzzle \porPuzzleProbability(\porPuzzle)^2-\negl(\porSecurityParameter) \; .
				\end{align}
				By one-wayness, $\sum_\porPuzzle \porPuzzleProbability(\porPuzzle)^2$ is negligible.
				Since $(\max_\porPuzzle \porPuzzleProbability(\porPuzzle))^2\leq\sum_\porPuzzle \porPuzzleProbability(\porPuzzle)^2$, the result follows.
			\end{proof}

		\paragraph{Probability buckets and uniform-challenge relations.}

		\begin{definition}[Probability buckets]\label{def:buckets}
			Let $(\Samp,\Ver)$ be a \pqowpuzz{} with coherent sampler state~\eqref{eq:psi}, outcome probabilities $\porOutcomeProbability$ and puzzle marginal $\porPuzzleProbability$.
			For integers $\porPuzzleBucketIndex,\porOutcomeBucketIndex\geq0$, the \emph{puzzle bucket} $\porPuzzleBucket_\porPuzzleBucketIndex$, the \emph{outcome bucket} $\porOutcomeBucket_\porOutcomeBucketIndex$, the \emph{good bucket} $\porGoodBucket_{\porPuzzleBucketIndex,\porOutcomeBucketIndex}$ and its \emph{mass} $\porBucketMass_{\porPuzzleBucketIndex,\porOutcomeBucketIndex}$ are
			\begin{align}
				\porPuzzleBucket_\porPuzzleBucketIndex&=\{\porPuzzle:2^{-(\porPuzzleBucketIndex+1)}<\porPuzzleProbability(\porPuzzle)\leq2^{-\porPuzzleBucketIndex}\} \; ,\\
				\porOutcomeBucket_\porOutcomeBucketIndex&=\{\porSampleOutcome:2^{-(\porOutcomeBucketIndex+1)}<\porOutcomeProbability(\porSampleOutcome)\leq2^{-\porOutcomeBucketIndex}\} \; ,\\
				\porGoodBucket_{\porPuzzleBucketIndex,\porOutcomeBucketIndex}&=\{\porSampleOutcome\in \porOutcomeBucket_\porOutcomeBucketIndex:\porPuzzle(\porSampleOutcome)\in \porPuzzleBucket_\porPuzzleBucketIndex,\ \Ver(\porSolution(\porSampleOutcome),\porPuzzle(\porSampleOutcome))=1\} \; ,\\
				\porBucketMass_{\porPuzzleBucketIndex,\porOutcomeBucketIndex}&=\sum_{\porSampleOutcome\in \porGoodBucket_{\porPuzzleBucketIndex,\porOutcomeBucketIndex}}\porOutcomeProbability(\porSampleOutcome) \; .
			\end{align}
			Thus $\porBucketMass_{\porPuzzleBucketIndex,\porOutcomeBucketIndex}$ is the probability that measuring $\ket\porSamplerState$ yields a valid outcome in the bucket pair $(\porPuzzleBucketIndex,\porOutcomeBucketIndex)$.
			The \emph{puzzle-bucket count} $\porPuzzleBucketCount$ and the \emph{outcome-bucket count} $\porOutcomeBucketCount$ are the least powers of two with $\porPuzzleBucketCount\geq \porPuzzleLength+\porSecurityParameter+1$ and $\porOutcomeBucketCount\geq \porOutcomeLength+\porSecurityParameter+1$; both are polynomial in $\porSecurityParameter$.
			Put $\porBucketPairCount=\porPuzzleBucketCount\porOutcomeBucketCount$, the number of bucket pairs with $0\leq \porPuzzleBucketIndex<\porPuzzleBucketCount$ and $0\leq \porOutcomeBucketIndex<\porOutcomeBucketCount$.
		\end{definition}
		The puzzle $\porPuzzle(\porSampleOutcome)$ is a function of $\porSampleOutcome$, but its probability $\porPuzzleProbability(\porPuzzle(\porSampleOutcome))$ is not a function of $\porOutcomeProbability(\porSampleOutcome)$.
		It sums $\porOutcomeProbability(\porSampleOutcome')$ over all outcomes $\porSampleOutcome'$ with the same puzzle, that is, over all solutions and workspace contents, so the ratio $\porPuzzleProbability(\porPuzzle(\porSampleOutcome))/\porOutcomeProbability(\porSampleOutcome)$ is at least $1$ and may be exponentially large.
		Protocol~\ref{protocol:por} needs both scales, because each sets the length of a different hash.
		The puzzle bucket $\porPuzzleBucketIndex$ sets the output length of the puzzle hash $\porPuzzleHash$ in step~\ref{step:phi}.
		Since $\porPuzzleBucket_\porPuzzleBucketIndex$ has fewer than $2^{\porPuzzleBucketIndex+1}$ puzzles, a uniform $\porPuzzleBucketIndex$-bit value has at most two preimages in $\porPuzzleBucket_\porPuzzleBucketIndex$ on average, and each puzzle in $\porPuzzleBucket_\porPuzzleBucketIndex$ has probability more than half the probability $2^{-\porPuzzleBucketIndex}$ of a uniform challenge (Lemma~\ref{lem:relation}).
		The outcome bucket $\porOutcomeBucketIndex$ sets the output length $\porIsolationHashLength=\porOutcomeBucketIndex-\porPuzzleBucketIndex+24$ of the isolation hash $\porIsolationHash$ in step~\ref{step:g}.
		A puzzle in $\porPuzzleBucket_\porPuzzleBucketIndex$ has fewer than $2^{\porOutcomeBucketIndex-\porPuzzleBucketIndex+1}$ outcomes in $\porOutcomeBucket_\porOutcomeBucketIndex$, so $\porIsolationHash$ isolates one outcome on each side of the interactive hashing (Lemma~\ref{lem:iso}).
		The two isolated outcomes then lie in the same outcome bucket, so their probabilities are within a factor $2$ of each other, and the hidden qubit is nearly balanced (Lemma~\ref{lem:honest}).

		\begin{lemma}[Heavy bucket]\label{lem:bucket}
			Let $(\Samp,\Ver)$ be a \pqowpuzz{}, and let $\porBucketMass_{\porPuzzleBucketIndex,\porOutcomeBucketIndex}$, $\porPuzzleBucketCount$, $\porOutcomeBucketCount$ and $\porBucketPairCount$ be as in Definition~\ref{def:buckets}.
			For all sufficiently large $\porSecurityParameter$ there is a pair $(\porPuzzleBucketIndex,\porOutcomeBucketIndex)$ with $2\leq \porPuzzleBucketIndex<\porPuzzleBucketCount$, $\porPuzzleBucketIndex\leq \porOutcomeBucketIndex<\porOutcomeBucketCount$ and $\porBucketMass_{\porPuzzleBucketIndex,\porOutcomeBucketIndex}\geq3/(4\porBucketPairCount)$.
		\end{lemma}
		\begin{proof}
			Every puzzle with $\porPuzzleProbability(\porPuzzle)>2^{-\porPuzzleBucketCount}$ lies in some $\porPuzzleBucket_\porPuzzleBucketIndex$ with $\porPuzzleBucketIndex<\porPuzzleBucketCount$, and every string with $\porOutcomeProbability(\porSampleOutcome)>2^{-\porOutcomeBucketCount}$ lies in some $\porOutcomeBucket_\porOutcomeBucketIndex$ with $\porOutcomeBucketIndex<\porOutcomeBucketCount$.
			There are at most $2^\porPuzzleLength$ puzzles and at most $2^\porOutcomeLength$ strings, so the mass of the remaining strings is at most
			\begin{equation}
				2^\porPuzzleLength2^{-\porPuzzleBucketCount}+2^\porOutcomeLength2^{-\porOutcomeBucketCount}\leq2^{-\porSecurityParameter-1}+2^{-\porSecurityParameter-1}=2^{-\porSecurityParameter} \; .
			\end{equation}
			By correctness, invalid outcomes have negligible mass, so
			\begin{equation}
				\sum_{\porPuzzleBucketIndex<\porPuzzleBucketCount,\porOutcomeBucketIndex<\porOutcomeBucketCount}\porBucketMass_{\porPuzzleBucketIndex,\porOutcomeBucketIndex}\geq1-2^{-\porSecurityParameter}-\negl(\porSecurityParameter) \; .
			\end{equation}
			There are $\porBucketPairCount$ terms, so for sufficiently large $\porSecurityParameter$ some pair has $\porBucketMass_{\porPuzzleBucketIndex,\porOutcomeBucketIndex}\geq3/(4\porBucketPairCount)>0$.
			Its bucket $\porGoodBucket_{\porPuzzleBucketIndex,\porOutcomeBucketIndex}$ is therefore nonempty; let $\porSampleOutcome$ be one of its elements.
			Then $2^{-(\porOutcomeBucketIndex+1)}<\porOutcomeProbability(\porSampleOutcome)\leq \porPuzzleProbability(\porPuzzle(\porSampleOutcome))\leq2^{-\porPuzzleBucketIndex}$, so $\porOutcomeBucketIndex\geq \porPuzzleBucketIndex$.
			Moreover $\porPuzzleProbability(\porPuzzle(\porSampleOutcome))>2^{-(\porPuzzleBucketIndex+1)}$, and by Lemma~\ref{lem:heavy} this is impossible for $\porPuzzleBucketIndex\leq1$ once $\max_\porPuzzle \porPuzzleProbability(\porPuzzle)<1/4$, so $\porPuzzleBucketIndex\geq2$ for sufficiently large $\porSecurityParameter$.
		\end{proof}

		Let $\porPuzzleHash:\{0,1\}^\porPuzzleLength\to\{0,1\}^\porPuzzleBucketIndex$ be a three-wise independent hash function.
		For all required input and output lengths, we use a uniformly random binary affine map: each row of its matrix and each offset bit is independently uniform.
		This family is three-wise independent because any three distinct binary input strings, augmented by a final constant coordinate $1$, are linearly independent over $\field_2$.
		This also permits output lengths exceeding input lengths.
		Descriptions, sampling and evaluation are polynomial time.

		For fixed $\porPuzzleBucketIndex,\porOutcomeBucketIndex,\porPuzzleHash$ define the relation
		\begin{equation}
			\porHardRelation^{\porPuzzleBucketIndex,\porOutcomeBucketIndex,\porPuzzleHash}_\porHashedPuzzle=\{\porSampleOutcome\in \porGoodBucket_{\porPuzzleBucketIndex,\porOutcomeBucketIndex}:\porPuzzleHash(\porPuzzle(\porSampleOutcome))=\porHashedPuzzle\} \; .
			\label{eq:relation}
		\end{equation}

		\begin{lemma}[Hardness under uniform challenges]\label{lem:relation}
			For every polynomial-length sequence of choices $\porPuzzleBucketIndex,\porOutcomeBucketIndex,\porPuzzleHash$ and every nonuniform \qpt{} algorithm $\porPuzzleAdversary$ with polynomial-size quantum advice, the adversary class of Definition~\ref{def:puzzle},
			\begin{equation}
				\porUniformInversionProbability:=\Pr_{\porHashedPuzzle\leftarrow \porUniformDistribution_\porPuzzleBucketIndex}[\porPuzzleAdversary(\porHashedPuzzle)\in\porHardRelation^{\porPuzzleBucketIndex,\porOutcomeBucketIndex,\porPuzzleHash}_\porHashedPuzzle]=\negl(\porSecurityParameter) \; .
			\end{equation}
		\end{lemma}
		\begin{proof}
			Fix $\porPuzzleBucketIndex,\porOutcomeBucketIndex,\porPuzzleHash$ and write $\porHardRelation_\porHashedPuzzle$ for $\porHardRelation^{\porPuzzleBucketIndex,\porOutcomeBucketIndex,\porPuzzleHash}_\porHashedPuzzle$.
			Consider the following inverter for the original puzzle.
			On input a puzzle $\porPuzzle$, it computes $\porHashedPuzzle=\porPuzzleHash(\porPuzzle)$, runs $\porPuzzleAdversary(\porHashedPuzzle)$ once to obtain an outcome string $\porSampleOutcome'$, and returns its solution part $\porSolution(\porSampleOutcome')$.

			\emph{When the inverter succeeds.}
			Suppose that $\porSampleOutcome'\in\porHardRelation_{\porPuzzleHash(\porPuzzle)}$ and $\porPuzzle(\porSampleOutcome')=\porPuzzle$.
			Since $\porHardRelation_{\porPuzzleHash(\porPuzzle)}\subseteq\porGoodBucket_{\porPuzzleBucketIndex,\porOutcomeBucketIndex}$, the definition of the good bucket gives $\Ver(\porSolution(\porSampleOutcome'),\porPuzzle(\porSampleOutcome'))=1$, that is, $\Ver(\porSolution(\porSampleOutcome'),\porPuzzle)=1$, so the inverter succeeds.
			Both conditions are needed.
			The first alone says only that the puzzle $\porPuzzle(\porSampleOutcome')$ has the same hash as $\porPuzzle$, and a solution of a different puzzle with the same hash is of no use.

			\emph{The probability of this event.}
			The puzzle $\porPuzzle$ is distributed according to $\porPuzzleProbability$, and $\porPuzzleAdversary$ sees $\porPuzzle$ only through $\porPuzzleHash(\porPuzzle)$.
			Hence the success probability of the inverter is at least
			\begin{equation}
				\sum_{\porPuzzle}\porPuzzleProbability(\porPuzzle)\sum_{\substack{\porSampleOutcome'\in\porHardRelation_{\porPuzzleHash(\porPuzzle)}\\ \porPuzzle(\porSampleOutcome')=\porPuzzle}}\Pr[\porPuzzleAdversary(\porPuzzleHash(\porPuzzle))=\porSampleOutcome'] \; .
				\label{eq:inverter-success}
			\end{equation}
			Regroup this sum by the hash value $\porHashedPuzzle=\porPuzzleHash(\porPuzzle)$.
			Every $\porSampleOutcome'\in\porHardRelation_\porHashedPuzzle$ satisfies $\porPuzzleHash(\porPuzzle(\porSampleOutcome'))=\porHashedPuzzle$, so it appears in~\eqref{eq:inverter-success} exactly once, for the puzzle $\porPuzzle=\porPuzzle(\porSampleOutcome')$, with weight $\porPuzzleProbability(\porPuzzle(\porSampleOutcome'))$.
			Therefore~\eqref{eq:inverter-success} equals
			\begin{equation}
				\sum_{\porHashedPuzzle\in\{0,1\}^\porPuzzleBucketIndex}\ \sum_{\porSampleOutcome'\in\porHardRelation_\porHashedPuzzle}
				\porPuzzleProbability(\porPuzzle(\porSampleOutcome'))\Pr[\porPuzzleAdversary(\porHashedPuzzle)=\porSampleOutcome'] \; .
				\label{eq:inverter-regrouped}
			\end{equation}

			\emph{Comparison with uniform challenges.}
			Every $\porSampleOutcome'\in\porHardRelation_\porHashedPuzzle$ lies in $\porGoodBucket_{\porPuzzleBucketIndex,\porOutcomeBucketIndex}$, so its puzzle lies in $\porPuzzleBucket_\porPuzzleBucketIndex$ and $\porPuzzleProbability(\porPuzzle(\porSampleOutcome'))>2^{-(\porPuzzleBucketIndex+1)}$.
			Replacing every weight in~\eqref{eq:inverter-regrouped} by this lower bound and summing over $\porSampleOutcome'$ gives
			\begin{equation}
				\eqref{eq:inverter-regrouped}
				\geq 2^{-(\porPuzzleBucketIndex+1)}\sum_{\porHashedPuzzle\in\{0,1\}^\porPuzzleBucketIndex}\Pr[\porPuzzleAdversary(\porHashedPuzzle)\in\porHardRelation_\porHashedPuzzle]
				=2^{-(\porPuzzleBucketIndex+1)}\cdot2^\porPuzzleBucketIndex\porUniformInversionProbability
				=\frac{\porUniformInversionProbability}{2} \; ,
			\end{equation}
			where the middle equality holds because $\porUniformInversionProbability$ is the average of $\Pr[\porPuzzleAdversary(\porHashedPuzzle)\in\porHardRelation_\porHashedPuzzle]$ over the $2^\porPuzzleBucketIndex$ values of $\porHashedPuzzle$.
			In words, a uniform challenge gives each hash value $\porHashedPuzzle$ weight $2^{-\porPuzzleBucketIndex}$.
			In the inverter, an output $\porSampleOutcome'\in\porHardRelation_\porHashedPuzzle$ of $\porPuzzleAdversary(\porHashedPuzzle)$ is useful only if the sampled puzzle is $\porPuzzle(\porSampleOutcome')$, which happens with probability more than $2^{-(\porPuzzleBucketIndex+1)}$, half of that weight.
			Hash values with $\porHardRelation_\porHashedPuzzle=\emptyset$ contribute nothing on either side.
			In particular, the argument does not need the hash $\porPuzzleHash(\porPuzzle)$ of a sampled puzzle $\porPuzzle$ to be close to uniform.

			\emph{Efficiency.}
			The inverter is a nonuniform \qpt{} algorithm with the quantum advice of $\porPuzzleAdversary$: computing $\porPuzzleHash(\porPuzzle)$ and reading $\porSolution(\porSampleOutcome')$ off the output are classical polynomial-time steps, and the fixed parameters $\porPuzzleBucketIndex,\porOutcomeBucketIndex,\porPuzzleHash$ are included in its classical advice.
			One-wayness of $(\Samp,\Ver)$ against this class implies the claim.
			For uniform adversaries, which cannot hold the parameters as advice, see Remark~\ref{rem:other-models}.
		\end{proof}

	\subsection{The protocol}

		Fix constants $\porIsolationTolerance=10^{-4}$ and $\porIsolationConstant=2^{24}$.
		Protocol~\ref{protocol:por} uses the coherent sampler state~\eqref{eq:psi}, the buckets and counts of Definition~\ref{def:buckets}, and Protocol~\ref{protocol:ih}.
		Its two hashes $\porPuzzleHash$ and $\porIsolationHash$ are uniformly random binary affine maps, which form a three-wise independent family, as shown above.

		\begin{algorithm}[H]
			\caption{Qubit test from a \pqowpuzz{} $(\Samp,\Ver)$}
			\label{protocol:por}

			\vspace{0.25cm}

			All message lengths are public and polynomial.
			Missing or malformed prover messages are replaced by fixed legal ones, so every execution produces a transcript of the fixed format.

			\vspace{0.25cm}

			\textbf{Setup}

			\vspace{-0.15cm}

			\begin{enumerate}[series=por]
				\item
				The verifier samples $\porPuzzleBucketIndex\leftarrow\{0,\ldots,\porPuzzleBucketCount-1\}$, $\porOutcomeBucketIndex\leftarrow\{0,\ldots,\porOutcomeBucketCount-1\}$, uniform and independent.
				If $\porPuzzleBucketIndex<2$ or $\porOutcomeBucketIndex<\porPuzzleBucketIndex$, the parties run a fixed dummy interaction of the same format, and $\porOfflineVerifier$ sets $\CE=0$ in step~\ref{step:ce}.
			\end{enumerate}

			\vspace{-0.15cm}

			\textbf{Phase A1: interactive hashing}

			\vspace{-0.15cm}

			\begin{enumerate}[resume=por]
				\item\label{step:phi}
				The verifier samples a uniformly random affine map $\porPuzzleHash:\{0,1\}^\porPuzzleLength\to\{0,1\}^\porPuzzleBucketIndex$, given by a uniformly random binary $\porPuzzleBucketIndex\times\porPuzzleLength$ matrix and a uniformly random offset in $\{0,1\}^\porPuzzleBucketIndex$, and sends the matrix and the offset.

				\item
				The prover prepares $\ket\porSamplerState$.
				The parties run Protocol~\ref{protocol:ih} with input length $\porPuzzleBucketIndex$, with the prover as the sender on input $\porPuzzleHash(\porPuzzle(\porSampleOutcome))$, held coherently.
				On each row $\porHashRow_\porRowIndex$, the prover coherently computes $\porHashRow_\porRowIndex\cdot \porPuzzleHash(\porPuzzle(\porSampleOutcome))$, measures this bit and sends it as $\porIHResponses_\porRowIndex$.
				Let $(\porHashedPuzzle_0,\porHashedPuzzle_1)$ be the common output, and let $\porBranchIndex(\porSampleOutcome)$ be the index of $\porPuzzleHash(\porPuzzle(\porSampleOutcome))$ in this pair, extended arbitrarily when $\porPuzzleHash(\porPuzzle(\porSampleOutcome))\notin\{\porHashedPuzzle_0,\porHashedPuzzle_1\}$.
				The prover uncomputes its temporary workspace, keeping only the $\porSampleOutcome$ register.
			\end{enumerate}

			\vspace{-0.15cm}

			\textbf{Phase A2: isolation}

			\vspace{-0.15cm}

			\begin{enumerate}[resume=por]
				\item\label{step:g}
				Let $\porIsolationHashLength=\porOutcomeBucketIndex-\porPuzzleBucketIndex+24$.
				The verifier samples a uniformly random affine map $\porIsolationHash:\{0,1\}^\porOutcomeLength\to\{0,1\}^{\porIsolationHashLength}$, given by a uniformly random binary $\porIsolationHashLength\times\porOutcomeLength$ matrix and a uniformly random offset in $\{0,1\}^\porIsolationHashLength$, and sends the matrix and the offset.

				\item\label{step:v}
				The prover coherently computes $\porIsolationHash(\porSampleOutcome)$, measures it and sends the result $\porIsolationHashValue$.
				Let $\porIsolationPrefix$ be the transcript so far.
			\end{enumerate}

			\vspace{-0.15cm}

			\textbf{Phase A3: hidden qubit}

			\vspace{-0.15cm}

			\begin{enumerate}[resume=por]
				\item\label{step:r}
				The verifier samples $\porInnerProductChallenge_0,\porInnerProductChallenge_1\leftarrow\{0,1\}^\porOutcomeLength$ and sends them.

				\item\label{step:hadamard}
				The prover coherently computes $\porInnerProductChallenge_{\porBranchIndex(\porSampleOutcome)}\cdot \porSampleOutcome$ into a fresh qubit and uncomputes its workspace.
				It applies $\porHadamard^{\otimes \porOutcomeLength}$ to the $\porSampleOutcome$ register, measures it and sends the outcome $\porHadamardOutcome$.
				It keeps the fresh qubit.
			\end{enumerate}

			\vspace{-0.15cm}

			\textbf{Phase B: CHSH test}

			\vspace{-0.15cm}

			\begin{enumerate}[resume=por]
				\item
				The verifier samples $\porCHSHChallenge\leftarrow\{0,1\}$ and sends it.

				\item
				The prover measures the kept qubit with the observable $\porCHSHObservable_\porCHSHChallenge=(\porPauliZ+(-1)^\porCHSHChallenge \porPauliX)/\sqrt2$, where $\porPauliZ,\porPauliX$ are Pauli operators, and sends the outcome $\porOutputBit$ (eigenvalue $(-1)^\porOutputBit$).
			\end{enumerate}
		\end{algorithm}

		\begin{algorithm}[H]
			\addtocounter{algorithm}{-1}
			\renewcommand{\theHalgorithm}{\arabic{algorithm}.cont}
			\caption{Qubit test from a \pqowpuzz{} $(\Samp,\Ver)$, continued}

			\vspace{0.25cm}

			\textbf{Offline verification by $\porOfflineVerifier$}

			\vspace{-0.15cm}

			\begin{enumerate}[resume=por]
				\item\label{step:ce}
				Compute the isolation cell
				\begin{equation*}
					\porIsolationCell_\porIsolationPrefix=\{\porSampleOutcome:\porPuzzleHash(\porPuzzle(\porSampleOutcome))\in\{\porHashedPuzzle_0,\porHashedPuzzle_1\},\ \porIsolationHash(\porSampleOutcome)=\porIsolationHashValue\} \; .
				\end{equation*}
				Set $\CE=1$ if there are $\porSampleOutcome_0,\porSampleOutcome_1\in \porIsolationCell_\porIsolationPrefix\cap \porGoodBucket_{\porPuzzleBucketIndex,\porOutcomeBucketIndex}$ with $\porPuzzleHash(\porPuzzle(\porSampleOutcome_\porBranchIndex))=\porHashedPuzzle_\porBranchIndex$ for $\porBranchIndex=0,1$ and
				\begin{equation}
					\sum_{\porSampleOutcome\in \porIsolationCell_\porIsolationPrefix\setminus\{\porSampleOutcome_0,\porSampleOutcome_1\}}\porOutcomeProbability(\porSampleOutcome)
					\leq\porIsolationTolerance\min\{\porOutcomeProbability(\porSampleOutcome_0),\porOutcomeProbability(\porSampleOutcome_1)\} \; ,
					\label{eq:ce}
				\end{equation}
				and $\CE=0$ otherwise.

				\item\label{step:win}
				If $\CE=1$, compute
				\begin{align}
					\porVirtualInput&=(\porInnerProductChallenge_0\cdot \porSampleOutcome_0)\oplus(\porInnerProductChallenge_1\cdot \porSampleOutcome_1) \; ,\\
					\porRelativeSign&=\ind\{\porAmplitude_{\porSampleOutcome_0}\porAmplitude_{\porSampleOutcome_1}<0\} \; ,\\
					\porVirtualOutput&=\begin{cases}\porInnerProductChallenge_0\cdot \porSampleOutcome_0 \; ,&\porVirtualInput=0 \; ,\\
						\porHadamardOutcome\cdot(\porSampleOutcome_0\oplus \porSampleOutcome_1)\oplus \porRelativeSign \; ,&\porVirtualInput=1 \; ,
					\end{cases}
					\label{eq:virtual}
				\end{align}
				and set $\win=1$ if $\porOutputBit\oplus \porVirtualOutput=\porVirtualInput\porCHSHChallenge$, and $\win=0$ otherwise.
				Output $\CE$ and $\win$.
			\end{enumerate}
		\end{algorithm}

		The online verifier only samples and sends uniformly random challenges.
		The offline verifier outputs $\CE$ and $\win$, as in Definition~\ref{def:qubit-test}, rather than an accept/reject decision; Section~\ref{sec:qubit-tests} adds the acceptance step.
		It never evaluates $\porPuzzleProbability$, $\porOutcomeProbability$, $\porAmplitude$ or $\Ver$; all such computations are made by $\porOfflineVerifier$ after the interaction.
		No continuation decision is communicated to the prover, and all challenges are sampled regardless of $\CE$.
		The quantities $\porVirtualInput$, $\porRelativeSign$ and $\porVirtualOutput$ are computed retrospectively and are never sent to the prover; on noncontinuing prefixes define them arbitrarily.
		Write $\porIsolationRangeSize=2^\porIsolationHashLength=\porIsolationConstant2^{\porOutcomeBucketIndex-\porPuzzleBucketIndex}$ for the size of the range of $\porIsolationHash$.

		The hidden-input construction of Phase~A3 follows the computational CHSH approach of \cite{MA26shbc}, which builds on the hidden-qubit step of~\cite{BGKM+23}, with an explicit correction for the relative signs of the isolated amplitudes.

		\paragraph{Honest states.}
			After Phase A1 the honest residual state is proportional to
			\begin{equation}
				\sum_{\porSampleOutcome:\porPuzzleHash(\porPuzzle(\porSampleOutcome))\in\{\porHashedPuzzle_0,\porHashedPuzzle_1\}}\porAmplitude_\porSampleOutcome\ket \porSampleOutcome \; ,
			\end{equation}
			and $\porBranchIndex(\porSampleOutcome)$ is efficiently computable on its support.
			For a prefix $\porIsolationPrefix$ through step~\ref{step:v}, let
			\begin{equation}
				\porCellMass_\porIsolationPrefix=\sum_{\porSampleOutcome\in \porIsolationCell_\porIsolationPrefix}\porOutcomeProbability(\porSampleOutcome)
			\end{equation}
			be the mass of its isolation cell.
			If $\porIsolationPrefix$ has nonzero probability, the honest residual state after Phase A2 is
			\begin{equation}
				\ket{\porSamplerState_\porIsolationPrefix}=\porCellMass_\porIsolationPrefix^{-1/2}\sum_{\porSampleOutcome\in \porIsolationCell_\porIsolationPrefix}\porAmplitude_\porSampleOutcome\ket \porSampleOutcome \; .
				\label{eq:cellstate}
			\end{equation}

	\subsection{Completeness}\label{sec:completeness}

		\paragraph{Retrospective continuation.}
			The pair $(\porSampleOutcome_0,\porSampleOutcome_1)$ in step~\ref{step:ce} is unique when it exists: both of its probabilities are positive, and by~\eqref{eq:ce} every other probability in the cell is strictly smaller than either of them.

			\begin{lemma}[Coherent isolation completeness]\label{lem:iso}
				For the honest prover, for sufficiently large $\porSecurityParameter$,
				\begin{equation}
					\Pr[\CE]\geq\porHonestContinuationLowerBound:=\frac{1}{32\porIsolationConstant\porBucketPairCount^3} \; .
					\label{eq:gamma0}
				\end{equation}
			\end{lemma}
			\begin{proof}
				By Lemma~\ref{lem:bucket}, fix a bucket pair with $\porBucketMass:=\porBucketMass_{\porPuzzleBucketIndex,\porOutcomeBucketIndex}\geq3/(4\porBucketPairCount)$, and let $\porGoodBucket=\porGoodBucket_{\porPuzzleBucketIndex,\porOutcomeBucketIndex}$ and $\porGoodOutcomeCount=|\porGoodBucket|$.
				By step~\ref{step:ce}, $\CE=1$ needs two openings $\porSampleOutcome_0,\porSampleOutcome_1\in\porGoodBucket$ of the same hash values.
				Both lie in the cell $\porIsolationCell_\porIsolationPrefix$, so they give the same interactive-hashing responses and the same isolation value,
				\begin{equation}
					\porIHMatrix\porPuzzleHash(\porPuzzle(\porSampleOutcome_0))=\porIHMatrix\porPuzzleHash(\porPuzzle(\porSampleOutcome_1))=\porIHResponses \; ,
					\qquad
					\porIsolationHash(\porSampleOutcome_0)=\porIsolationHash(\porSampleOutcome_1)=\porIsolationHashValue \; ,
				\end{equation}
				but they lie on opposite branches: $\porPuzzleHash(\porPuzzle(\porSampleOutcome_\porBranchIndex))=\porHashedPuzzle_\porBranchIndex$ for $\porBranchIndex=0,1$, with $\porHashedPuzzle_0\neq\porHashedPuzzle_1$.
				In particular their hashed puzzles differ, which is impossible if their puzzles coincide.
				Call an unordered pair of strings in $\porGoodBucket$ with distinct puzzles a \emph{candidate pair}; these are the pairs that can become the two openings.
				The proof first shows that there are at least $\porGoodOutcomeCount^2/4$ candidate pairs.
				It then shows that a fixed candidate pair becomes, with noticeable probability over the hashes, two openings of the same hash values whose cell satisfies~\eqref{eq:ce}, and finally sums over candidate pairs.

				\emph{Counting candidate pairs.}
				Every string in $\porGoodBucket\subseteq\porOutcomeBucket_\porOutcomeBucketIndex$ has probability in $(2^{-(\porOutcomeBucketIndex+1)},2^{-\porOutcomeBucketIndex}]$.
				Summing the upper bound over $\porGoodBucket$ gives
				\begin{equation}
					\porBucketMass=\sum_{\porSampleOutcome\in\porGoodBucket}\porOutcomeProbability(\porSampleOutcome)\leq\porGoodOutcomeCount\,2^{-\porOutcomeBucketIndex} \; ,
					\qquad\text{so}\qquad
					\porGoodOutcomeCount\geq\porBucketMass\,2^{\porOutcomeBucketIndex} \; .
				\end{equation}
				Let $\porGoodOutcomeCount_\porPuzzle$ count the strings in $\porGoodBucket$ with puzzle $\porPuzzle$.
				These strings are among the outcomes with puzzle $\porPuzzle$, whose total probability is $\porPuzzleProbability(\porPuzzle)$.
				Summing the lower bound over them gives
				\begin{equation}
					\porGoodOutcomeCount_\porPuzzle\,2^{-(\porOutcomeBucketIndex+1)}\leq\sum_{\substack{\porSampleOutcome\in\porGoodBucket\\\porPuzzle(\porSampleOutcome)=\porPuzzle}}\porOutcomeProbability(\porSampleOutcome)\leq\porPuzzleProbability(\porPuzzle) \; ,
					\qquad\text{so}\qquad
					\porGoodOutcomeCount_\porPuzzle\leq2^{\porOutcomeBucketIndex+1}\porPuzzleProbability(\porPuzzle) \; .
				\end{equation}
				Dividing the second bound by the first, the factors $2^{\porOutcomeBucketIndex}$ cancel, and with $\porBucketMass\geq3/(4\porBucketPairCount)$,
				\begin{equation}
					\frac{\max_\porPuzzle \porGoodOutcomeCount_\porPuzzle}{\porGoodOutcomeCount}
					\leq\frac{2^{\porOutcomeBucketIndex+1}\max_\porPuzzle\porPuzzleProbability(\porPuzzle)}{\porBucketMass\,2^{\porOutcomeBucketIndex}}
					=\frac{2\max_\porPuzzle \porPuzzleProbability(\porPuzzle)}{\porBucketMass}
					\leq\frac{8\porBucketPairCount}{3}\max_\porPuzzle\porPuzzleProbability(\porPuzzle)
					=\negl(\porSecurityParameter) \; ,
					\label{eq:puzzle-share}
				\end{equation}
				where the last step holds because $\porBucketPairCount$ is polynomial and $\max_\porPuzzle\porPuzzleProbability(\porPuzzle)$ is negligible by Lemma~\ref{lem:heavy}.
				In words, no single puzzle accounts for more than a negligible fraction of the strings in $\porGoodBucket$.
				We can now count candidate pairs.
				Of the $\porGoodOutcomeCount^2$ ordered pairs $(\porSampleOutcome,\porSampleOutcome')\in\porGoodBucket\times\porGoodBucket$, exactly $\sum_\porPuzzle\porGoodOutcomeCount_\porPuzzle^2$ have $\porPuzzle(\porSampleOutcome)=\porPuzzle(\porSampleOutcome')$, namely $\porGoodOutcomeCount_\porPuzzle^2$ for each puzzle $\porPuzzle$, including those with $\porSampleOutcome=\porSampleOutcome'$.
				The remaining ordered pairs have distinct puzzles, and each candidate pair appears among them twice, once in each order.
				By~\eqref{eq:puzzle-share}, for sufficiently large $\porSecurityParameter$,
				\begin{equation}
					\sum_\porPuzzle\porGoodOutcomeCount_\porPuzzle^2\leq\max_\porPuzzle\porGoodOutcomeCount_\porPuzzle\cdot\sum_\porPuzzle\porGoodOutcomeCount_\porPuzzle=\porGoodOutcomeCount\max_\porPuzzle\porGoodOutcomeCount_\porPuzzle\leq\frac{\porGoodOutcomeCount^2}{2} \; ,
				\end{equation}
				so the number of candidate pairs is
				\begin{equation}
					\frac{\porGoodOutcomeCount^2-\sum_\porPuzzle\porGoodOutcomeCount_\porPuzzle^2}{2}\geq\frac{\porGoodOutcomeCount^2-\porGoodOutcomeCount^2/2}{2}=\frac{\porGoodOutcomeCount^2}{4} \; .
					\label{eq:candidate-count}
				\end{equation}

				\emph{One candidate pair.}
				Fix a candidate pair $\porSampleOutcome,\porSampleOutcome'$.
				We may pre-sample all verifier rows and $\porIsolationHash$, since their distributions are independent of responses.
				Every matrix $\porIHMatrix$ of Protocol~\ref{protocol:ih} has rank $\porPuzzleBucketIndex-1$, because the first one of its row $\porHashRow_\porRowIndex$ is in position $\porRowIndex$.
				Hence $\ker\porIHMatrix$ contains exactly one nonzero vector $\porIHKernelVector$.
				The last bit of $\porIHKernelVector$ is $1$: otherwise the first $\porPuzzleBucketIndex-1$ coordinates of $\porIHKernelVector$ would be a nonzero solution of an upper-triangular system with ones on the diagonal.
				So the two solutions of $\porIHMatrix\porHashedPuzzle'=\porIHResponses$ differ by $\porIHKernelVector$ and have different last bits.
				For any fixed $\porIHMatrix$, the values $\porPuzzleHash(\porPuzzle(\porSampleOutcome))$ and $\porPuzzleHash(\porPuzzle(\porSampleOutcome'))$ are independent uniform $\porPuzzleBucketIndex$-bit strings, and $\porIsolationHash(\porSampleOutcome)$ and $\porIsolationHash(\porSampleOutcome')$ are independent uniform elements of the range of $\porIsolationHash$, independent of $\porPuzzleHash$.
				Let $\porPairCollisionEvent$ be the event that $\porPuzzleHash(\porPuzzle(\porSampleOutcome))\oplus\porPuzzleHash(\porPuzzle(\porSampleOutcome'))=\porIHKernelVector$ and $\porIsolationHash(\porSampleOutcome)=\porIsolationHash(\porSampleOutcome')$.
				It has probability
				\begin{equation}
					\Pr[\porPairCollisionEvent]=2^{-\porPuzzleBucketIndex}/\porIsolationRangeSize \; .
				\end{equation}
				On this event $\porSampleOutcome$ and $\porSampleOutcome'$ give the same interactive-hashing responses $\porIHResponses=\porIHMatrix\porPuzzleHash(\porPuzzle(\porSampleOutcome))=\porIHMatrix\porPuzzleHash(\porPuzzle(\porSampleOutcome'))$ and the same isolation value $\porIsolationHashValue=\porIsolationHash(\porSampleOutcome)=\porIsolationHash(\porSampleOutcome')$, so they belong to one common cell.
				Their hashed puzzles are the two solutions $\porHashedPuzzle_0,\porHashedPuzzle_1$ of $\porIHMatrix\porHashedPuzzle'=\porIHResponses$, so they are on opposite interactive-hashing branches; that is, they are two openings of the same hash values $(\porIHResponses,\porIsolationHashValue)$.
				Let $\porIsolationPrefix$ be the prefix with these hashes and the responses $(\porIHResponses,\porIsolationHashValue)$, so that this common cell is the isolation cell $\porIsolationCell_\porIsolationPrefix$ of step~\ref{step:ce}, and let
				\begin{equation}
					\porUnwantedMass=\sum_{\porOtherOutcome\in\porIsolationCell_\porIsolationPrefix\setminus\{\porSampleOutcome,\porSampleOutcome'\}}\porOutcomeProbability(\porOtherOutcome)
				\end{equation}
				be the mass of all other strings in $\porIsolationCell_\porIsolationPrefix$, measured by the probabilities $\porOutcomeProbability$ of $\ket\porSamplerState$ and not renormalized to the cell.
				This is the left-hand side of~\eqref{eq:ce} with $(\porSampleOutcome_0,\porSampleOutcome_1)=(\porSampleOutcome,\porSampleOutcome')$.
				By linearity of expectation,
				\begin{equation}
					\E[\porUnwantedMass\mid\porPairCollisionEvent]=\sum_{\porOtherOutcome\neq\porSampleOutcome,\porSampleOutcome'}\porOutcomeProbability(\porOtherOutcome)\Pr[\porOtherOutcome\in\porIsolationCell_\porIsolationPrefix\mid\porPairCollisionEvent] \; ,
				\end{equation}
				and we split the strings $\porOtherOutcome$ by their puzzle; all probabilities below are conditional on $\porIHMatrix$ and $\porPairCollisionEvent$.
				If $\porPuzzle(\porOtherOutcome)\in\{\porPuzzle(\porSampleOutcome),\porPuzzle(\porSampleOutcome')\}$, then $\porPuzzleHash(\porPuzzle(\porOtherOutcome))$ is one of $\porHashedPuzzle_0,\porHashedPuzzle_1$, so $\porOtherOutcome$ passes the $\porPuzzleHash$-condition automatically.
				By three-wise independence of $\porIsolationHash$ on the distinct strings $\porSampleOutcome,\porSampleOutcome',\porOtherOutcome$, it matches the common value $\porIsolationHashValue$ with probability $1/\porIsolationRangeSize$.
				If $\porPuzzle(\porOtherOutcome)\notin\{\porPuzzle(\porSampleOutcome),\porPuzzle(\porSampleOutcome')\}$, then by three-wise independence of $\porPuzzleHash$ on the three distinct puzzles, $\porPuzzleHash(\porPuzzle(\porOtherOutcome))$ is uniform given the two selected $\porPuzzleHash$-values, so it lies in $\{\porHashedPuzzle_0,\porHashedPuzzle_1\}$ with probability $2^{1-\porPuzzleBucketIndex}$; independently, $\porOtherOutcome$ matches $\porIsolationHashValue$ with probability $1/\porIsolationRangeSize$.
				Each probability depends only on the group of $\porOtherOutcome$, so each group contributes its total mass times that probability:
				\begin{equation}
					\begin{aligned}
						\E[\porUnwantedMass\mid\porPairCollisionEvent]
						&=\frac1\porIsolationRangeSize\sum_{\substack{\porOtherOutcome\neq\porSampleOutcome,\porSampleOutcome'\\\porPuzzle(\porOtherOutcome)\in\{\porPuzzle(\porSampleOutcome),\porPuzzle(\porSampleOutcome')\}}}\porOutcomeProbability(\porOtherOutcome)
						+\frac{2^{1-\porPuzzleBucketIndex}}\porIsolationRangeSize\sum_{\porPuzzle(\porOtherOutcome)\notin\{\porPuzzle(\porSampleOutcome),\porPuzzle(\porSampleOutcome')\}}\porOutcomeProbability(\porOtherOutcome)\\
						&\leq\frac{\porPuzzleProbability(\porPuzzle(\porSampleOutcome))+\porPuzzleProbability(\porPuzzle(\porSampleOutcome'))}\porIsolationRangeSize+\frac{2^{1-\porPuzzleBucketIndex}}\porIsolationRangeSize\cdot1\\
						&\leq\frac{2^{1-\porPuzzleBucketIndex}}\porIsolationRangeSize+\frac{2^{1-\porPuzzleBucketIndex}}\porIsolationRangeSize
						=\frac{4}{\porIsolationConstant2^\porOutcomeBucketIndex} \; .
					\end{aligned}
				\end{equation}
				In the second line, the strings with a given puzzle have total mass equal to its probability, and all strings have total mass $1$.
				In the third line, both selected puzzles lie in $\porPuzzleBucket_\porPuzzleBucketIndex$, so each has probability at most $2^{-\porPuzzleBucketIndex}$; the last equality uses $\porIsolationRangeSize=\porIsolationConstant2^{\porOutcomeBucketIndex-\porPuzzleBucketIndex}$.
				Since both selected probabilities are greater than $2^{-(\porOutcomeBucketIndex+1)}$, Markov's inequality yields
				\begin{equation}
					\Pr[\porUnwantedMass>\porIsolationTolerance\min(\porOutcomeProbability(\porSampleOutcome),\porOutcomeProbability(\porSampleOutcome'))\mid\porPairCollisionEvent]
					\leq\frac{8}{\porIsolationConstant\porIsolationTolerance}<\frac12 \; .
				\end{equation}
				Each candidate pair thus defines a cell satisfying \eqref{eq:ce} with probability at least $2^{-\porPuzzleBucketIndex}/(2\porIsolationRangeSize)$ over the hashes.

				\emph{Summing over candidate pairs.}
				Now fix the hashes.
				The honest prover measures only functions of the computational-basis string $\porSampleOutcome$, and the verifier's messages do not depend on the outcomes.
				So the measured pair $(\porIHResponses,\porIsolationHashValue)$ is distributed as $(\porIHMatrix\porPuzzleHash(\porPuzzle(\porSampleOutcome)),\porIsolationHash(\porSampleOutcome))$ for $\porSampleOutcome$ drawn with probability $\porOutcomeProbability(\porSampleOutcome)$, and the honest measurements select a given cell with probability equal to its mass.
				For a cell defined by the pair, this is at least $\porOutcomeProbability(\porSampleOutcome)+\porOutcomeProbability(\porSampleOutcome')>2^{-\porOutcomeBucketIndex}$.
				For fixed hash choices, distinct candidate pairs define distinct cells by uniqueness in \eqref{eq:ce}; there is no double counting.
				Summing over the candidate pairs and using~\eqref{eq:candidate-count} yields
				\begin{align}
					\Pr[\CE\mid \porPuzzleBucketIndex,\porOutcomeBucketIndex]
					&\geq \frac{\porGoodOutcomeCount^2}{4}\cdot\frac{2^{-\porPuzzleBucketIndex}}{2\porIsolationRangeSize}\cdot2^{-\porOutcomeBucketIndex}\\
					&\geq\frac{\porBucketMass^2 2^{\porOutcomeBucketIndex-\porPuzzleBucketIndex}}{8\porIsolationRangeSize}=\frac{\porBucketMass^2}{8\porIsolationConstant} \; .
				\end{align}
				The suitable bucket pair is chosen with probability at least $1/\porBucketPairCount$.\footnote{In~\cite{MY24} the right hash range depends on the commitment transcript, so it must be guessed anew in every execution. Here the pair given by Lemma~\ref{lem:bucket} depends only on the puzzle and $\porSecurityParameter$. A verifier that receives it as $O(\log\porSecurityParameter)$ bits of advice could fix $(\porPuzzleBucketIndex,\porOutcomeBucketIndex)$ to this pair and gain a factor $\porBucketPairCount$ in~\eqref{eq:gamma0}. The pair is computable from the exact circuit, but in general not efficiently, so the uniform verifier guesses it. Soundness is unaffected, since the proof of Lemma~\ref{lem:hiding} conditions on an arbitrary fixed choice of $(\porPuzzleBucketIndex,\porOutcomeBucketIndex,\porPuzzleHash)$.}
				The preceding calculation is for the exact circuit, and yields the stronger bound
				\begin{equation*}
					\porIdealContinuationProbability:=\Pr_{\mathrm{id}}[\CE]
					\geq\frac{9}{128\porIsolationConstant\porBucketPairCount^3}
					=\frac94\porHonestContinuationLowerBound \; .
				\end{equation*}
				Here $\Pr_{\mathrm{id}}$ denotes probability in the exact execution, not in the normalized two-string approximation used later.
				Since the same retrospective predicate is evaluated on both exact and implemented transcripts, the implementation error bounds the change in its probability.
				Thus
				\begin{equation*}
					\porActualContinuationProbability:=\Pr_{\mathrm{act}}[\CE]
					\geq\porIdealContinuationProbability-\porImplementationError
					\geq\porHonestContinuationLowerBound
				\end{equation*}
				for all sufficiently large security parameters, proving \eqref{eq:gamma0} with its original constant.
			\end{proof}

		\paragraph{CHSH test.}
		Phase B of Protocol~\ref{protocol:por} is a CHSH test with hidden input $\porVirtualInput$; the winning event $\win$, defined on continuing prefixes, is $\porOutputBit\oplus \porVirtualOutput=\porVirtualInput\porCHSHChallenge$ (step~\ref{step:win}).

			\begin{lemma}[Honest winning probability]\label{lem:honest}
				The honest prover satisfies $\Pr[\win\mid\CE]\geq0.82$ for all sufficiently large $\porSecurityParameter$.
			\end{lemma}
			\begin{proof}
				For a continuing prefix consider the ideal state
				\begin{equation}
					\ket{\porIdealState_\porIsolationPrefix}=\frac{\porAmplitude_{\porSampleOutcome_0}\ket{\porSampleOutcome_0}+\porAmplitude_{\porSampleOutcome_1}\ket{\porSampleOutcome_1}}{\sqrt{\porOutcomeProbability(\porSampleOutcome_0)+\porOutcomeProbability(\porSampleOutcome_1)}} \; .
				\end{equation}
				By \eqref{eq:ce}, the trace distance between this state and \eqref{eq:cellstate}, which for pure states equals $\sqrt{1-|\langle\porIdealState_\porIsolationPrefix|\porSamplerState_\porIsolationPrefix\rangle|^2}$, is at most $\sqrt{\porIsolationTolerance/2}<\sqrt\porIsolationTolerance=0.01$.
				Also $1/2\leq \porOutcomeProbability(\porSampleOutcome_0)/\porOutcomeProbability(\porSampleOutcome_1)\leq2$.
				For the ideal state, after measuring $\porHadamardOutcome$ the retained qubit is proportional to
				\begin{equation}
					\porAmplitude_{\porSampleOutcome_0}(-1)^{\porHadamardOutcome\cdot \porSampleOutcome_0}\ket{\porInnerProductChallenge_0\cdot \porSampleOutcome_0}
					+\porAmplitude_{\porSampleOutcome_1}(-1)^{\porHadamardOutcome\cdot \porSampleOutcome_1}\ket{\porInnerProductChallenge_1\cdot \porSampleOutcome_1} \; .
				\end{equation}
				If $\porVirtualInput=0$, then on every positive-probability outcome this is $\ket \porVirtualOutput$ up to global phase, and the winning probability is $1/2+1/(2\sqrt2)$.
				If $\porVirtualInput=1$, the expectation of $\porPauliX$ is $(-1)^\porVirtualOutput \porVisibility_\porIsolationPrefix$, where
				\begin{equation}
					\porVisibility_\porIsolationPrefix=\frac{2|\porAmplitude_{\porSampleOutcome_0}\porAmplitude_{\porSampleOutcome_1}|}{\porOutcomeProbability(\porSampleOutcome_0)+\porOutcomeProbability(\porSampleOutcome_1)}\geq\frac{2\sqrt2}{3} \; .
				\end{equation}
				Averaging over $\porCHSHChallenge$ cancels the contribution of the $\porPauliZ$ expectation to the winning probability in this case, leaving $1/2+\porVisibility_\porIsolationPrefix/(2\sqrt2)$.
				Since $\porSampleOutcome_0\neq \porSampleOutcome_1$, their concatenation is nonzero and $\porVirtualInput$ is uniform over the independent challenges.
				Thus the ideal winning probability is at least
				\begin{equation}
					\frac12+\frac{1+2\sqrt2/3}{4\sqrt2}>0.843 \; .
				\end{equation}
				By contractivity of trace distance under the remaining interaction, the exact-circuit conditional winning probability is greater than $0.843-0.01=0.833$ on every continuing prefix of positive probability in that circuit.
				This uniform-prefix conclusion concerns only the exact circuit, after accounting for the residual mass in the isolation cell.
				To transfer it to an approximate implementation, let
				\begin{equation*}
					\porIdealWinningContinuationProbability:=\Pr_{\mathrm{id}}[\CE,\win] \; ,
					\qquad
					\porActualWinningContinuationProbability:=\Pr_{\mathrm{act}}[\CE,\win] \; .
				\end{equation*}
				The exact bound gives $\porIdealWinningContinuationProbability\geq0.833\porIdealContinuationProbability$.
				The continuation and winning predicates are identical deterministic functions of the relevant transcripts in the two executions.
				Hence
				\begin{equation*}
					|\porActualContinuationProbability-\porIdealContinuationProbability|\leq\porImplementationError \; ,
					\qquad
					\porActualWinningContinuationProbability\geq\porIdealWinningContinuationProbability-\porImplementationError \; .
				\end{equation*}
				Since $\porIdealContinuationProbability$ is inverse-polynomially lower bounded by Lemma~\ref{lem:iso}, the implemented execution satisfies, eventually,
				\begin{align*}
					\Pr_{\mathrm{act}}[\win\mid\CE]
					&\geq\frac{0.833\porIdealContinuationProbability-\porImplementationError}
					{\porIdealContinuationProbability+\porImplementationError}\\
					&=0.833-\frac{1.833\porImplementationError}{\porIdealContinuationProbability+\porImplementationError}
					\geq0.82 \; .
				\end{align*}
				The numerator is positive for all sufficiently large security parameters.
				This is an average conditional bound over continuing implemented prefixes, not a claim for each rare prefix separately.
			\end{proof}

	\subsection{Soundness}\label{sec:soundness}

		\paragraph{Virtual-input hiding.}
		Phase A3 of Protocol~\ref{protocol:por} prepares the hidden qubit, and the virtual input $\porVirtualInput$ and virtual output $\porVirtualOutput$ are defined in~\eqref{eq:virtual}.

			\begin{lemma}[Quantum virtual-input hiding]\label{lem:hiding}
				Let $(\Samp,\Ver)$ be a \pqowpuzz{}, and consider Protocol~\ref{protocol:por}.
				Let $\porMaliciousProver$ be an admissible \qpt{} prover with an admissible initial-state family, and let $\porVirtualInputPredictor$ be a \qpt{} predictor that acts on the prover's residual state after Phase~A3 and on the public transcript, and outputs a bit.
				Then
				\begin{equation}
					\Pr[\porVirtualInputPredictor=\porVirtualInput,\ \CE=1]\leq\frac12\Pr[\CE=1]+\negl(\porSecurityParameter) \; ,
					\label{eq:hiding}
				\end{equation}
				where the negligible function may depend on $\porMaliciousProver$, the initial-state family and $\porVirtualInputPredictor$.
			\end{lemma}
			\begin{proof}
				Let
				\begin{equation*}
					\porWeightedPredictionAdvantage(\porSecurityParameter)=\Pr[\porVirtualInputPredictor=\porVirtualInput,\ \CE=1]-\frac12\Pr[\CE=1] \; ,
				\end{equation*}
				and suppose, for contradiction, that $\porWeightedPredictionAdvantage(\porSecurityParameter)\geq\porHidingAdvantageBound(\porSecurityParameter)$ for infinitely many $\porSecurityParameter$, where $\porHidingAdvantageBound$ is an inverse polynomial.
				The proof has four steps: fix the verifier's first choices, extract the two strings by Goldreich--Levin, turn the extraction into a two-opening sender for Protocol~\ref{protocol:ih}, and invert the relation~\eqref{eq:relation} with the extractor of Theorem~\ref{thm:chv}.

				\emph{Step 1: fixing $(\porPuzzleBucketIndex,\porOutcomeBucketIndex,\porPuzzleHash)$.}
				The advantage $\porWeightedPredictionAdvantage$ is the average, over the verifier's choice of $(\porPuzzleBucketIndex,\porOutcomeBucketIndex,\porPuzzleHash)$ in steps~1 and~\ref{step:phi}, of the same quantity conditioned on that choice.
				For each $\porSecurityParameter$, fix a choice whose conditional advantage is at least $\porWeightedPredictionAdvantage(\porSecurityParameter)$.
				It is polynomial-size classical advice for the reduction below.
				From now on all probabilities are conditioned on this choice.
				When the conditional advantage is positive, $2\leq\porPuzzleBucketIndex\leq\porOutcomeBucketIndex$, since otherwise $\CE=0$.

				\emph{Step 2: Goldreich--Levin extraction.}
				For a prefix $\porIsolationPrefix$ through step~\ref{step:v}, let $\porPrefixProbability(\porIsolationPrefix)$ be its probability and $\porQuantumState_\porIsolationPrefix$ the prover's residual state given $\porIsolationPrefix$.
				If $\CE(\porIsolationPrefix)=1$, let $\porConcatenatedWitness_\porIsolationPrefix=\porSampleOutcome_0\concat\porSampleOutcome_1$ and $\porConcatenatedChallenge=\porInnerProductChallenge_0\concat\porInnerProductChallenge_1$, so that $\porVirtualInput=\porConcatenatedChallenge\cdot\porConcatenatedWitness_\porIsolationPrefix$ by~\eqref{eq:virtual}.
				The challenge $\porConcatenatedChallenge$ is uniform and is sampled in step~\ref{step:r}, after $\porIsolationPrefix$, so $\porQuantumState_\porIsolationPrefix$ is independent of it.
				The prover's step~\ref{step:hadamard} followed by $\porVirtualInputPredictor$ is therefore a coherently implementable predictor of $\porConcatenatedChallenge\cdot\porConcatenatedWitness_\porIsolationPrefix$ using $\porQuantumState_\porIsolationPrefix$.
				The response $\porHadamardOutcome$ is generated internally and kept as a coherent record.
				Let $1/2+\porPredictionBias_\porIsolationPrefix$ be the success probability of this predictor.
				Then
				\begin{equation*}
					\porWeightedPredictionAdvantage=\sum_{\porIsolationPrefix:\CE(\porIsolationPrefix)=1}\porPrefixProbability(\porIsolationPrefix)\porPredictionBias_\porIsolationPrefix \; .
				\end{equation*}
				Run the extraction of Lemma~\ref{lem:gl} on every prefix, without evaluating $\CE$.
				On a prefix with $\CE(\porIsolationPrefix)=1$, it outputs $\porConcatenatedWitness_\porIsolationPrefix$ with probability at least $4\porPredictionBias_\porIsolationPrefix^2$.
				By Cauchy--Schwarz and $\sum_{\porIsolationPrefix:\CE(\porIsolationPrefix)=1}\porPrefixProbability(\porIsolationPrefix)\leq1$, the probability that $\CE=1$ and the extraction outputs the ordered pair $(\porSampleOutcome_0,\porSampleOutcome_1)$ is at least
				\begin{equation}
					4\sum_{\porIsolationPrefix:\CE(\porIsolationPrefix)=1}\porPrefixProbability(\porIsolationPrefix)\porPredictionBias_\porIsolationPrefix^2
					\geq4\Big(\sum_{\porIsolationPrefix:\CE(\porIsolationPrefix)=1}\porPrefixProbability(\porIsolationPrefix)\porPredictionBias_\porIsolationPrefix\Big)^2
					=4\porWeightedPredictionAdvantage^2 \; .
					\label{eq:gl-pair}
				\end{equation}

				\emph{Step 3: a two-opening sender.}
				Define a sender $\sender^*$ for Protocol~\ref{protocol:ih} with input length $\porPuzzleBucketIndex$.
				Its initial state is that of $\porMaliciousProver$, and it holds the advice of Step~1.
				It gives $\porPuzzleHash$ to $\porMaliciousProver$ as in step~\ref{step:phi}, forwards each row of the receiver to $\porMaliciousProver$, and forwards each response bit of $\porMaliciousProver$ to the receiver; this is Phase~A1 of $\porMaliciousProver$.
				After the last round of Protocol~\ref{protocol:ih}, it samples $\porIsolationHash$ as in step~\ref{step:g} and runs step~\ref{step:v} of $\porMaliciousProver$.
				It then performs the extraction of Step~2, parses its output as $(\porSampleOutcome_0',\porSampleOutcome_1')$, and outputs the two pairs $((\porSampleOutcome_0',0),(\porSampleOutcome_1',1))$.
				All coins used after the last round are generated coherently and all measurements are deferred, so everything after that round is a single output procedure followed by one measurement, as in Definition~\ref{def:two-opening}.
				The sender is \qpt{} and never evaluates an inefficient predicate.

				On the event in~\eqref{eq:gl-pair}, step~\ref{step:ce} gives $\porSampleOutcome_\porBranchIndex'=\porSampleOutcome_\porBranchIndex\in\porGoodBucket_{\porPuzzleBucketIndex,\porOutcomeBucketIndex}$ and $\porPuzzleHash(\porPuzzle(\porSampleOutcome_\porBranchIndex))=\porHashedPuzzle_\porBranchIndex$ for $\porBranchIndex=0,1$.
				That is, $\porSampleOutcome_\porBranchIndex'\in\porHardRelation^{\porPuzzleBucketIndex,\porOutcomeBucketIndex,\porPuzzleHash}_{\porHashedPuzzle_\porBranchIndex}$ for the relation~\eqref{eq:relation}, and the two output indices differ.
				Since $4\porWeightedPredictionAdvantage^2\geq4\porHidingAdvantageBound^2>2\porHidingAdvantageBound^2$, the hypothesis~\eqref{eq:two-opening-hyp} holds with $\porInversionProbability=2\porHidingAdvantageBound^2$ for infinitely many $\porSecurityParameter$.

				\emph{Step 4: inverting the relation.}
				By Theorem~\ref{thm:chv}, in the single-state form of Remark~\ref{rem:chv-use}, the extractor $\porIHExtractor$ run with the initial state of $\sender^*$ outputs an element of $\porHardRelation^{\porPuzzleBucketIndex,\porOutcomeBucketIndex,\porPuzzleHash}_\porHashedPuzzle$ on a uniform $\porHashedPuzzle\leftarrow\{0,1\}^\porPuzzleBucketIndex$ with probability greater than $\frac12(\porInversionProbability/\porPuzzleBucketIndex)^{\porIHConstant}$ for these $\porSecurityParameter$.
				This is inverse polynomial, and $\porIHExtractor$ with this initial state and the advice of Step~1 is an admissible efficient algorithm.
				This contradicts Lemma~\ref{lem:relation} for the sequence of choices fixed in Step~1.
			\end{proof}

		\begin{proof}[Proof of Theorem~\ref{thm:main}]
			Let $(\Samp,\Ver)$ be a \pqowpuzz{}.
			We show that Protocol~\ref{protocol:por} is an \ivqt{} with completeness parameter $\porHonestViolation=0.07\porHonestContinuationLowerBound$, where $\porHonestContinuationLowerBound$ is the efficiently computable inverse polynomial of~\eqref{eq:gamma0}.
			Its prefix $\porPrefixTranscript$ is the transcript through Phase~A3, its final challenge and response are the bits $\porCHSHChallenge$ and $\porOutputBit$ of Phase~B, and $\CE$, $\porVirtualInput$ and $\porVirtualOutput$ are computed in steps~\ref{step:ce} and~\ref{step:win}.

			\emph{Structure.}
			All verifier coins of the setup and of Phases A1--A3 are used in the prefix, and $\porCHSHChallenge$ is sampled in Phase~B, uniformly and independently of everything before it.
			Steps~\ref{step:ce} and~\ref{step:win} compute $\CE$, $\porVirtualInput$ and $\porVirtualOutput$ from the prefix, with $\porVirtualInput=\porVirtualOutput=0$ when $\CE=0$, and step~\ref{step:win} defines $\win$ as in Definition~\ref{def:qubit-test}.
			The online verifier is efficient and classical.
			All checks involving $\porPuzzleProbability,\porOutcomeProbability,\porAmplitude$ or $\Ver$ are performed only by $\porOfflineVerifier$, and the honest prover never conditions on an inefficient predicate.

			\emph{Completeness.}
			By Lemmas~\ref{lem:iso} and~\ref{lem:honest}, which account for negligible implementation error, the honest execution satisfies, for all sufficiently large $\porSecurityParameter$,
			\begin{equation*}
				\Pr[\CE=1,\ \win=1]-\frac34\Pr[\CE=1]
				=\Pr[\CE=1]\Big(\Pr[\win=1\mid\CE=1]-\frac34\Big)
				\geq(0.82-0.75)\porHonestContinuationLowerBound \; .
			\end{equation*}

			\emph{Virtual-input hiding.}
			This is Lemma~\ref{lem:hiding}.
		\end{proof}

\section{From qubit tests to proofs of randomness}\label{sec:qubit-tests}

		We prove Theorem~\ref{thm:qubit-por} for an arbitrary \ivqt{} $(\porProver,\porOnlineVerifier,\porOfflineVerifier)$ with completeness parameter $\porHonestViolation$.
		For a prover, let $\porContinuationProbability=\Pr[\CE]$, $\porWinningContinuationProbability=\Pr[\CE,\win]$, and define the weighted violation
		\begin{equation}
			\porWeightedViolation=\porWinningContinuationProbability-\frac34\porContinuationProbability \; .
			\label{eq:violation}
		\end{equation}
		Let
		\begin{equation}
			\porGuessingError=1-\pg(\porOutputBit\mid \porPrefixTranscript,\porVerifierRandomTape,\porSideInformation)
		\end{equation}
		for the unconditioned execution.
		The following lemma bounds the guessing probability of the final response directly, using only virtual-input hiding (compare Remark~\ref{rem:qt-prior}).

		\begin{lemma}[Entropy from weighted violation]\label{lem:entropy}
			For every \ivqt{}, every admissible efficient prover and every admissible initial-state family (the negligible term may depend on both),
			\begin{equation}
				2\porWeightedViolation\leq\sqrt{2\porContinuationProbability \porGuessingError}+\negl(\porSecurityParameter)\leq\sqrt{2\porGuessingError}+\negl(\porSecurityParameter) \; .
				\label{eq:entropy}
			\end{equation}
		\end{lemma}
		\begin{proof}
			Fix a value $\porPhaseAPrefix$ of $(\porPrefixTranscript,\porVerifierRandomTape_{\mathrm{pre}})$ with $\CE=1$.
			Condition on $\porPhaseAPrefix$, purify the residual state to $\ket{\porPurification_\porPhaseAPrefix}_{\porProver\porSideInformation}$, giving any additional purifying registers to Eve if needed.
			Dilate the efficient response measurements for the two challenges to binary projective observables $\porResponseObservableZero,\porResponseObservableOne$ on a common enlarged prover space with zero ancillas.
			Explicitly, let $\porResponseUnitary_\porChallengeValue$ be a coherent unitary implementation of the response circuit for challenge $\porChallengeValue\in\{0,1\}$ (with all measurement records retained), with a common padded ancilla space.
			Define
			\begin{equation*}
				\porResponseObservable_\porChallengeValue=\porResponseUnitary_\porChallengeValue^\dagger
				\porOutputPauliZ\porResponseUnitary_\porChallengeValue \; .
			\end{equation*}
			Here $\porOutputPauliZ$ acts on the designated output qubit.
			A projective measurement of $\porResponseObservable_\porChallengeValue$ is implemented by applying $\porResponseUnitary_\porChallengeValue$, measuring the output bit in the computational basis, and applying $\porResponseUnitary_\porChallengeValue^\dagger$.
			It reproduces the response probabilities on the original state with zero ancillas, and can also be used sequentially on the common enlarged space without resetting it or preparing the unknown input state again.
			The inverse circuits may be implemented to negligible error if necessary; the corresponding predictor's success changes negligibly.
			Write
			\begin{equation}
				\porConditionalWinProbability_\porChallengeValue(\porPhaseAPrefix)=\Pr[\porOutputBit=\porVirtualOutput\oplus \porChallengeValue\porVirtualInput\mid \porPhaseAPrefix,\porCHSHChallenge=\porChallengeValue] \; .
			\end{equation}
			Let $\porGuessingErrorZero(\porPhaseAPrefix)$ be Eve's optimal error guessing the output for $\porCHSHChallenge=0$ conditioned on $\porPhaseAPrefix$.
			An optimal binary measurement can be represented by a projective observable $\porEveGuessObservable$ on Eve's enlarged space.
			Hence
			\begin{align}
				\bra{\porPurification_\porPhaseAPrefix}\porResponseObservableZero\porEveGuessObservable\ket{\porPurification_\porPhaseAPrefix}&=1-2\porGuessingErrorZero(\porPhaseAPrefix) \; ,\\
				\norm{(\porResponseObservableZero-\porEveGuessObservable)\ket{\porPurification_\porPhaseAPrefix}}&=2\sqrt{\porGuessingErrorZero(\porPhaseAPrefix)} \; .
			\end{align}
			$\porEveGuessObservable$ commutes with both prover observables.
			A nonselective projective measurement of $\porResponseObservableZero$ changes the expectation of $\porResponseObservableOne$ from $\langle \porResponseObservableOne\rangle$ to $\langle \porResponseObservableOne+\porResponseObservableZero\porResponseObservableOne\porResponseObservableZero\rangle/2$.
			Since $\porEveGuessObservable\porResponseObservableOne\porEveGuessObservable=\porResponseObservableOne$, the triangle inequality for the corresponding unit vectors gives
			\begin{equation}
				|\langle \porResponseObservableZero\porResponseObservableOne\porResponseObservableZero\rangle-\langle \porResponseObservableOne\rangle|\leq4\sqrt{\porGuessingErrorZero(\porPhaseAPrefix)} \; .
			\end{equation}
			Therefore the change in the probability of the correct response to challenge $1$ is at most $\sqrt{\porGuessingErrorZero(\porPhaseAPrefix)}$.

			An efficient predictor for $\porVirtualInput$, acting on the prover's residual state after $\porPrefixTranscript$, can measure $\porResponseObservableZero$, then $\porResponseObservableOne$, and return the XOR of the two outcome bits.
			If both are correct, this XOR equals $\porVirtualInput$.
			By the union bound its success conditional on $\porPhaseAPrefix$ is at least $\porConditionalWinProbability_0(\porPhaseAPrefix)+\porConditionalWinProbability_1(\porPhaseAPrefix)-1-\sqrt{\porGuessingErrorZero(\porPhaseAPrefix)}$.
			Averaging over continuing prefixes yields
			\begin{equation}
				\Pr[\porVirtualInputPredictor=\porVirtualInput,\CE]\geq2\porWinningContinuationProbability-\porContinuationProbability-\sum_{\porPhaseAPrefix:\CE}\Pr[\porPhaseAPrefix]\sqrt{\porGuessingErrorZero(\porPhaseAPrefix)} \; .
			\end{equation}
			Apply the hiding condition~\eqref{eq:qt-hiding} and rearrange, obtaining
			\begin{equation}
				2\porWeightedViolation\leq\sum_{\porPhaseAPrefix:\CE}\Pr[\porPhaseAPrefix]\sqrt{\porGuessingErrorZero(\porPhaseAPrefix)}+\negl(\porSecurityParameter) \; .
			\end{equation}
			For clarity, Eve's measurement is used only in the analysis; the predictor does not execute it or access $\porSideInformation$.
			Since $\porCHSHChallenge$ is independent uniform and the unused verifier coins are independent, the guessing error (even allowing a purification) satisfies
			\begin{equation}
				\porGuessingError\geq\frac12\sum_{\porPhaseAPrefix:\CE}\Pr[\porPhaseAPrefix]\porGuessingErrorZero(\porPhaseAPrefix) \; .
			\end{equation}
			Using Cauchy--Schwarz proves \eqref{eq:entropy}.
			If we enlarged Eve's system for the proof, its guessing error is no larger than the original error, so the same bound holds for the original $\porSideInformation$.
		\end{proof}

	\begin{proof}[Proof of Theorem~\ref{thm:qubit-por}]
		On the branch $\porAcceptanceFlag=1$, the offline verifier $\porOfflineVerifier'$ is a randomized test: if $\CE=1$ it accepts when $\win$ occurs, and if $\CE=0$ it accepts with probability $3/4$, using the two fallback bits.
		Its acceptance probability equals
		\begin{equation}
			\porTestAcceptanceProbability=\porWinningContinuationProbability+\frac34(1-\porContinuationProbability)=\frac34+\porWeightedViolation \; .
		\end{equation}
		The flag $\porAcceptanceFlag$ preserves entropy after conditioning on acceptance: it is private and never revealed during the protocol, and on the branch $\porAcceptanceFlag=0$ the offline verifier accepts unconditionally.
		The verifier's tape $\porVerifierRandomTape$ now also includes $\porAcceptanceFlag$ and the two fallback bits, which are independent of the execution, so the guessing error $\porGuessingError$ is unchanged.
		Hence
		\begin{equation}
			\porAcceptanceProbability=\Pr[\porAcceptanceEvent]=\frac78+\frac{\porWeightedViolation}{2} \; .
		\end{equation}
		By~\eqref{eq:qt-completeness}, the honest execution has $\porWeightedViolation\geq\porHonestViolation$ for all sufficiently large $\porSecurityParameter$, so it is accepted with probability at least $7/8+\porHonestViolation/2=\porCompletenessThreshold+\porCompletenessSlack$, with $\porCompletenessThreshold$ and $\porCompletenessSlack$ as in~\eqref{eq:qt-thresholds}.
		Both $\porCompletenessSlack$ and $\porCompletenessThreshold-\porSoundnessThreshold=\porViolationLowerBound/4$ are inverse polynomials.

		Suppose a malicious prover has $\porAcceptanceProbability\geq \porSoundnessThreshold$.
		Then $\porWeightedViolation\geq\porViolationLowerBound/2$.
		By Lemma~\ref{lem:entropy}, for sufficiently large $\porSecurityParameter$ (depending on the prover), its negligible term is at most $\porWeightedViolation$, giving
		\begin{equation}
			\porGuessingError\geq\frac{\porWeightedViolation^2}{2}\geq\frac{\porViolationLowerBound^2}{8} \; .
		\end{equation}
		On the branch $\porAcceptanceFlag=0$, acceptance is automatic and the full distribution of $(\porOutputBit,\porPrefixTranscript,\porSideInformation)$ and all other coins is unchanged by conditioning on $\porAcceptanceFlag=0,\porAcceptanceEvent$.
		Since $\porAcceptanceFlag$ is included in $\porVerifierRandomTape$, the optimum guessing error conditioned on acceptance decomposes over $\porAcceptanceFlag$.
		Thus, using nonnegativity of the error on the other branch,
		\begin{align}
			1-\pg(\porOutputBit\mid \porPrefixTranscript,\porVerifierRandomTape,\porSideInformation)_{\porQuantumState\mid\porAcceptanceEvent}
			&\geq\Pr[\porAcceptanceFlag=0\mid\porAcceptanceEvent]\porGuessingError\\
			&=\frac{\porGuessingError}{2\porAcceptanceProbability}\geq\frac{\porGuessingError}{2}\geq\frac{\porViolationLowerBound^2}{16} \; .
		\end{align}
		Consequently,
		\begin{align}
			\porMinEntropy(\porOutputBit\mid \porPrefixTranscript,\porVerifierRandomTape,\porSideInformation)_{\porQuantumState\mid\porAcceptanceEvent}
			&\geq-\log_2\left(1-\frac{\porViolationLowerBound^2}{16}\right)\\
			&\geq\frac{\porViolationLowerBound^2}{16}=\porEntropyThreshold \; ,
		\end{align}
		where the last inequality uses $-\log_2(1-\porLocalScalar)\geq \porLocalScalar$ for $0\leq \porLocalScalar<1$.
		The unconditioned guessing-error estimate also yields
		\begin{equation}
			\porMinEntropy(\porOutputBit\mid\porPrefixTranscript,\porVerifierRandomTape,\porSideInformation)_{\porQuantumState}
			\geq -\log_2(1-\porViolationLowerBound^2/8)
			\geq \porEntropyThreshold \; .
		\end{equation}
		Since the full transcript is $\porTranscript=(\porPrefixTranscript,\porCHSHChallenge,\porOutputBit)$, with the final challenge contained in $\porVerifierRandomTape$, guessing the full transcript cannot be easier than guessing the output bit with the prefix additionally supplied.
		Thus the unconditional entropy requirement of Definition~\ref{def:por} holds, in fact for every strategy accepted with probability at least $\porSoundnessThreshold$.
		The same argument gives a full-transcript entropy bound on acceptance.
		By Proposition~\ref{prop:entropy-implies-poq}, this establishes classical soundness for the advertised $\porSoundnessThreshold$.
		Since $\porEntropyThreshold$ and $\porCompletenessSlack$ are inverse polynomials, the protocol is robust in the sense of Definition~\ref{def:robust}, and hence an \IVPoR{}.
		The online verifier $\porOnlineVerifier'$ is \ppt{}, since it only adds three private coins.
	\end{proof}

	\begin{remark}[Randomness certification from one-way puzzles]\label{rem:composed}
		Theorems~\ref{thm:main} and~\ref{thm:qubit-por} together give \pqowpuzz~$\Rightarrow$~\IVPoR{} with explicit parameters.
		Protocol~\ref{protocol:por} has $\porHonestViolation=0.07\porHonestContinuationLowerBound$.
		Apply Theorem~\ref{thm:qubit-por} to it with $\porViolationLowerBound=\porHonestContinuationLowerBound/20$, sampling the flag $\porAcceptanceFlag$ and the fallback bits in the setup.
		Then $\porHonestViolation-\porViolationLowerBound=\porHonestContinuationLowerBound/50$ is an inverse polynomial, the slack is $\porCompletenessSlack=\porHonestContinuationLowerBound/100$, and~\eqref{eq:qt-thresholds} gives
		\begin{align}
			\porCompletenessThreshold&=\frac78+\frac{\porHonestContinuationLowerBound}{40} \; ,&
			\porSoundnessThreshold&=\frac78+\frac{\porHonestContinuationLowerBound}{80} \; ,&
			\porEntropyThreshold&=\frac{\porHonestContinuationLowerBound^2}{6400} \; .
			\label{eq:thresholds}
		\end{align}
		The online verifier remains \ppt{} and classical, and all inefficient checks remain offline.
	\end{remark}

\section{From proofs of randomness to one-way puzzles}\label{sec:necessity}
	This section proves the remaining two implications of~\eqref{eq:chain}, and hence \IVPoR{}~$\Rightarrow$~\pqowpuzz{}.
	Section~\ref{sec:reverse} proves Theorem~\ref{thm:reverse}: an \IVPoR{} yields a \dowpuzz{} with one-bit solutions.
	Section~\ref{sec:amplification} proves Theorem~\ref{thm:amplification}, which turns every \dowpuzz{}, in particular this one, into a \pqowpuzz{}.

	\subsection{Necessity of distributional one-wayness}\label{sec:reverse}
	This subsection proves Theorem~\ref{thm:reverse} by constructing a one-bit \dowpuzz{} (Definition~\ref{def:distpuzzle}) from an \IVPoR{} (Definition~\ref{def:robust}).
	The candidate puzzle (Construction~\ref{con:nextbit}) asks for the honest prover's next bit, given the public transcript before it.
	Suppose an efficient algorithm samples this bit with the right conditional law.
	A cheating prover could then imitate the honest prover bit by bit and be accepted almost as often.
	Imitation alone does not contradict the entropy condition, however: the sampler's coins, possibly quantum, are unknown to Eve, so the transcript may keep its entropy.
	The cheating prover therefore fixes the coins for all its bits in advance, as uniform thresholds, and gives a copy to Eve (Construction~\ref{con:threshold}).
	Given the thresholds and the verifier's tape, Eve predicts the transcript almost surely, while the acceptance probability drops by at most an arbitrarily small inverse polynomial.

	\paragraph{Bitwise presentation.}
		Fix a robust \ivpor{} $(\porProver,\porOnlineVerifier,\porOfflineVerifier)$ (Definition~\ref{def:robust}).
		As in Section~\ref{sec:defs}, the interaction follows a fixed schedule: the number of rounds, which party speaks in each round, and the length of each message depend only on $\porSecurityParameter$, not on the parties' randomness or on earlier messages.
		Shorter messages and early termination are encoded by padding.
		Hence every execution has the same transcript format; in particular, the prover sends the same total number $\porReverseBitCount\geq1$ of bits in every execution, at the same positions of the transcript.
		Since round counts and message lengths are polynomially bounded, $\porReverseBitCount$ is polynomial in $\porSecurityParameter$.
		If necessary, append fixed dummy bits at the end of the interaction, which the honest prover sets to $0$ and the verifier ignores, so that $\porReverseBitCount=2^{\porReverseBitCountLog}$ for an integer $\porReverseBitCountLog$.
		Since $\porReverseBitCount$ was polynomial before padding and padding at most doubles it, $\porReverseBitCountLog=O(\log\porSecurityParameter)$, and a uniformly random prover bit position can be sampled exactly from $\porReverseBitCountLog$ fair coins.
		The padded protocol is still a robust \ivpor{} with the same parameters: acceptance does not depend on the dummy bits, and adding bits to the transcript cannot decrease its min-entropy.
		Within a prover message, regard the bits as sent one at a time, in order, with no verifier message in between.
		This changes neither party's behaviour; it only lets us speak of the transcript prefix before each individual prover bit.

		Consider the entire transcript of the honest interaction in chronological order, and mark every position at which the prover sends a bit.
		Number these marked positions $1,\ldots,\porReverseBitCount$ in order of appearance.
		Let $\porReverseBit$ denote the bit sent at the $\porReverseBitIndex$-th marked position and $\porReversePrefixRV$ the entire public transcript preceding that position.
		This prefix includes all verifier messages and all prover bits sent so far, including any earlier bits of the current prover message.
		Define
		\begin{equation}
			\porReverseBitProbability(\porReversePrefix)
			=\Pr[\porReverseBit=1\mid\porReversePrefixRV=\porReversePrefix] \; ,
			\label{eq:next-bit-prob}
		\end{equation}
		and set $\porReverseBitProbability(\porReversePrefix)=0$ on prefixes of probability zero.
		The function $\porReverseBitProbability$ depends on the honest prover $\porProver$, the online verifier $\porOnlineVerifier$ and $\porSecurityParameter$, which we suppress from the notation.

	\paragraph{Consistency.}
		Write a prefix as $\porReversePrefix=(\porReversePrefixProver,\porReversePrefixVerifier)$, where $\porReversePrefixProver\in\{0,1\}^{\porReverseBitIndex-1}$ are its prover bits and $\porReversePrefixVerifier$ its verifier messages.
		Since $\porVerifierRandomTape$ holds all of the verifier's coins, let $\porOnlineVerifier(\porVerifierRandomTapeValue,\porReversePrefixProver)$ denote the verifier messages that $\porOnlineVerifier$ with tape $\porVerifierRandomTapeValue$ sends before the $\porReverseBitIndex$-th prover bit when it receives the prover bits $\porReversePrefixProver$.

		\begin{definition}[Consistency and script probability]\label{def:consistency}
			A tape $\porVerifierRandomTapeValue$ is \emph{consistent} with $\porReversePrefix$ if $\porOnlineVerifier(\porVerifierRandomTapeValue,\porReversePrefixProver)=\porReversePrefixVerifier$.
			The \emph{script} of $\porReversePrefix$ is the non-adaptive verifier that sends the messages of $\porReversePrefixVerifier$ at their scheduled positions, regardless of the bits the prover sends.
			The \emph{script probability} of $\porReversePrefix$ is
			\begin{equation}
				\porReversePrefixWeight(\porReversePrefix)=\Pr\big[\porProver\text{ outputs }\porReversePrefixProver\text{ against the script of }\porReversePrefix\big] \; ,
				\label{eq:reverse-q}
			\end{equation}
			and $\porReversePrefixWeight(\porReversePrefix,\bit)$, for $\bit\in\{0,1\}$, is the probability that $\porProver$ outputs $\porReversePrefixProver\bit$ against the same script.
		\end{definition}
		Thus $\porReversePrefixWeight$ depends only on $\porProver$, and $\porReversePrefixWeight(\porReversePrefix,0)+\porReversePrefixWeight(\porReversePrefix,1)=\porReversePrefixWeight(\porReversePrefix)$.
		It is not $\Pr[\porReversePrefixProver\mid\porReversePrefixVerifier]$ in the honest execution, where the verifier's messages depend on the prover's bits.

		\begin{lemma}[Factorization]\label{lem:factorization}
			For every tape $\porVerifierRandomTapeValue$ with $\Pr[\porVerifierRandomTape=\porVerifierRandomTapeValue]>0$, every prefix $\porReversePrefix$ and every $\bit\in\{0,1\}$,
			\begin{align}
				\Pr[\porReversePrefixRV=\porReversePrefix\mid\porVerifierRandomTape=\porVerifierRandomTapeValue]
				&=\ind\{\porVerifierRandomTapeValue\text{ is consistent with }\porReversePrefix\}\cdot\porReversePrefixWeight(\porReversePrefix) \; ,
				\label{eq:reverse-factor-prefix}\\
				\Pr[\porReversePrefixRV=\porReversePrefix,\ \porReverseBit=\bit\mid\porVerifierRandomTape=\porVerifierRandomTapeValue]
				&=\ind\{\porVerifierRandomTapeValue\text{ is consistent with }\porReversePrefix\}\cdot\porReversePrefixWeight(\porReversePrefix,\bit) \; .
				\label{eq:reverse-factor-bit}
			\end{align}
		\end{lemma}

		\begin{proof}
			Model $\porProver$ by its initial state $\rho_{\porProver}$ and, for each position $j\in[\porReverseBitCount]$ and each public prefix $w$ before position $j$, a quantum instrument $\{\mathcal M^j_{w,\bit}\}_{\bit\in\{0,1\}}$: on prefix $w$, $\porProver$ applies this instrument and sends its outcome as the $j$-th bit.
			Its processing of the verifier messages in $w$ is absorbed into the instrument.
			The state $\rho_{\porProver}$ does not depend on $\porVerifierRandomTape$, which holds the verifier's private coins.
			For $j\leq\porReverseBitIndex$, write $\porReversePrefixProver_j$ for the $j$-th bit of $\porReversePrefixProver$, and $\porReversePrefix_{<j}=(\porReversePrefixProver_{<j},\porReversePrefixVerifier_{<j})$ for the part of $\porReversePrefix$ before position $j$, so that $\porReversePrefix_{<\porReverseBitIndex}=\porReversePrefix$.
			Let
			\begin{equation*}
				\mathcal A_{\porReversePrefix}=\mathcal M^{\porReverseBitIndex-1}_{\porReversePrefix_{<\porReverseBitIndex-1},\,\porReversePrefixProver_{\porReverseBitIndex-1}}\circ\cdots\circ\mathcal M^{1}_{\porReversePrefix_{<1},\,\porReversePrefixProver_1} \; .
			\end{equation*}

			\emph{Script.}
			Against the script of $\porReversePrefix$, if the first $j-1$ bits of $\porProver$ are $\porReversePrefixProver_{<j}$, then its prefix before position $j$ is $\porReversePrefix_{<j}$.
			Hence
			\begin{equation}
				\porReversePrefixWeight(\porReversePrefix)=\tr\mathcal A_{\porReversePrefix}(\rho_{\porProver}) \; ,\qquad
				\porReversePrefixWeight(\porReversePrefix,\bit)=\tr\mathcal M^{\porReverseBitIndex}_{\porReversePrefix,\bit}\big(\mathcal A_{\porReversePrefix}(\rho_{\porProver})\big) \; .
				\label{eq:reverse-q-trace}
			\end{equation}

			\emph{Honest execution.}
			Fix $\porVerifierRandomTape=\porVerifierRandomTapeValue$.
			For $x\in\{0,1\}^{j-1}$, let $\porOnlineVerifier(\porVerifierRandomTapeValue,x)$ denote the verifier messages sent before position $j$ when the prover's first $j-1$ bits are $x$, as above, and let $C_{<j}$ be the prover's first $j-1$ bits.
			The verifier messages in $\porReversePrefixRV$ are $\porOnlineVerifier(\porVerifierRandomTapeValue,C_{<\porReverseBitIndex})$, so $\porReversePrefixRV=\porReversePrefix$ if and only if $C_{<\porReverseBitIndex}=\porReversePrefixProver$ and $\porOnlineVerifier(\porVerifierRandomTapeValue,\porReversePrefixProver)=\porReversePrefixVerifier$.
			Since the prover applies, at each position, the instrument of its current prefix,
			\begin{align*}
				\Pr[\porReversePrefixRV=\porReversePrefix,\ \porReverseBit=\bit\mid\porVerifierRandomTape=\porVerifierRandomTapeValue]
				&=\ind\{\porVerifierRandomTapeValue\text{ is consistent with }\porReversePrefix\}\cdot\Pr[C_{<\porReverseBitIndex}=\porReversePrefixProver,\ \porReverseBit=\bit\mid\porVerifierRandomTape=\porVerifierRandomTapeValue] \; ,\\
				\Pr[C_{<\porReverseBitIndex}=\porReversePrefixProver,\ \porReverseBit=\bit\mid\porVerifierRandomTape=\porVerifierRandomTapeValue]
				&=\tr\big(\mathcal M^{\porReverseBitIndex}_{w_{\porReverseBitIndex},\bit}\circ\mathcal M^{\porReverseBitIndex-1}_{w_{\porReverseBitIndex-1},\,\porReversePrefixProver_{\porReverseBitIndex-1}}\circ\cdots\circ\mathcal M^{1}_{w_1,\,\porReversePrefixProver_1}\big)(\rho_{\porProver}) \; ,
			\end{align*}
			where $w_j=\big(\porReversePrefixProver_{<j},\porOnlineVerifier(\porVerifierRandomTapeValue,\porReversePrefixProver_{<j})\big)$.
			If $\porVerifierRandomTapeValue$ is consistent with $\porReversePrefix$, then $\porOnlineVerifier(\porVerifierRandomTapeValue,\porReversePrefixProver_{<j})=\porReversePrefixVerifier_{<j}$ for every $j\leq\porReverseBitIndex$, because messages sent before position $j$ depend only on the bits sent before them.
			Then $w_j=\porReversePrefix_{<j}$, and by~\eqref{eq:reverse-q-trace} the trace equals $\porReversePrefixWeight(\porReversePrefix,\bit)$.
			This proves~\eqref{eq:reverse-factor-bit}.
			Summing it over $\bit$ gives~\eqref{eq:reverse-factor-prefix}, since $\porReversePrefixWeight(\porReversePrefix,0)+\porReversePrefixWeight(\porReversePrefix,1)=\porReversePrefixWeight(\porReversePrefix)$.
		\end{proof}

		\begin{lemma}[Next bits depend only on the public prefix]\label{lem:public-prefix}
			For every position $\porReverseBitIndex$, every prefix $\porReversePrefix$ and every verifier tape $\porVerifierRandomTapeValue$ with $\Pr[\porReversePrefixRV=\porReversePrefix,\ \porVerifierRandomTape=\porVerifierRandomTapeValue]>0$,
			\begin{equation}
				\Pr[\porReverseBit=1\mid\porReversePrefixRV=\porReversePrefix,\ \porVerifierRandomTape=\porVerifierRandomTapeValue]=\porReverseBitProbability(\porReversePrefix)=\frac{\porReversePrefixWeight(\porReversePrefix,1)}{\porReversePrefixWeight(\porReversePrefix)} \; .
			\end{equation}
			Consequently, the honest joint law of $(\porTranscript,\porVerifierRandomTape)$ is generated as follows: sample $\porVerifierRandomTape$; compute each verifier message with $\porOnlineVerifier$ from $\porVerifierRandomTape$ and the current prefix; and at each prover bit position $\porReverseBitIndex$, on the current prefix $\porReversePrefix$, sample the bit from the Bernoulli distribution $\Ber(\porReverseBitProbability(\porReversePrefix))$.
		\end{lemma}

		\begin{proof}
			Dividing Equation~\eqref{eq:reverse-factor-bit} with $\bit=1$ by~\eqref{eq:reverse-factor-prefix} cancels the indicator and gives $\porReversePrefixWeight(\porReversePrefix,1)/\porReversePrefixWeight(\porReversePrefix)$, which does not depend on $\porVerifierRandomTapeValue$.
			Summing both identities over $\porVerifierRandomTapeValue$, weighted by $\Pr[\porVerifierRandomTape=\porVerifierRandomTapeValue]$, multiplies them by the same factor $\Pr[\porVerifierRandomTape\text{ is consistent with }\porReversePrefix]>0$, so $\porReverseBitProbability(\porReversePrefix)$ equals the same ratio.
			Since $(\porReversePrefixRV,\porVerifierRandomTape)$ is the entire classical history before the $\porReverseBitIndex$-th prover bit, the second statement follows by the chain rule.
		\end{proof}

	\paragraph{Candidate distributional puzzle.}
		Construction~\ref{con:nextbit} turns the protocol into a sampler $\porReverseNextBitSampler$.
		We choose a marked position uniformly at random.
		The puzzle is its index $\porReverseBitIndexRV$ together with the entire preceding transcript $\porReverseRandomPrefix$, and the solution is the next bit $\porReverseRandomBit$.

		\begin{construction}[Next-bit puzzle from an \IVPoR{}]\label{con:nextbit}
			Let $(\porProver,\porOnlineVerifier,\porOfflineVerifier)$ be an \IVPoR{} in the padded fixed schedule above, with $\porReverseBitCount$ prover bit positions.
			The \emph{next-bit puzzle} is the sampler $\porReverseNextBitSampler$ in the syntax of Definition~\ref{def:distpuzzle}: on input $1^\porSecurityParameter$ it outputs a solution--puzzle pair
			\begin{equation}
				(\porSolution,\porPuzzle)=\big(\porReverseRandomBit,\ (\porReverseBitIndexRV,\porReverseRandomPrefix)\big) \; ,
				\label{eq:reverse-nextbit-output}
			\end{equation}
			where the solution $\porSolution=\porReverseRandomBit\in\{0,1\}$ is a single bit and the puzzle $\porPuzzle=(\porReverseBitIndexRV,\porReverseRandomPrefix)$ is a position together with a transcript prefix, computed as follows.
			\begin{enumerate}
				\item
				Sample the index $\porReverseBitIndexRV\leftarrow\{1,\ldots,\porReverseBitCount\}$ of a marked position uniformly, using $\porReverseBitCountLog$ fair coins.

				\item
				Sample a uniformly random verifier tape $\porVerifierRandomTape$, and run the honest prover $\porProver$ and the online verifier $\porOnlineVerifier$ with tape $\porVerifierRandomTape$ on $1^\porSecurityParameter$ until $\porProver$ is about to send its $\porReverseBitIndexRV$-th bit.
				Let $\porReverseRandomPrefix$ be the public transcript so far: all verifier messages and all prover bits sent.

				\item
				Let $\porProver$ produce its $\porReverseBitIndexRV$-th bit $\porReverseRandomBit$.

				\item
				Output $(\porSolution,\porPuzzle)$ as in~\eqref{eq:reverse-nextbit-output}.
			\end{enumerate}
			The tape $\porVerifierRandomTape$ and the prover's residual state are discarded, and $\porOfflineVerifier$ is never run.
		\end{construction}

		The sampler $\porReverseNextBitSampler$ is uniform \qpt{}: honest algorithms are uniform (Section~\ref{sec:defs}), and it runs only the honest interaction, never the offline verifier.
		An inverter is given $\porPuzzle=(\porReverseBitIndex,\porReversePrefix)$ and must output a bit $\porSolution'$ such that $(\porSolution',\porPuzzle)$ is close in total variation distance to $(\porSolution,\porPuzzle)$.
		By Lemma~\ref{lem:public-prefix}, this means sampling, on average over honest prefixes, from $\Ber(\porReverseBitProbability(\porReversePrefix))$, which is the honest prover's next-bit distribution given only the public prefix.

		We now prove Theorem~\ref{thm:reverse} and show that no admissible \qpt{} inverter can do this.
		That is, for every admissible \qpt{} algorithm $\porReverseSampler$ and all sufficiently large $\porSecurityParameter$,
		\begin{equation}
			\porDistance\big((\porReverseSampler(1^\porSecurityParameter,\porPuzzle),\porPuzzle),(\porSolution,\porPuzzle)\big)\geq1/\porReverseDistancePoly(\porSecurityParameter) \; ,
			\label{eq:reverse-goal}
		\end{equation}
		where the polynomial $\porReverseDistancePoly$, fixed in Step~1 below, depends only on $\porCompletenessSlack$, $\porEntropyThreshold$ and $\porReverseBitCount$, and not on $\porReverseSampler$.
		From an inverter that violates~\eqref{eq:reverse-goal} we build a cheating prover (Construction~\ref{con:threshold}) that is accepted almost as often as the honest prover, but whose transcript Eve, who holds its thresholds, can predict.
		This contradicts the entropy condition of the \IVPoR{}.

	\begin{proof}[Proof of Theorem~\ref{thm:reverse}]
		We prove the contrapositive: if $\porReverseNextBitSampler$ is not a \dowpuzz{}, the protocol violates the entropy condition~\eqref{eq:por-def}.
		Since $\porReverseNextBitSampler$ has one-bit solutions, this proves the theorem.

		\emph{Step 1: parameters and the conditional sampler.}
		By Definition~\ref{def:robust} there is a constant $d\geq0$ with $\porCompletenessSlack\geq\porSecurityParameter^{-d}$ and $\porEntropyThreshold\geq\porSecurityParameter^{-d}$ for all sufficiently large $\porSecurityParameter$.
		Set the target error
		\begin{equation}
			\porReverseDistanceBound=2^{-a(\porSecurityParameter)} \; ,
			\qquad a(\porSecurityParameter)=(d+3)\lceil\log_2\porSecurityParameter\rceil \; .
		\end{equation}
		Since $a(\porSecurityParameter)=O(\log\porSecurityParameter)$, $\porReverseDistanceBound$ is an inverse polynomial: $1/\porReverseDistanceBound\leq(2\porSecurityParameter)^{d+3}$.
		For $\porSecurityParameter\geq2$ it satisfies $\porReverseDistanceBound\leq\porSecurityParameter^{-(d+3)}\leq\porSecurityParameter^{-d}/8$, so for all sufficiently large $\porSecurityParameter$
		\begin{equation}
			\porReverseDistanceBound<\min\{1/4,\ \porCompletenessSlack/2,\ \porEntropyThreshold/4\} \; .
			\label{eq:reverse-xi}
		\end{equation}
		Next set
		\begin{equation}
			\porReverseDistancePoly(\porSecurityParameter)=\frac{10\porReverseBitCount}{\porReverseDistanceBound}=10\cdot2^{\porReverseBitCountLog+a(\porSecurityParameter)} \; .
			\label{eq:reverse-poly}
		\end{equation}
		This is a polynomial in $\porSecurityParameter$, because $\porReverseBitCount$ and $1/\porReverseDistanceBound$ are, and it depends only on $\porCompletenessSlack$, $\porEntropyThreshold$ and $\porReverseBitCount$.

		Assume, towards a contradiction, that $\porReverseNextBitSampler$ is not a \dowpuzz{}.
		There exists a \qpt{} algorithm $\porReverseSampler$ and an infinite set $\porReverseGoodSet\subseteq\N$ of security parameters such that for every $\porSecurityParameter\in\porReverseGoodSet$
		\begin{equation}
			\porDistance\big((\porReverseSampler(1^\porSecurityParameter,\porPuzzle),\porPuzzle),(\porSolution,\porPuzzle)\big)\leq1/\porReverseDistancePoly(\porSecurityParameter) \; .
			\label{eq:reverse-close}
		\end{equation}
		Reading outputs outside $\{0,1\}$ as $0$ does not increase this distance: it applies the same map to both distributions, and the map fixes every honest solution.
		Let
		\begin{equation}
			\porReverseSamplerProbability(\porReversePrefix)
			=\Pr[\porReverseSampler(1^\porSecurityParameter,\porReverseBitIndex,\porReversePrefix)=1] \; .
		\end{equation}
		The two distributions have the same puzzle marginal and binary solutions, so their distance is the average distance between two Bernoulli distributions.
		For every $\porSecurityParameter\in\porReverseGoodSet$ this gives
		\begin{equation}
			\frac1{\porReverseBitCount}\sum_{\porReverseBitIndex=1}^{\porReverseBitCount}
			\E_{\porReversePrefixRV}\left[\left|\porReverseBitProbability(\porReversePrefixRV)-\porReverseSamplerProbability(\porReversePrefixRV)\right|\right]
			\leq1/\porReverseDistancePoly \; .
			\label{eq:reverse-average}
		\end{equation}
		Finally, choose a power of two $\porReverseGridSize$ with $\porReverseGridSize\geq\porReverseDistancePoly$, and set $\porReverseTrials=\lceil \porReverseDistancePoly^2\ln(2\porReverseDistancePoly)/2\rceil$.
		Both are polynomial in $\porSecurityParameter$.

		\emph{Step 2: the threshold prover.}
		We now build a prover that the verifier accepts almost as often as the honest prover, but whose transcript Eve can predict.
		Sending, at each position, a fresh output of $\porReverseSampler$ would achieve the first goal but not the second, since Eve does not know the coins of $\porReverseSampler$.
		Instead, recall that a sample of $\Ber(\pi)$ can be produced from a uniform $\theta\in[0,1]$ by outputting $1$ if and only if $\theta<\pi$.
		The prover draws one such \emph{threshold} $\porReverseThreshold$ for every position $\porReverseBitIndex$ before the interaction, and Eve receives a copy.
		The verifier never sees the thresholds, so to the verifier the bit at position $\porReverseBitIndex$ on prefix $\porReversePrefix$ looks like a sample of $\Ber(\porReverseSamplerProbability(\porReversePrefix))$, and the transcript is close to honest.
		Eve holds the thresholds, so she can compute every bit.
		Two adjustments make this work.
		First, the prover does not know $\porReverseSamplerProbability(\porReversePrefix)$, so it uses an empirical estimate from $\porReverseTrials$ runs of $\porReverseSampler$.
		The estimate is accurate with high probability, and the estimation noise can change the bit only if $\porReverseThreshold$ falls between the estimate and its true value, which is unlikely.
		Second, the thresholds are drawn from the finite grid
		\begin{equation}
			\porReverseGrid=\left\{\frac{k-1/2}{\porReverseGridSize}:k=1,\ldots,\porReverseGridSize\right\} \; ,
			\label{eq:reverse-grid}
		\end{equation}
		so that they form a polynomial-size classical initial state.

		\begin{construction}[Threshold prover from a conditional sampler]\label{con:threshold}
			Let $\porReverseSampler$ be an admissible \qpt{} algorithm that takes $(1^\porSecurityParameter,\porReverseBitIndex,\porReversePrefix)$ as input; outputs outside $\{0,1\}$ are read as $0$.
			Let $\porReverseGridSize$, a power of two, and $\porReverseTrials$ be polynomial parameters.
			The prover $\porMaliciousProver$ is defined as follows.
			\begin{enumerate}
				\item
				\emph{Initial state.}
				Thresholds $\porReverseThreshold$, for $\porReverseBitIndex=1,\ldots,\porReverseBitCount$, are sampled independently and uniformly from $\porReverseGrid$.
				The prover and Eve, in her register $\porSideInformation$, each hold a copy of $\porReverseThresholdVector=(\porReverseThreshold)_{\porReverseBitIndex=1}^{\porReverseBitCount}$, and no threshold is ever sent.
				The prover also holds $\porReverseTrials\porReverseBitCount$ independent copies of the advice of $\porReverseSampler$, if any.

				\item
				\emph{Estimation.}
				At each prover bit position $\porReverseBitIndex$, on the current public prefix $\porReversePrefix$, the prover runs $\porReverseSampler(1^\porSecurityParameter,\porReverseBitIndex,\porReversePrefix)$ $\porReverseTrials$ times, each with fresh coins and a fresh advice copy.
				Let $\porEstimatedProbability(\porReversePrefix)$ be the fraction of runs that output $1$.

				\item
				\emph{Rounding.}
				The prover sends $1$ if $\porEstimatedProbability(\porReversePrefix)>\porReverseThreshold$, and $0$ otherwise.
			\end{enumerate}
		\end{construction}

		Let $\porMaliciousProver$ be the prover of Construction~\ref{con:threshold} with the parameters of Step~1.
		It makes $\porReverseTrials\porReverseBitCount$ calls to $\porReverseSampler$, so it is \qpt{}.
		Its initial state consists of polynomially many classical threshold bits, copied to $\porSideInformation$, and polynomially many copies of the advice of $\porReverseSampler$.
		The advice copies are part of the initial state, not obtained by cloning.
		Both kinds of initial state are admissible in the adversarial model of Section~\ref{sec:defs}.
		The same prover and the same family of initial states are used at every security parameter, whether or not it lies in $\porReverseGoodSet$.

		For the analysis, define an inefficient \emph{ideal prover} $\porReverseIdealProver$.
		It holds the same thresholds, and at position $\porReverseBitIndex$ on prefix $\porReversePrefix$ it sends $1$ if $\porReverseThreshold<\porReverseBitProbability(\porReversePrefix)$, and $0$ otherwise.
		It rounds the true honest probabilities instead of estimates, so for fixed $\porReverseThresholdVector$ and verifier tape $\porVerifierRandomTape$ its transcript $\porReverseIdealTranscript$ is deterministic.
		The cheating prover never runs $\porReverseIdealProver$; it is used only in analysis.

		\emph{Step 3: a coupling.}
		Fix $\porSecurityParameter\in\porReverseGoodSet$.
		We couple three executions that share the verifier tape $\porVerifierRandomTape$.
		Draw independent continuous thresholds $\porReverseContinuousThreshold$, uniform on $[0,1]$, and let $\porReverseThreshold=(\lceil\porReverseGridSize\porReverseContinuousThreshold\rceil-1/2)/\porReverseGridSize$ be the midpoint of the grid cell containing $\porReverseContinuousThreshold$.
		Then $\porReverseThreshold$ is uniform on $\porReverseGrid$, and $|\porReverseThreshold-\porReverseContinuousThreshold|\leq1/(2\porReverseGridSize)$.
		\begin{itemize}
			\item The \emph{continuous execution} sends $1$ at position $\porReverseBitIndex$ on prefix $\porReversePrefix$ if and only if $\porReverseContinuousThreshold<\porReverseBitProbability(\porReversePrefix)$.
			Since $\porReverseContinuousThreshold$ is independent of the past, this bit has distribution $\Ber(\porReverseBitProbability(\porReversePrefix))$, so by Lemma~\ref{lem:public-prefix} the transcript $\porHonestTranscript$ of this execution has the honest law jointly with $\porVerifierRandomTape$.
			\item The \emph{actual execution} runs $\porMaliciousProver$ with the thresholds $\porReverseThresholdVector$ and produces $\porReverseActualTranscript$.
			\item The \emph{ideal execution} runs $\porReverseIdealProver$ with the thresholds $\porReverseThresholdVector$ and produces $\porReverseIdealTranscript$.
		\end{itemize}
		The actual and ideal executions each have their true marginal law.

		Fix a position $\porReverseBitIndex$.
		On the event that the actual and continuous executions agree before position $\porReverseBitIndex$, they share the prefix $\porReversePrefix$ of the continuous execution, and the threshold $\porReverseContinuousThreshold$ and the estimator's fresh coins and advice copies at position $\porReverseBitIndex$ are independent of everything before it.
		By Hoeffding's inequality, $|\porEstimatedProbability(\porReversePrefix)-\porReverseSamplerProbability(\porReversePrefix)|>1/\porReverseDistancePoly$ with probability at most $2e^{-2\porReverseTrials/\porReverseDistancePoly^2}\leq1/\porReverseDistancePoly$.
		Otherwise, the two bits differ only if $\porReverseContinuousThreshold<\porReverseBitProbability(\porReversePrefix)$ and $\porReverseThreshold\geq\porEstimatedProbability(\porReversePrefix)$, or $\porReverseContinuousThreshold\geq\porReverseBitProbability(\porReversePrefix)$ and $\porReverseThreshold<\porEstimatedProbability(\porReversePrefix)$.
		In both cases $\porReverseContinuousThreshold$ lies in the interval between $\porReverseBitProbability(\porReversePrefix)$ and $\porEstimatedProbability(\porReversePrefix)$ extended by $1/(2\porReverseGridSize)$ at each end, whose length is at most $|\porReverseBitProbability(\porReversePrefix)-\porReverseSamplerProbability(\porReversePrefix)|+1/\porReverseDistancePoly+1/\porReverseGridSize$.
		Since the continuous prefix has the honest law, the probability of a first disagreement at position $\porReverseBitIndex$ is at most
		\begin{equation}
			\E_{\porReversePrefixRV}\left[\left|\porReverseBitProbability(\porReversePrefixRV)-\porReverseSamplerProbability(\porReversePrefixRV)\right|\right]
			+2/\porReverseDistancePoly+1/\porReverseGridSize \; .
		\end{equation}
		This bound does not assume that the prefixes of $\porMaliciousProver$ follow the honest law after a disagreement.
		For the ideal and continuous executions, the bits differ only if $\porReverseBitProbability(\porReversePrefix)$ lies between $\porReverseThreshold$ and $\porReverseContinuousThreshold$, which requires $|\porReverseContinuousThreshold-\porReverseBitProbability(\porReversePrefix)|\leq1/(2\porReverseGridSize)$; this has probability at most $1/\porReverseGridSize$ for every prefix.
		Summing first disagreements over the $\porReverseBitCount$ positions, and using~\eqref{eq:reverse-average} and $1/\porReverseGridSize\leq1/\porReverseDistancePoly$,
		\begin{align}
			\Pr[\porReverseActualTranscript\ne\porHonestTranscript]&\leq4\porReverseBitCount/\porReverseDistancePoly \; ,\label{eq:reverse-actual-honest}\\
			\Pr[\porReverseIdealTranscript\ne\porHonestTranscript]&\leq\porReverseBitCount/\porReverseDistancePoly \; ,\label{eq:reverse-ideal-honest}\\
			\Pr[\porReverseActualTranscript\ne\porReverseIdealTranscript]&\leq5\porReverseBitCount/\porReverseDistancePoly=\porReverseDistanceBound/2 \; .
			\label{eq:reverse-coupling}
		\end{align}

		\emph{Step 4: acceptance and predictability.}
		Acceptance is a function of $(\porTranscript,\porVerifierRandomTape)$, and $\porVerifierRandomTape$ is the same in all three executions.
		By~\eqref{eq:reverse-actual-honest}, the acceptance probability of $\porMaliciousProver$ differs from $\porHonestAcceptance$ by at most $4\porReverseBitCount/\porReverseDistancePoly\leq\porReverseDistanceBound$, even though $\porOfflineVerifier$ is inefficient.
		In the guessing task Eve holds $\porReverseThresholdVector$ and is given $\porVerifierRandomTape$.
		She computes $\porReverseIdealTranscript$ by simulating $\porReverseIdealProver$ against $\porOnlineVerifier$ with tape $\porVerifierRandomTape$, and outputs $\porReverseIdealTranscript$ as her guess for $\porReverseActualTranscript$.
		By~\eqref{eq:reverse-coupling} this guess is correct with probability at least $1-\porReverseDistanceBound$.
		Since $\pg$ is an optimum over all measurements, this guess need not be efficient or even computable.
		(In the finite algebraic gate model it is computable, because honest conditional probabilities on positive-probability prefixes can be compared exactly with rational thresholds.)
		Hence
		\begin{equation}
			\pg(\porReverseActualTranscript\mid\porSideInformation\porVerifierRandomTape)\geq1-\porReverseDistanceBound \; .
		\end{equation}

		\emph{Step 5: contradiction.}
		Let $\porSecurityParameter\in\porReverseGoodSet$ be large enough that~\eqref{eq:robust} and~\eqref{eq:reverse-xi} hold.
		Then $\porMaliciousProver$ is accepted with probability at least $\porHonestAcceptance-\porReverseDistanceBound\geq\porCompletenessThreshold+\porCompletenessSlack-\porReverseDistanceBound>\porCompletenessThreshold$, but
		\begin{equation}
			\porMinEntropy(\porReverseActualTranscript\mid\porSideInformation\porVerifierRandomTape)
			\leq -\log_2(1-\porReverseDistanceBound)
			\leq 4\porReverseDistanceBound<\porEntropyThreshold \; .
		\end{equation}
		Since $\porReverseGoodSet$ is infinite, this happens at arbitrarily large $\porSecurityParameter$, in particular beyond the cutoff $\porSecurityCutoff(\porMaliciousProver,\porInitialState)$ of Definition~\ref{def:por}.
		This contradicts the implication~\eqref{eq:por-def}.
		The same contradiction arises if Definition~\ref{def:por} is read as requiring the acceptance premise at all large $\porSecurityParameter$: a nonuniform advice bit, independent of the verifier's randomness, can select $\porMaliciousProver$ on $\porReverseGoodSet$ and the honest prover elsewhere.
		Hence $\porReverseNextBitSampler$ is a \dowpuzz{} with one-bit solutions.
	\end{proof}

	\subsection{Amplifying distributional puzzles}\label{sec:amplification}
	We prove Theorem~\ref{thm:amplification} in two steps,
	\begin{equation*}
		\dowpuzzshort
		\ \Longrightarrow\ \text{one-bit }\dowpuzzshort
		\ \Longrightarrow\ \pqowpuzzshort \; .
	\end{equation*}
	The puzzle from Section~\ref{sec:reverse} already has a one-bit solution, so for the implication from an \IVPoR{} we need only the second step.
	The first step lets us start from any puzzle of Definition~\ref{def:distpuzzle}.
	Throughout the proof we fix one of the three adversary classes in Theorem~\ref{thm:amplification} and call its algorithms admissible.

	Sampling each bit of a solution in isolation can lose all the correlations between the bits.
	For instance, two copies of the same fair bit and two independent fair bits have identical one-bit marginals.
	As in Construction~\ref{con:nextbit}, we therefore ask for the next bit given a prefix.
	Here we give the sampler the original puzzle and the preceding bits of the solution.
	Starting with the empty prefix, we can then use the sampler repeatedly to generate a whole solution.

	To bound the error we use the hybrid argument familiar from Yao's next-bit test~\cite{Yao82}.
	In the usual proof one keeps a prefix of the original string and fills the suffix with independent fair bits.
	Here we fill the suffix by sampling each bit conditioned on the prefix generated so far.
	The resulting lemma is a total variation analogue of the chain rule for KL-hardness in~\cite[Lemma~4.3]{VZ12} and~\cite[Section~9.1.1, Lemma~2]{CGG24}.

	\begin{lemma}[One-bit distributional puzzles]\label{lem:amp-next-bit}
		Let $(\porAmpSol,\porAmpPuzz)\leftarrow\Samp(1^\porSecurityParameter)$ be a \dowpuzz{} with distance bound $1/p$.
		There is an efficient, reversible encoding of $\porAmpSol$ as a string $Z$ of polynomially bounded length $b=b(\porSecurityParameter)$ such that, for $I$ uniform on $[b]$ and independent of $(\porAmpSol,\porAmpPuzz)$, the pair
		\begin{equation*}
			\big(Z_I,\,(\porAmpPuzz,I,Z_{<I})\big)
		\end{equation*}
		is a one-bit \dowpuzz{} with distance bound $1/(bp)$ in the same adversary class.
		Here $Z_{<i}$ denotes the first $i-1$ bits of $Z$.
	\end{lemma}
	\begin{proof}
		Think of $Z$ as the solution written in $b$ bits. We specify the padding at the end of the proof.
		Given a puzzle $y$ and a bit sampler $\porPuzzleAdversary$, start with the empty string.
		At each position $i$, append the bit returned by a fresh run of $\porPuzzleAdversary$ on the prefix generated so far,
		\begin{equation*}
			\widehat Z_i\leftarrow\porPuzzleAdversary(y,i,\widehat Z_{<i})
			\qquad (i=1,\ldots,b) \; .
		\end{equation*}
		Suppose first that $\porPuzzleAdversary$ samples the correct conditional distribution on every prefix of positive probability.
		For every $(z,y)$ of positive probability, the chain rule for probabilities gives
		\begin{equation*}
			\Pr[\widehat Z=z\mid\porAmpPuzz=y]
			=\prod_{i=1}^b \Pr[Z_i=z_i\mid \porAmpPuzz=y,Z_{<i}=z_{<i}]
			=\Pr[Z=z\mid\porAmpPuzz=y] \; ,
		\end{equation*}
		so the procedure samples the entire conditional distribution exactly.

		Now suppose that $\porPuzzleAdversary$ samples only approximately.
		The bit puzzle measures its error on honest prefixes $Z_{<i}$. The procedure above supplies prefixes $\widehat Z_{<i}$ that it has generated itself.
		An approximate sampler may even reach a prefix that never occurs in an honest solution.
		How can we bound the error of the whole string using only the guarantee on honest prefixes?

		For a fixed position $i$, write
		\begin{equation*}
			e_i=\porDistance\big((Z_i,\porAmpPuzz,Z_{<i}),\,
			(\porPuzzleAdversary(\porAmpPuzz,i,Z_{<i}),\porAmpPuzz,Z_{<i})\big) \; .
		\end{equation*}
		Since $I$ is uniform and included in the puzzle, the distance achieved by $\porPuzzleAdversary$ on the bit puzzle is exactly $\epsilon=\frac1b\sum_{i=1}^b e_i$.

		We generate the string from left to right. To bound the error, we replace the honest bits from right to left.
		First we resample the last bit using $\porPuzzleAdversary$, then we resample the last two bits, and so on.
		In this order, the prefix preceding the bit we are replacing is always honest.
		Formally, let $\porAmpHyb_i$ draw $(Z,\porAmpPuzz)$ honestly, keep the first $i$ bits of $Z$, and generate the remaining $b-i$ bits from left to right as above.
		It outputs the resulting string together with $\porAmpPuzz$.
		Thus $\porAmpHyb_b$ has law $(Z,\porAmpPuzz)$ and $\porAmpHyb_0$ has law $(\widehat Z,\porAmpPuzz)$.

		Both $\porAmpHyb_i$ and $\porAmpHyb_{i-1}$ start with the same distribution of $(\porAmpPuzz,Z_{<i})$.
		At position $i$ the former keeps $Z_i$ and the latter calls $\porPuzzleAdversary$.
		The distance between the two distributions up to this point is precisely $e_i$.
		Both hybrids then apply the same randomized procedure to complete the suffix, so this distance cannot increase.
		The triangle inequality gives
		\begin{equation*}
			\porDistance\big((Z,\porAmpPuzz),(\widehat Z,\porAmpPuzz)\big)
			\leq \sum_{i=1}^b\porDistance(\porAmpHyb_i,\porAmpHyb_{i-1})
			\leq \sum_{i=1}^b e_i=b\epsilon \; .
		\end{equation*}
		Decoding $\widehat Z$ therefore gives a sampler $\porReverseSampler$ for the original solution with error at most $b\epsilon$, since applying the same decoder to both strings cannot increase the distance.
		Thus, if $\porReverseSampler$ is admissible, the original puzzle's hardness gives $b\epsilon\geq1/p$, or $\epsilon\geq1/(bp)$.

		It remains to specify the encoding and check that the reduction preserves the adversary class.
		Fix an integer polynomial $B$ bounding the solution length, take $b$ to be the least power of two at least $B+1$, and put $Z=\porAmpSol\concat 1\concat 0^{b-|\porAmpSol|-1}$.
		Removing the last $1$ and all subsequent zeros recovers $\porAmpSol$. Decode $0^b$ as the empty string.
		The new sampler runs $\Samp$ and draws $I$ using $\log_2 b$ fair coins, so it is uniform \qpt{}.

		For any admissible $\porPuzzleAdversary$ we may map malformed answers to zero, which can only reduce its distance on the bit puzzle.
		The sampler $\porReverseSampler$ makes $b$ calls to $\porPuzzleAdversary$ and is admissible in the same class.
		If $\porPuzzleAdversary$ uses quantum advice $\rho_\porSecurityParameter$, the sampler receives $\rho_\porSecurityParameter^{\otimes b}$, one copy for each call.
		The bound $\epsilon\geq1/(bp)$ therefore holds for all sufficiently large $\porSecurityParameter$.
		Since $b<2(B+1)$, the same polynomial $2(B+1)p$ works in Definition~\ref{def:distpuzzle} for every $\porPuzzleAdversary$.
	\end{proof}

	We now turn to the second step. From here on, $(\porAmpSol,\porAmpPuzz)\leftarrow\Samp(1^\porSecurityParameter)$ denotes a one-bit \dowpuzz{}.
	A fair guess matches $\porAmpSol$ with probability $1/2$. What is hard, given $\porAmpPuzz=y$, is to output a bit whose probability of being one is close to $\Pr[\porAmpSol=1\mid\porAmpPuzz=y]$ on average over $y$.
	How can we use this sampling hardness to hide a long key?

	Consider first a single, uniformly random key bit.
	To encode zero, we sample many independent puzzle--solution pairs and reveal the puzzles, a random hash function and the hash of the solution bits.
	To encode one, we replace the hash value by a uniform string of the same length.
	We want an unbounded verifier to distinguish these two encodings almost perfectly, while they look nearly identical to an efficient inverter.
	Our plan is to hide a long key by encoding its bits independently in this way.
	The choice of hash length will depend on the gap between the conditional Shannon entropy of the solution bit and its computational analogue, conditional pseudoentropy.

	Write $h=\vne(\porAmpSol\mid\porAmpPuzz)$, with all logarithms and divergences in bits.
	We use the uniform definitions of Vadhan and Zheng in all three adversary models, with quantum samplers and tests from the chosen class.

	\begin{definition}[KL-hardness for sampling, adapted from~{\cite[Definition~3.5]{VZ12}}]
		$\porAmpSol$ is $\delta$ KL-hard for sampling given $\porAmpPuzz$ if for every admissible bit sampler $\porReverseSampler$ and all sufficiently large $\porSecurityParameter$,
		\begin{equation*}
			\porKL\big((\porAmpPuzz,\porAmpSol)\,\big\|\,(\porAmpPuzz,\porReverseSampler(\porAmpPuzz))\big)\geq\delta \; .
		\end{equation*}
	\end{definition}

	Conditional pseudoentropy asks how much entropy we can give a replacement bit $\porAmpWit$ while keeping $(\porAmpPuzz,\porAmpWit)$ indistinguishable from $(\porAmpPuzz,\porAmpSol)$ for a given test.
	We call $\porAmpWit$ a witness. It may have any conditional law given $(\porAmpPuzz,\porAmpSol)$, so the puzzle marginal stays fixed.
	For a random variable $Z$, the oracle $\porAmpOracle_Z$ returns an independent classical sample of $Z$ on each query.

	\begin{definition}[Conditional pseudoentropy, adapted from~{\cite[Definition~2.12]{VZ12}}]\label{def:amp-pseudoentropy}
		$\porAmpSol$ has pseudoentropy at least $k$ given $\porAmpPuzz$ if for every admissible binary oracle test $\porAmpDist$ and every positive integer $c$ there is a family of witnesses $\porAmpWit$ such that, for all sufficiently large $\porSecurityParameter$,
		\begin{align*}
			\vne(\porAmpWit\mid\porAmpPuzz)&\geq k-\porSecurityParameter^{-c} \; ,\\
			\left|\Pr[\porAmpDist^{\porAmpOracle}(\porAmpPuzz,\porAmpSol)=1]
			-\Pr[\porAmpDist^{\porAmpOracle}(\porAmpPuzz,\porAmpWit)=1]\right|&\leq\porSecurityParameter^{-c} \; ,
			\qquad \porAmpOracle=\porAmpOracle_{\porAmpPuzz,\porAmpSol,\porAmpWit} \; .
		\end{align*}
	\end{definition}
	The test receives one challenge pair. In both experiments it can also draw fresh triples $(\porAmpPuzz,\porAmpSol,\porAmpWit)$ independent of the challenge.
	The witness may depend on the test and on $c$. In particular, applying the definition separately to several tests could give a different witness for each one.

	\begin{lemma}[Binary pseudoentropy from KL-hardness]\label{lem:pseudoentropy}
		Let $(\porAmpSol,\porAmpPuzz)$ be jointly samplable by a uniform \qpt{} algorithm, with $\porAmpSol$ a bit.
		If $\porAmpSol$ is $\delta$ KL-hard for sampling given $\porAmpPuzz$ for a polynomial-time computable $\delta\geq1/\poly(\porSecurityParameter)$, then it has pseudoentropy at least $h+\delta$ given $\porAmpPuzz$.
	\end{lemma}
	Appendix~\ref{app:pseudoentropy} proves this binary version of the sampling-hardness implication of~\cite[Lemma~3.7 and Theorem~3.21]{VZ12}.
	The proof turns a test that distinguishes the honest bit from every high-entropy witness into a sampler violating KL-hardness.

	Let $1/p_0$ be the distance bound of our bit puzzle, including any loss in Lemma~\ref{lem:amp-next-bit}.
	Take $p_0$ to be a polynomial with positive integer coefficients, increasing it if necessary, and put $\delta=1/p_0^2$.
	By Pinsker's inequality~\eqref{eq:pinsker}, for every admissible sampler and all sufficiently large $\porSecurityParameter$,
	\begin{equation}
		\porKL\big((\porAmpPuzz,\porAmpSol)\,\big\|\,(\porAmpPuzz,\porReverseSampler(\porAmpPuzz))\big)
		\geq\frac{2}{\ln 2}\,\porDistance\big((\porAmpPuzz,\porAmpSol),(\porAmpPuzz,\porReverseSampler(\porAmpPuzz))\big)^2
		\geq 2\delta \; .
		\label{eq:amp-pinsker}
	\end{equation}
	Thus Lemma~\ref{lem:pseudoentropy} gives pseudoentropy at least $h+\delta$.
	Taking $\porReverseSampler$ to output an independent fair bit $U_1$ also bounds $h$ away from one, since
	\begin{equation}
		1-h=\porKL\big((\porAmpPuzz,\porAmpSol)\,\big\|\,(\porAmpPuzz,U_1)\big)\geq 2\delta \; .
		\label{eq:amp-gap}
	\end{equation}

	\begin{remark}[The role of the sampling oracle]\label{rem:amp-oracle}
		The sampling oracle in Definition~\ref{def:amp-pseudoentropy} can only help the distinguisher, since every admissible test without an oracle is an oracle test that makes no queries.
		Thus the conditional pseudoentropy is at least as large without the oracle as with it, and its gap above the honest conditional entropy $h$ is at least $\delta$ in both settings.
		Vadhan and Zheng use the sampling oracle to compose their uniform pseudoentropy guarantee over independent copies~\cite[discussion following Definitions~2.10 and~2.11]{VZ12}.
		Here it serves the same purpose by supplying fresh witness pairs in the hybrid below.
	\end{remark}

	We will hash many independent solution bits at once, so we need to use the guarantee for one pair against a test $W$ on $r$ pairs.
	Let $W$ be admissible and $r$ a polynomially bounded, efficiently computable power of two.
	Write $P$ and $Q$ for the laws of $(\porAmpPuzz,\porAmpSol)$ and $(\porAmpPuzz,\porAmpWit)$, respectively.
	With two pairs the usual hybrid passes from $P\otimes P$ through $P\otimes Q$ to $Q\otimes Q$.
	A single test can make both comparisons by flipping a fair coin to decide where to put its challenge.
	If it puts the challenge first, it draws the second pair from $Q$. If it puts the challenge second, it draws the first pair from $P$.
	The intermediate law $P\otimes Q$ thus occurs with the same weight in both experiments and cancels in the difference.
	The oracle makes this test efficient even when the witness is hard to sample.
	From a fresh triple $(y,x,c)$ we keep $(y,x)$ for a sample from $P$ or $(y,c)$ for a sample from $Q$.

	In general, the oracle test $\porAmpDist_W$ chooses $j$ uniformly in $[r]$, inserts its challenge at position $j$, and fills the preceding positions from $P$ and the subsequent positions from $Q$, using a fresh oracle call for each pair.
	It then returns the output of $W$.
	Let $u_j$ be the probability that $W$ accepts when the first $j$ pairs come from $P$ and the remaining $r-j$ pairs come from $Q$.
	At position $j$ the two challenges give acceptance probabilities $u_j$ and $u_{j-1}$, so
	\begin{equation*}
		\Pr[\porAmpDist_W^{\porAmpOracle}(\porAmpPuzz,\porAmpSol)=1]
		-\Pr[\porAmpDist_W^{\porAmpOracle}(\porAmpPuzz,\porAmpWit)=1]
		=\frac1r\sum_{j=1}^r(u_j-u_{j-1})=\frac{u_r-u_0}{r} \; .
	\end{equation*}
	The test $\porAmpDist_W$ depends on $W$ and $r$, and learns about the witness only through its oracle.
	For each $c$, applying Definition~\ref{def:amp-pseudoentropy} once to this test gives a single witness for the entire hybrid, with $|u_r-u_0|\leq r\porSecurityParameter^{-c}$ and $\vne(\porAmpWit\mid\porAmpPuzz)\geq h+\delta-\porSecurityParameter^{-c}$ for all sufficiently large $\porSecurityParameter$.

	By taking $c$ large enough, we can make $r\porSecurityParameter^{-c}$ smaller than any prescribed inverse polynomial and ensure $\porSecurityParameter^{-c}\leq\delta/4$.
	If we use $m$ independent pairs for each hash, additivity of conditional Shannon entropy gives
	\begin{equation*}
		\vne(\porAmpSol^m\mid\porAmpPuzz^m)=mh \; ,\qquad
		\vne(\porAmpWit^m\mid\porAmpPuzz^m)\geq m(h+3\delta/4) \; .
	\end{equation*}
	Consider a hash length $L$ well inside this interval.
	With high probability the honest solution string belongs to a set determined by the puzzles with far fewer than $2^L$ elements.
	Its hash can then take only a small fraction of the possible values.
	For the witness, the same length leaves enough entropy to extract $L$ nearly uniform bits.
	An efficient test that could tell the honest hash from a uniform string could therefore distinguish honest pairs from witness pairs by hashing them first.
	The length must work for every witness meeting the entropy bound, since we will choose the witness only after constructing a test from the inverter.

	To choose the lengths without computing $h$, we use a grid.
	Call the ratio $\ell=L/m$ a level.
	We want the grid spacing to be at most $\delta/4$ and the entropy gap $m\delta$ to dominate the fluctuations of order $\sqrt{m\porSecurityParameter}$ in the next proof.
	Accordingly, let $g$ and $m$ be the least powers of two at least $4p_0^2$ and $1024\porSecurityParameter p_0^4$, respectively, and set
	\begin{equation*}
		\porAmpGrid=\{1/g,2/g,\ldots,1\} \; ,\qquad L_\ell=m\ell \quad(\ell\in\porAmpGrid) \; .
	\end{equation*}
	Since $m$ and $g$ are powers of two and $m\geq g$, all the $L_\ell$ are positive integers.
	For a bit $A$ jointly distributed with $\porAmpPuzz$, draw $m$ independent copies of $(\porAmpPuzz,A)$ and an independent uniform affine map $F:\{0,1\}^m\to\{0,1\}^{L_\ell}$ over $\field_2$.
	Write
	\begin{equation*}
		\porAmpPair_\ell(A)=(\porAmpPuzz^m,F,F(A^m)) \; ,\qquad
		\porAmpPair_\ell^{\mathrm{unif}}=(\porAmpPuzz^m,F,U_{L_\ell}) \; ,
	\end{equation*}
	where $U_{L_\ell}$ is uniform and independent of the other registers.
	Construction~\ref{con:amp} below uses $\porAmpPair_\ell(\porAmpSol)$ and $\porAmpPair_\ell^{\mathrm{unif}}$ as its two encodings.
	The distribution $\porAmpPair_\ell(\porAmpWit)$ will serve as an intermediate distribution in the security proof.

	\begin{lemma}[A hash length between the two entropies]\label{lem:amp-correct}
		For all sufficiently large $\porSecurityParameter$, there is a level $\ell^*$ depending only on the honest law and the parameters such that
		\begin{align*}
			\porDistance\big(\porAmpPair_{\ell^*}(\porAmpSol),\porAmpPair_{\ell^*}^{\mathrm{unif}}\big)&\geq1-2\cdot2^{-\porSecurityParameter} \; ,\\
			\porDistance\big(\porAmpPair_{\ell^*}(\porAmpWit),\porAmpPair_{\ell^*}^{\mathrm{unif}}\big)&\leq2\cdot2^{-\porSecurityParameter}
			\quad\text{whenever }\vne(\porAmpWit\mid\porAmpPuzz)\geq h+3\delta/4 \; .
		\end{align*}
	\end{lemma}
	\begin{proof}
		Choose $\ell^*$ to be the first grid point at or above $h+\delta/4$.
		Such a point exists by~\eqref{eq:amp-gap}, and the grid spacing $1/g\leq\delta/4$ gives
		\begin{equation*}
			h+\delta/4\leq\ell^*\leq h+\delta/2 \; .
		\end{equation*}
		Thus $L=m\ell^*$ is at least $m\delta/4$ away from either end of the entropy interval.
		Put $d=4\lceil\sqrt{m\porSecurityParameter}\rceil$.
		Our choice of $m$ gives $m\delta/4\geq8\sqrt{m\porSecurityParameter}\geq d+2\porSecurityParameter$, so
		\begin{equation*}
			mh+d+2\porSecurityParameter\leq L\leq m(h+3\delta/4)-d-2\porSecurityParameter \; .
		\end{equation*}

		We use the two tails of the same concentration bound.
		For $A=\porAmpSol$ or $A=\porAmpWit$, write $h_A=\vne(A\mid\porAmpPuzz)$ and $p_A(u\mid y^m)=\Pr[A^m=u\mid\porAmpPuzz^m=y^m]$.
		The random variable $-\log p_A(A^m\mid\porAmpPuzz^m)$ is a sum of $m$ independent terms of mean $h_A$.
		By~\cite[Theorem~2]{HR11}, the probability of each tail outside $[mh_A-d,mh_A+d]$ is at most $2^{-\porSecurityParameter}$, since $d/m\leq1$ and $4>\sqrt{2}\log_2 5$.

		For the honest bit, consider the set
		\begin{equation*}
			S(y^m)=\{u:p_{\porAmpSol}(u\mid y^m)\geq 2^{-mh-d}\} \; .
		\end{equation*}
		The upper tail bound gives $\Pr[\porAmpSol^m\in S(\porAmpPuzz^m)]\geq1-2^{-\porSecurityParameter}$, and $|S(y^m)|\leq 2^{mh+d}$ for every $y^m$ in the support.
		Given the puzzles and $F$, test whether the last component belongs to $F(S(y^m))$.
		The honest hash passes with probability at least $1-2^{-\porSecurityParameter}$, while a uniform string passes with probability at most $2^{mh+d-L}\leq2^{-2\porSecurityParameter}$.
		The difference proves the first bound.

		For the witness, the lower tail bound lets us discard the strings with $p_{\porAmpWit}(u\mid y^m)>2^{-mh_{\porAmpWit}+d}$ at an average cost of at most $2^{-\porSecurityParameter}$ in probability mass.
		The retained joint subdistribution has $\porMinEntropy(\porAmpWit^m\mid\porAmpPuzz^m)\geq m h_{\porAmpWit}-d$, giving the smooth conditional min-entropy bound needed for privacy amplification.
		Fix $y^m$ and let $w$ be the remaining subdistribution, of mass $a$.
		Every remaining string has small weight, so $\sum_u w(u)^2\leq a\max_u w(u)\leq 2^{-mh_{\porAmpWit}+d}$.
		We apply the collision calculation of the leftover hash lemma~\cite[Lemma~4.8]{HILL99} to $w$.
		Write $w_F(z)=\sum_{u:F(u)=z}w(u)$.
		Expanding the square and using $\Pr_F[F(u)=F(v)]=2^{-L}$ for $u\ne v$ gives
		\begin{equation*}
			\E_F\sum_z\big(w_F(z)-a2^{-L}\big)^2
			=(1-2^{-L})\sum_u w(u)^2 \; .
		\end{equation*}
		By Cauchy--Schwarz and the upper bound on $L$,
		\begin{equation*}
			\E_F\sum_z\left|w_F(z)-a2^{-L}\right|
			\leq\sqrt{2^L\sum_u w(u)^2}
			\leq 2^{(L-mh_{\porAmpWit}+d)/2}\leq 2^{-\porSecurityParameter} \; .
		\end{equation*}
		Restoring the mass on both sides adds at most $1-a$ to the total variation distance.
		Averaging over $\porAmpPuzz^m$ gives the second bound, since $\E[1-a]\leq2^{-\porSecurityParameter}$.
	\end{proof}

	At level $\ell^*$ the two encodings are almost perfectly distinguishable, so an unbounded verifier can recover a key bit with very small error.
	To make guessing the whole key unlikely, we encode $n\geq\porSecurityParameter$ independent bits.
	The sampler does not know $\ell^*$, so it generates an independent key at every level.
	Some levels may be too short for reliable decoding, so the verifier checks a level only if its decoder recovers the entire key with high probability in an honest execution.

	\begin{construction}[One-way puzzle from a one-bit distributional puzzle]\label{con:amp}
		Let $\Samp$ be a one-bit \dowpuzz{}, and let $g$, $m$, $\porAmpGrid$, $L_\ell$, $\porAmpPair_\ell(\porAmpSol)$ and $\porAmpPair_\ell^{\mathrm{unif}}$ be as above.
		Let $n$ be the least power of two at least $\porSecurityParameter$.

		\emph{Sampler.} On input $1^\porSecurityParameter$:
		\begin{enumerate}
			\item
			For each level $\ell\in\porAmpGrid$, draw a key $K_\ell$ uniformly from $\{0,1\}^n$.

			\item
			For each $\ell\in\porAmpGrid$ and $i\in[n]$, encode the bit $K_{\ell,i}$ by
			\begin{equation*}
				s_{\ell,i}\leftarrow
				\begin{cases}
					\porAmpPair_\ell(\porAmpSol) & \text{if }K_{\ell,i}=0 \; ,\\
					\porAmpPair_\ell^{\mathrm{unif}} & \text{if }K_{\ell,i}=1 \; ,
				\end{cases}
			\end{equation*}
			using fresh pairs from $\Samp$, a fresh affine map and fresh coins for each $(\ell,i)$.

			\item
			Output the solution $K=(K_\ell)_{\ell\in\porAmpGrid}$ and the puzzle $s=(s_{\ell,i})_{\ell\in\porAmpGrid,\,i\in[n]}$.
		\end{enumerate}

		\emph{Verifier.} On input a puzzle $s$ and a candidate solution $K'$:
		\begin{enumerate}
			\item
			Reject if $s$ or $K'$ is malformed.

			\item
			For each $\ell\in\porAmpGrid$, let $s_\ell=(s_{\ell,1},\ldots,s_{\ell,n})$, and let $T_\ell(s_\ell)\in\{0,1\}^n$ be obtained by choosing, at each coordinate, the bit more likely to have produced $s_{\ell,i}$, breaking ties towards zero.

			\item
			Accept exactly when
			\begin{equation*}
				K'_\ell=T_\ell(s_\ell)\quad\text{for every }\ell\in\porAmpGood_\porSecurityParameter \; ,
				\qquad
				\porAmpGood_\porSecurityParameter=\{\ell\in\porAmpGrid:\Pr[T_\ell(s_\ell)\ne K_\ell]\leq2n2^{-\porSecurityParameter}\} \; .
			\end{equation*}
		\end{enumerate}
	\end{construction}

	The sampler is a uniform \qpt{} algorithm that uses only honest pairs, independent fair coins and binary affine maps.
	The probability defining $\porAmpGood_\porSecurityParameter$ is over a fresh uniform key and its encoding at that level.
	Hence the set of checked levels depends only on the sampler and the security parameter.
	The verifier can compute the probability masses and decoding errors by exhaustive classical simulation and exact comparison of algebraic numbers in the gate model of Section~\ref{sec:defs}.

	For two equally likely encodings with laws $P_0,P_1$, the optimal bit error is
	\begin{equation*}
		\frac12\sum_z\min\{P_0(z),P_1(z)\}=\frac{1-\porDistance(P_0,P_1)}2 \; .
	\end{equation*}
	At $\ell^*$, Lemma~\ref{lem:amp-correct} bounds this error by $2^{-\porSecurityParameter}$.
	A union bound over the $n$ bits gives $\Pr[T_{\ell^*}(s_{\ell^*})\ne K_{\ell^*}]\leq n2^{-\porSecurityParameter}$, so the verifier checks $\ell^*$.
	A second union bound, over the at most $g$ checked levels, gives an honest rejection probability of at most $2gn2^{-\porSecurityParameter}$.

	To understand security, consider an inverter that often passes verification.
	It must often recover $K_{\ell^*}$, since the verifier checks this level and its decoder is almost always correct.
	Now replace the honest pairs at level $\ell^*$ by independent witness pairs with $\vne(\porAmpWit\mid\porAmpPuzz)\geq h+3\delta/4$.
	By Lemma~\ref{lem:amp-correct}, the two encodings then have almost the same distribution, so even an unbounded inverter can do little better than guess the key.
	We will use this drop in the recovery probability to distinguish honest pairs from witness pairs.

	To make this precise, fix an admissible inverter $\porPuzzleAdversary$, reading a missing or malformed level output as $0^n$.
	Let $p_\ell(A)$ denote the probability that $\porPuzzleAdversary$ recovers the sampled key $K_\ell$ when we use $\porAmpPair_\ell(A)$ to encode zeros at level $\ell$.
	Ones at that level still have the uniform encoding, and we generate all other levels honestly.
	In particular, $p_\ell(\porAmpSol)$ is the probability of recovering $K_\ell$ in the actual puzzle.
	We can test for recovery simply by comparing the inverter's answer with the key we sampled ourselves.

	At a fixed level $\ell$, the hybrid above turns the recovery gap $a_\ell=p_\ell(\porAmpSol)-p_\ell(\porAmpWit)$ into a signed difference of $a_\ell/(nm)$ on a single challenge pair, since each of the $n$ key bits uses $m$ samples.
	The difficulty for a uniform test is that we do not know how to compute $\ell^*$.
	A separate application of Definition~\ref{def:amp-pseudoentropy} at each level could give us a different witness each time.

	Choosing the level uniformly introduces a further difficulty.
	Even a large positive gap at $\ell^*$ could be cancelled by negative gaps at other levels.
	We can avoid this cancellation by running the inverter twice more at the chosen level, once on honest pairs and once on witness pairs.
	The difference of the two recovery indicators has mean $a_\ell$.
	Multiplying the signed difference $a_\ell/(nm)$ by this independent estimate gives $a_\ell^2/(nm)$ in expectation.
	The next lemma implements this multiplication with a single output bit.

	\begin{lemma}[A single oracle test for all levels]\label{lem:amp-hybrid}
		There is an admissible oracle test $\porAmpDist$ that uses three fresh runs of $\porPuzzleAdversary$ and satisfies, for every witness $\porAmpWit$ and $\porAmpOracle=\porAmpOracle_{\porAmpPuzz,\porAmpSol,\porAmpWit}$,
		\begin{align*}
			&\Pr[\porAmpDist^{\porAmpOracle}(\porAmpPuzz,\porAmpSol)=1]
			-\Pr[\porAmpDist^{\porAmpOracle}(\porAmpPuzz,\porAmpWit)=1]\\
			&\hspace{3em}=\frac1{gnm}\sum_{\ell\in\porAmpGrid}
			\big(p_\ell(\porAmpSol)-p_\ell(\porAmpWit)\big)^2 \; .
		\end{align*}
	\end{lemma}
	\begin{proof}
		Choose $\ell$ uniformly from $\porAmpGrid$ and condition on this choice.
		View recovery of $K_\ell$ as a binary test on $nm$ pairs, grouped into $n$ blocks of size $m$.
		The test draws a fresh key $K_\ell$ and, independently for each block, a hash function.
		If the corresponding key bit is zero, it hashes the $m$ solution components.
		If the bit is one, it keeps the puzzle components and the hash function but uses an independent uniform string as the hash value.
		In this way even a block encoding one uses exactly $m$ pairs, and its distribution is the same for honest and witness pairs.
		The test generates the other levels honestly, runs $\porPuzzleAdversary$ and checks whether it recovered $K_\ell$.

		Apply the random-position hybrid with $r=nm$ to this test.
		Insert the challenge at a uniform position, drawing honest pairs before it and witness pairs after it from fresh oracle triples.
		Let $B$ be the resulting recovery indicator.
		The two endpoints of the hybrid have recovery probabilities $p_\ell(\porAmpSol)$ and $p_\ell(\porAmpWit)$, so the telescoping identity gives
		\begin{equation*}
			\Pr[B=1\mid\ell,\text{honest challenge}]
			-\Pr[B=1\mid\ell,\text{witness challenge}]=\frac{a_\ell}{nm} \; .
		\end{equation*}

		Now run the two endpoint experiments independently at the same level, using fresh oracle samples, keys, hash functions and inverter states.
		Let $Z$ be the recovery indicator in the honest experiment minus the recovery indicator in the witness experiment.
		Then $Z\in\{-1,0,1\}$, $\E[Z\mid\ell]=a_\ell$, and conditioned on $\ell$, $Z$ is independent of the challenge and $B$.

		The oracle test outputs $B$ if $Z=1$, $1-B$ if $Z=-1$, and zero if $Z=0$.
		Complementing $B$ reverses the sign of the difference in acceptance probabilities.
		Thus the difference at level $\ell$ is
		\begin{equation*}
			\big(\Pr[Z=1\mid\ell]-\Pr[Z=-1\mid\ell]\big)\frac{a_\ell}{nm}
			=\frac{a_\ell^2}{nm} \; .
		\end{equation*}
		Averaging over the $g$ levels gives the claimed identity.
		Both the level and the sample position can be drawn exactly with fair coins since $g$ and $nm$ are powers of two.
	\end{proof}

	\begin{proof}[Proof of Theorem~\ref{thm:amplification}]
		Apply Lemma~\ref{lem:amp-next-bit} if necessary and apply Construction~\ref{con:amp} to the resulting bit sampler.
		We have shown that its honest rejection probability is at most $2gn2^{-\porSecurityParameter}$.
		For security, suppose that an admissible inverter $\porPuzzleAdversary$ passes verification with probability at least $1/p$ for infinitely many security parameters, for some polynomial $p$.

		Consider any sufficiently large such parameter.
		Whenever the verifier accepts, the inverter's answer at the checked level $\ell^*$ agrees with the decoded key $T_{\ell^*}(s_{\ell^*})$.
		The decoder itself disagrees with the sampled key with probability at most $2n2^{-\porSecurityParameter}$. Hence
		\begin{equation*}
			p_{\ell^*}(\porAmpSol)\geq 1/p-2n2^{-\porSecurityParameter} \; .
		\end{equation*}

		Now take any witness with $\vne(\porAmpWit\mid\porAmpPuzz)\geq h+3\delta/4$.
		In the experiment defining $p_{\ell^*}(\porAmpWit)$, replace the encoding of each zero at level $\ell^*$ by the uniform encoding.
		For each fixed key, Lemma~\ref{lem:amp-correct} bounds the change in total variation by $2\cdot2^{-\porSecurityParameter}$ per replacement.
		Summing over at most $n$ positions and averaging over the key bounds the change in the joint law of the key and puzzle by $2n2^{-\porSecurityParameter}$.
		Now both values of each bit have the same encoding law and the other levels were generated independently.
		The entire puzzle is therefore independent of the uniform key $K_{\ell^*}$, so the probability of recovering it is $2^{-n}$.
		Accounting for the change in total variation gives
		\begin{equation*}
			p_{\ell^*}(\porAmpWit)\leq2^{-n}+2n2^{-\porSecurityParameter} \; .
		\end{equation*}
		Thus $p_{\ell^*}(\porAmpSol)-p_{\ell^*}(\porAmpWit)\geq1/(2p)$ for all sufficiently large parameters in the infinite set.
		Every term in Lemma~\ref{lem:amp-hybrid} is nonnegative.
		Keeping only the $\ell^*$ term shows that one fixed oracle test has advantage at least $1/(4p^2gnm)$ against every such witness.

		Finally, fix this test and choose a positive integer $c$ large enough that
		\begin{equation*}
			\porSecurityParameter^{-c}<\min\{\delta/4,\,1/(4p^2gnm)\}
		\end{equation*}
		for all sufficiently large $\porSecurityParameter$.
		By~\eqref{eq:amp-pinsker} and Lemma~\ref{lem:pseudoentropy}, Definition~\ref{def:amp-pseudoentropy} supplies a witness for this test.
		The first bound on $\porSecurityParameter^{-c}$ ensures that the witness has conditional entropy at least $h+3\delta/4$.
		The second bounds the test's advantage strictly below $1/(4p^2gnm)$, contradicting the lower bound on the infinite set.
	\end{proof}

	\begin{remark}[Advice]\label{rem:amp-advice}
		The reduction uses the inverter only through fresh runs on classical inputs.
		In the quantum-advice model, if the inverter uses advice $\rho_\porSecurityParameter$, the test in Lemma~\ref{lem:amp-hybrid} receives $\rho_\porSecurityParameter^{\otimes 3}$.
		The sampler in Appendix~\ref{app:pseudoentropy} makes polynomially many calls to this same test, so a polynomial tensor power of the original advice suffices.
	\end{remark}

	Together with Proposition~\ref{prop:puzzle-dist}, Theorem~\ref{thm:amplification} shows that in each of the three models, \dowpuzzs{}, one-bit \dowpuzzs{} and \pqowpuzzs{} are equivalent.
	With Theorems~\ref{thm:main}, \ref{thm:qubit-por} and~\ref{thm:reverse}, this gives Corollary~\ref{cor:characterization} and Remark~\ref{rem:other-models}.

\section{Discussion}\label{sec:discussion}
	This section proves the instantiations from one-way functions and statistically hiding commitments quoted in Section~\ref{sec:intro-consequences}, compares Corollary~\ref{cor:characterization} with the characterization of quantum advantage of~\cite{MSY25}, discusses what inefficient verification means for certified randomness, and collects open questions.

	\subsection{One-way functions and statistically hiding commitments}\label{sec:instantiations}
	\begin{corollary}[Post-quantum one-way functions suffice]\label{cor:owf}
		A post-quantum one-way function, secure against the same class of nonuniform quantum adversaries with polynomial-size quantum advice, implies an \ivpor{}, and in particular a weak \ivpor{}.
	\end{corollary}
	\begin{proof}
		For a one-way function $\porOneWayFunction$, sample a uniform input $\porOWFInput$ and set $\porOWFImage=\porOneWayFunction(\porOWFInput)$.
		The puzzle is $\porOWFImage$, the solution is $\porOWFInput$, and verification checks $\porOneWayFunction(\porOWFInput)=\porOWFImage$.
		This is a post-quantum one-way puzzle.
		Apply Theorems~\ref{thm:main} and~\ref{thm:qubit-por}.
	\end{proof}

		The protocol of~\cite{MA26shbc} uses post-quantum statistically hiding bit commitments (PQ-SHBC). These are classical commitments with \ppt{} honest parties and statistical hiding against unbounded receivers. Binding is required only in the weak, double-opening sense: no nonuniform \qpt{} sender with quantum advice can output, for the same transcript, classical openings to both bits, except with negligible probability.
		This notion is strictly weaker than sum-binding~\cite{quantum_bit_commitment_owp} and collapse-binding~\cite{unruh16,spooner2023collapsing}, and it gives up much of what a commitment is meant to provide. It only forbids opening to both bits at once, so a quantum sender need not be committed to any bit at the end of the commit phase: relative to an oracle, it can decide which bit it committed to in hindsight, after the commit phase~\cite{ARU14}.
		Nonetheless, even under this weak notion, Corollary~\ref{cor:characterization} subsumes the existence result of~\cite{MA26shbc}, by the following proposition.

		\begin{proposition}[Classical statistically hiding commitments imply one-way functions]\label{prop:shbc-owf}
			If PQ-SHBC whose honest sender and receiver are classical \ppt{} algorithms exist, then post-quantum one-way functions exist, and hence \ivpors{} exist.
		\end{proposition}

		\begin{proof}
			In~\cite{MA26shbc}, the opening check is deterministic and depends only on the transcript.
			We use it in canonical form: the decommitment is the sender's random tape, and the check replays the honest sender against the receiver's messages in the transcript.
			This is without loss of generality: commitments in~\cite{MA26shbc} are perfectly correct, so an honest sender holding any tape that reproduces the transcript can compute an opening that the original check accepts.
			Hence the polynomial-time function $f(b,r_S,r_R)=t$, which maps a bit and the two honest random tapes to the commitment transcript, is post-quantum one-way.
			Indeed, a malicious sender can commit honestly to a uniform bit $b$ with tape $r_S$, run a \qpt{} inverter on the transcript $t$, and obtain $(b',r_S',r_R')$ with $f(b',r_S',r_R')=t$, so that $r_S'$ is a valid opening of $t$ to $b'$.
			By statistical hiding, $b$ is almost independent of $t$. If the inverter succeeds with probability $\varepsilon$, then $b'\neq b$ with probability at least $\varepsilon/2-\negl(\porSecurityParameter)$.
			In that event the sender holds, in a single execution, two classical openings, $r_S$ to $b$ and $r_S'$ to $b'$. This is exactly the event that the weak notion rules out.
			The weakness of the notion does not matter here: one opening comes from the honest commitment, the other from the inverter, and neither requires the sender to have been committed to a bit.
			The argument keeps the inverter's quantum advice.
			A post-quantum one-way function is a special case of a \pqowpuzzshort{}, so Corollary~\ref{cor:owf} gives an \IVPoR{}.
		\end{proof}

		The same holds for the instantiation of~\cite{MA26shbc} from post-quantum one-way permutations.
		A second route goes through~\cite{GMMY24}, where QCCC commitments with computational hiding and only \emph{weak honest binding} imply distributional one-way puzzles. Weak honest binding means that an adversary given an honest commitment transcript to $m$, but not the committer's state, cannot open it to some $m'\neq m$. It is implied by the double-opening notion: commit honestly, then run that adversary. This route also covers commitments whose honest parties compute quantumly.

	\subsection{Comparison with the characterization of quantum advantage}\label{sec:msy-comparison}
		This work is modeled on the characterization of inefficiently verifiable quantum advantage by Morimae, Shirakawa and Yamakawa~\cite{MSY25}.
		They ask which assumption is minimal for proofs of quantumness with a classical verifier and an unbounded final decision, and answer: classically secure one-way puzzles.
		We ask the same question for proofs of randomness, and the answer replaces classical security with post-quantum security (Section~\ref{sec:intro-results}).
		The necessity directions share the idea of Ostrovsky~\cite{Ost91} recalled in Section~\ref{sec:intro-overview}.
		In~\cite{MSY25}, if quantum advantage samplers do not exist, the honest transcript has a classical simulator.
		The function that maps a round index $k$ and the simulator's coins to $k$ and the simulated transcript up to the $k$-th verifier message is then distributionally inverted, which is possible if classically secure one-way functions do not exist, and the inverse yields the next prover message.
		Theorem~\ref{thm:reverse} needs no simulator: its puzzle runs the honest protocol itself, with a random transcript prefix as the puzzle and the next prover \emph{bit} as the solution.
		The remaining differences come from the adversary being quantum.
		\begin{itemize}
			\item \emph{Necessity.} In~\cite{MSY25} a breaker yields a classical prover, which contradicts classical soundness directly. Here a breaker yields a quantum prover, and the contradiction must be with the entropy condition. A quantum sampler can create fresh randomness unknown to Eve, so Section~\ref{sec:reverse} estimates its conditional probabilities and rounds them against thresholds shared with Eve. This approximation is quantitative, which is why robustness enters.
			\item \emph{Sufficiency.} The construction in~\cite{MSY25} goes through a dichotomy: either the puzzle sampler's distribution is hard to sample classically, which gives a non-interactive proof of quantumness in the style of Aaronson~\cite{Aar14}, or a classically secure one-way function exists, which gives one via~\cite{MY24}. Against quantum adversaries the first branch is empty, since every efficient quantum sampler can be sampled by a quantum adversary. We therefore construct a qubit test directly from the puzzle, using post-quantum interactive hashing~\cite{CHV26} (Section~\ref{sec:construction}), and compile it into a proof of randomness (Section~\ref{sec:qubit-tests}).
			\item \emph{Amplification.} The puzzles in~\cite{MSY25} have correctness $1-\negl(\porSecurityParameter)$ but only inversion probability at most $1-1/\poly(\porSecurityParameter)$~\cite[Theorem~1.1]{MSY25}, and the authors note that gap amplification for classically secure one-way puzzles is not known. For post-quantum puzzles amplification is available (\cite{CGG24} and Theorem~\ref{thm:amplification}), so our characterization is in terms of strong puzzles.
			\item \emph{Adversary model.} Both directions of~\cite{MSY25} use uniform adversaries, some steps rely on uniformity, and the nonuniform variant is left open~\cite[Remarks~2.15--2.16 and Appendix~A]{MSY25}. Our characterization holds for uniform adversaries, circuit families and quantum advice (Remark~\ref{rem:other-models}).
		\end{itemize}
		In particular, assumptions that limit only classical computation suffice for inefficiently verifiable quantum advantage~\cite{MSY25}, but they give certified randomness only if they give \pqowpuzzs{} (Section~\ref{sec:intro-consequences}).
		Certifying randomness is also strictly harder than certifying quantumness relative to an oracle.
		Relative to the classical oracle of~\cite[Theorem~1.3]{GLM26}, $\mathsf{BQP}=\mathsf{PSPACE}$ and a public-coin proof of quantumness with an efficient classical verifier exists, which is in particular an \ivpoqshort{}.
		Relative to the same oracle no \IVPoR{} exists.
		The honest prover's conditional next-bit probabilities are computable in polynomial space, and hence by an efficient quantum algorithm, so the threshold prover of Section~\ref{sec:reverse} can be run efficiently.
		It is accepted almost as often as the honest prover, while Eve, who holds its thresholds, predicts its transcript except with inverse-polynomially small probability, below the entropy threshold of a robust protocol.

	\subsection{Inefficient verification}\label{sec:inefficient-verification}
		Inefficient verification is not merely a theoretical relaxation.
		The quantum advantage experiment of Google~\cite{Arute19} is verified by linear cross-entropy benchmarking, which requires simulating the circuit classically, at a cost exponential in the number of qubits; for the largest circuits, it was estimated from simpler patch and elided circuits.
		This is acceptable because a demonstration of quantumness is a one-time claim.
		A few instances are verified, after the fact and at great expense, and the output is a single statement: the device did something hard to simulate classically.

		For randomness, the same inefficiency is harder to accommodate, for three reasons.
		\begin{itemize}
			\item \emph{The product is the output, not the verdict.} Certified bits are meant to be consumed, for example as keys or seeds. Soundness certifies entropy only for executions that the verifier accepts, so the acceptance decision has to be computed for every execution whose output is used, before the output is relied upon. The verification cost is therefore paid per certified output, not once. Spot-checking reduces this cost, but the checked fraction must remain large enough to bound the cheating probability, and the entropy rate of a robust protocol is only guaranteed to be inverse-polynomial.
			\item \emph{The verifier must be stronger than the adversary.} An inefficient verifier performs computations that the soundness argument says efficient adversaries cannot perform; in our construction, as in~\cite{MY24,MA26shbc}, it inverts the puzzle. With concrete parameters, the security parameter must lie in a window: large enough that the adversary cannot solve puzzles, small enough that the verifier can. For a demonstration of quantumness the adversary is classical simulation, and such a window is natural. For randomness used in cryptography, the adversary is the party one is most worried about, it is quantum, and it may have more resources than the verifier. The existing experiment certifying randomness from sampling~\cite{LSN+25} operates in this regime: verification runs on several classical supercomputers, and security is analysed against a restricted class of near-term adversaries.
			\item \emph{Composition.} The certified min-entropy is information-theoretic, so it composes with seeded randomness extractors secure against quantum side information~\cite{TSSR11,DPVR12}. The acceptance decision, however, is not efficiently computable, and the state conditioned on acceptance need not be efficiently preparable. A downstream protocol whose security proof uses an efficient reduction cannot, in general, simulate this conditioning. Efficient verification removes this obstacle, but it requires additional structure, such as a trapdoor~\cite{KCVY22,BCM+21,MA26shbc}.
		\end{itemize}
		Inefficient-verifier randomness certification is therefore best suited to settings where outputs can be audited after use, such as public randomness beacons, and to the question of which assumptions certified randomness requires, which is the one this paper answers.
		Whether efficient verification can be achieved from one-way puzzles, or even from one-way functions, is open (question~1 below).

	\subsection{Open questions}\label{sec:open}
	We collect questions left open by this work.
	Several are randomness analogues of questions raised in~\cite{MSY25} for quantum advantage.

	\paragraph{1. Efficient verification.}
		The most natural next goal is a characterization of randomness certification with an \emph{efficient} final verifier.
		All known efficiently verifiable protocols in the standard model use additional structure, such as trapdoor claw-free functions~\cite{BCM+21,MA26shbc}, and efficient verification of qubits is known to require key-agreement-like structure in some regimes~\cite{BS26}.
		An \evpor{} is in particular an \ivpor{}, so a post-quantum one-way puzzle remains necessary, but it is presumably far from sufficient.
		Which primitive does efficient verification correspond to?
		One natural starting point is to revisit Theorem~\ref{thm:reverse}: when the final verifier is efficient, does the necessity argument produce a puzzle with additional structure, for example efficient verification~\cite{CGG24,CWX26}, or a trapdoor?
		Conversely, can an efficient verifier be obtained from a post-quantum one-way function alone?
		The same question for proofs of quantumness, that is, a characterization of efficiently verifiable quantum advantage, is also open, and an answer for one is likely to inform the other.

	\paragraph{2. Weak proofs of randomness.}
		The unrestricted positive-entropy definition allows thresholds too small for the approximation argument of Section~\ref{sec:reverse}.
		Does every weak \ivpor{}, without the conditions of Definition~\ref{def:robust}, imply a post-quantum one-way puzzle?

	\paragraph{3. Classical side information.}
		Definition~\ref{def:por} allows Eve to be entangled with the prover's initial state.
		One may relax this and require entropy only against an Eve who shares classical information with the prover.
		For existence the relaxation makes no difference.
		Our protocols certify entropy against an entangled Eve, and hence against a classical one.
		Conversely, the threshold prover of Construction~\ref{con:threshold} shares only classical thresholds with Eve, so Theorem~\ref{thm:reverse} also holds for the relaxed notion.
		Both notions therefore exist if and only if \pqowpuzzs{} exist.
		This route loses efficient verification, however.
		From an \evpor{} secure only against a classical Eve it yields a \pqowpuzz{}, and from that only an \ivpor{}.
		Does an \evpor{} against classical side information imply an \evpor{} against an entangled Eve?
		Entanglement lets Eve postpone her measurement until the verifier's challenges are known and choose it depending on them, which classical side information does not allow.

\section*{Acknowledgements}
\addcontentsline{toc}{section}{Acknowledgements}
	The authors would like to thank Thomas Vidick for presenting the question and for discussions in early stages of this work, and Thomas Antonio Hahn and Omri Shmueli for helpful discussions.

\section*{AI disclosure}
\addcontentsline{toc}{section}{AI disclosure}
	This work was carried out with assistance from AI language models, namely Anthropic's Claude and OpenAI's ChatGPT, to work out and verify proof details, identify errors in draft proofs, and draft, edit, and typeset the text.
	The authors take full responsibility for the content of this work, including any errors.

\appendix
\section{Proof of Lemma~\ref{lem:pseudoentropy}}\label{app:pseudoentropy}
	We prove the binary case of the sampling-hardness implication of Vadhan and Zheng~\cite[Lemma~3.7 and Theorem~3.21]{VZ12} for each of our quantum adversary classes.
	We use the oracle formulation of Section~\ref{sec:amplification}.
	The proof turns a test that distinguishes every high-entropy bit into a sampler for the honest bit.

	\paragraph{One score per puzzle.}
	Write $p(y)=\Pr[\porAmpSol=1\mid\porAmpPuzz=y]$ and $h=\vne(\porAmpSol\mid\porAmpPuzz)$.
	We use a real score $f(y)$ as the base-two log odds of a candidate bit $Q_f$, so that
	\begin{equation*}
		q_f(y)=\Pr[Q_f=1\mid\porAmpPuzz=y]=\frac{2^{f(y)}}{1+2^{f(y)}} \; .
	\end{equation*}
	Starting at $f=0$ gives a fair coin.
	Each round moves the score towards zero, which favors higher entropy, and adds a correction learned from the test.
	The test supplies a useful correction whenever the candidate already has high entropy.
	We measure progress by
	\begin{equation*}
		K(f)=\porKL\big((\porAmpPuzz,\porAmpSol)\,\big\|\,(\porAmpPuzz,Q_f)\big) \; ,
		\qquad H_f=\vne(Q_f\mid\porAmpPuzz) \; .
	\end{equation*}
	In expectations over $\porAmpPuzz$ we suppress the argument $y$.
	Writing $\phi(t)=\log_2(1+2^t)$, the negative log probability of a bit $x$ is $\phi(f)-xf$.
	Consequently
	\begin{align}
		K(f)&=\E[\phi(f)-pf]-h
		=H_f-h+\E[(q_f-p)f] \; . \label{eq:bin-kl}
	\end{align}
	Indeed $H_f=\E[\phi(f)-q_f f]$.
	Since $\phi'(f)=q_f$ and $\phi''(f)=(\ln 2)q_f(1-q_f)\leq1/4$, Taylor's theorem gives, for every change $v$ in the score,
	\begin{equation}
		K(f+v)\leq K(f)+\E[(q_f-p)v]+\tfrac18\|v\|_\infty^2 \; .
		\label{eq:bin-step}
	\end{equation}
	In particular the linear term for $v=-\alpha f$ is $\alpha(H_f-h-K(f))$.
	This explains why shrinking the score helps when the entropy is low and the divergence is still large.

	\paragraph{Negating pseudoentropy.}
	Suppose the conclusion fails. Fix an admissible oracle test $\porAmpDist$ and a positive integer $c$ witnessing failure, and put $\epsilon=\porSecurityParameter^{-c}$.
	There is an infinite set $N$ of lengths at which every bit $\porAmpWit$ with $\vne(\porAmpWit\mid\porAmpPuzz)\geq h+\delta-\epsilon$ satisfies
	\begin{equation}
		\left|\Pr[\porAmpDist^{\porAmpOracle}(\porAmpPuzz,\porAmpSol)=1]
		-\Pr[\porAmpDist^{\porAmpOracle}(\porAmpPuzz,\porAmpWit)=1]\right|>\epsilon \; ,
		\qquad \porAmpOracle=\porAmpOracle_{\porAmpPuzz,\porAmpSol,\porAmpWit} \; .
		\label{eq:bin-negation}
	\end{equation}
	Otherwise we could select a witness at each sufficiently large length and obtain the family required by the definition.
	On $N$, $\delta>\epsilon$ since $\porAmpWit=\porAmpSol$ has advantage zero.

	\paragraph{Sampling from an estimated score.}
	The score will be an expectation of outputs of quantum circuits.
	We first show how to sample a bit with almost the same entropy and log loss using fresh executions.
	\begin{lemma}[Binary score estimation]\label{lem:estimation}
		Suppose that on input $y$ we can draw independent rational values in $[-B,B]$ of mean $f(y)$, where $B\geq1$ is an integer.
		For rational $0<\eta\leq1/4$ we can sample a bit $\porAmpWit$ given $y$ such that, writing $u(y)=\Pr[\porAmpWit=1\mid\porAmpPuzz=y]$,
		\begin{align*}
			\|u-q_f\|_\infty&\leq\eta \; ,&
			|\vne(\porAmpWit\mid\porAmpPuzz)-H_f|&\leq4\sqrt{\eta} \; ,\\
			\porKL\big((\porAmpPuzz,\porAmpSol)\,\big\|\,(\porAmpPuzz,\porAmpWit)\big)&\leq K(f)+\eta \; .
		\end{align*}
		The cost is polynomial in $B$, $1/\eta$, the input bit lengths and the cost of one draw.
	\end{lemma}
	\begin{proof}
		Average $M=\lceil(4B/\eta)^2\rceil$ fresh draws to obtain $\widehat f$.
		For each fixed $y$, $\E|\widehat f-f|\leq B/\sqrt M\leq\eta/4$ by the variance bound.
		Compute a dyadic approximation to $q_{\widehat f}$ with absolute error at most $\eta\,2^{-B-6}$ and sample using fair coins.
		This takes $O(B+\log(1/\eta))$ bits of precision since $|\widehat f|\leq B$.
		Both bit probabilities before rounding are at least $2^{-B-1}$, so the rounding changes each log probability by at most $\eta/4$.

		The probability of a one and the two log probabilities are all $1$-Lipschitz functions of the score, by differentiation.
		Averaging the probability errors gives $|u(y)-q_f(y)|\leq\eta$.
		For either value of the bit, convexity of $-\log_2$ bounds its log loss under the averaged law by the average log loss, which exceeds the ideal log loss by at most $\eta/2$.
		Averaging over the honest pair and subtracting $h$ proves the KL bound.
		Finally, given each $y$, couple the two bits with disagreement probability $|u(y)-q_f(y)|$.
		Either bit is determined by the other and the disagreement indicator, so their conditional entropies differ by at most the binary entropy $h_{\mathrm b}(\eta)\leq\eta\log_2(e/\eta)\leq4\sqrt{\eta}$.
	\end{proof}

	\paragraph{The update.}
	Choose the rational parameters
	\begin{equation*}
		\eta=\epsilon^3/256 \; ,\qquad
		\alpha=\eta\epsilon^2/4 \; ,\qquad
		B=\eta/\alpha=4/\epsilon^2 \; ,\qquad
		T=\lceil 8/(\alpha\epsilon)\rceil \; .
	\end{equation*}
	Start with $f_0=0$. At round $t=0,\ldots,T-1$, fix the history so far and write $f=f_t$.
	Use Lemma~\ref{lem:estimation} to generate the candidate $\porAmpWit$ with tolerance $\eta$.
	To supply a fresh oracle triple, draw $(\porAmpSol,\porAmpPuzz)$ honestly and sample $\porAmpWit$ on that puzzle using fresh randomness, independently of $\porAmpSol$ given $\porAmpPuzz$.
	Let $A$ be the signed difference inside the absolute value in~\eqref{eq:bin-negation} for this candidate.

	\begin{enumerate}[label=(\alph*)]
		\item Draw an honest challenge pair and a candidate challenge pair independently.
		Run $\porAmpDist$ on each with fresh oracle answers and independent initial states.
		Let $Z$ be the first output bit minus the second. Then $\E[Z]=A$ and $|Z|\leq1$.
		\item Independently draw a list $\Pi$ of fresh oracle triples long enough for the worst-case number of queries of $\porAmpDist$.
		Write $D_\Pi(y,a)$ for the probability that $\porAmpDist$ accepts $(y,a)$ when given these answers in order, ignoring any unused suffix.
		This probability averages over a fresh run of the quantum test for the fixed classical list.
		Define
		\begin{equation*}
			g_\Pi(y)=D_\Pi(y,1)-D_\Pi(y,0) \; ,\qquad
			f_{t+1}(y)=(1-\alpha)f_t(y)+\eta Zg_\Pi(y) \; .
		\end{equation*}
		Store $Z$ and $\Pi$. They specify the update for every $y$.
	\end{enumerate}
	The sign of the advantage can vary with the candidate. Multiplying by $Z$ will give a gain proportional to $A^2$.

	\paragraph{Implementing the score.}
	For fixed stored data $(Z_i,\Pi_i)_{i<t}$ the score is
	\begin{equation*}
		f_t(y)=\eta\sum_{i=0}^{t-1}(1-\alpha)^{t-1-i} Z_i g_{\Pi_i}(y) \; .
	\end{equation*}
	For one draw of mean $f_t(y)$, replace each $g_{\Pi_i}(y)$ in this sum by the difference of the output bits of two fresh runs of $\porAmpDist$ on $(y,1)$ and $(y,0)$ with the stored answers $\Pi_i$.
	The absolute value of the result is bounded by $\eta\sum_{j\geq0}(1-\alpha)^j=B$.
	The coefficients are rationals of polynomial bit length.
	Each draw uses at most $2t$ executions of the test, since reading the stored lists requires no recursive sampling.
	This supplies exactly the access assumed in Lemma~\ref{lem:estimation} and proves $\|f_t\|_\infty\leq B$ at every round.

	\paragraph{Expected decrease in divergence.}
	Fix a length in $N$ and condition on the full stored history $(Z_i,\Pi_i)_{i<t}$. Write $f=f_t$ and $\bar g=\E_\Pi g_\Pi$.
	Averaging over $\Pi$ implements the sampling oracle, so conditioning on the puzzle and using the two possible bit values gives
	\begin{equation*}
		A=\E[(p-u)\bar g] \; ,\qquad
		\big|\E[(p-q_f)\bar g]-A\big|\leq\eta \; .
	\end{equation*}
	The inequality uses $\|\bar g\|_\infty\leq1$ and Lemma~\ref{lem:estimation}.
	The change $v=-\alpha f+\eta Zg_\Pi$ has $\|v\|_\infty\leq\alpha B+\eta=2\eta$.
	Using~\eqref{eq:bin-step}, the independence of $Z$ and $\Pi$ given the history, and~\eqref{eq:bin-kl}, we get
	\begin{align*}
		\E_{Z,\Pi}K(f_{t+1})
		&\leq K(f)+\alpha(H_f-h-K(f))-\eta A\,\E[(p-q_f)\bar g]+\eta^2/2\\
		&\leq (1-\alpha)K(f)+\alpha(H_f-h)-\eta A^2+3\eta^2/2 \; .
	\end{align*}
	There are two cases.
	\begin{itemize}
		\item If $H_f<h+\delta-\epsilon/2$, then $\alpha(H_f-h)-\eta A^2\leq\alpha(\delta-\epsilon/2)$.
		\item Otherwise, $4\sqrt{\eta}=\epsilon^{3/2}/4\leq\epsilon/4$, so $\vne(\porAmpWit\mid\porAmpPuzz)\geq H_f-4\sqrt{\eta}\geq h+\delta-\epsilon$.
		Thus $|A|>\epsilon$ by~\eqref{eq:bin-negation}. Since $H_f\leq1$ and $\eta\epsilon^2=4\alpha$,
		$\alpha(H_f-h)-\eta A^2\leq-3\alpha\leq\alpha(\delta-\epsilon/2)$.
	\end{itemize}
	As $3\eta^2/2\leq\alpha\epsilon/8$, both cases give
	\begin{equation*}
		\E[K(f_{t+1})\mid\text{history}]\leq(1-\alpha)K(f_t)+\alpha(\delta-3\epsilon/8) \; .
	\end{equation*}

	\paragraph{The final sampler.}
	The sampler performs the $T$ updates independently of its input puzzle, then uses Lemma~\ref{lem:estimation} for $f_T$ on that input.
	It never needs to know $h$, the advantage or which case holds.
	Since $K(f_0)=1-h\leq1$ and $\delta>\epsilon$ on $N$, iterating the last inequality yields
	\begin{equation*}
		\E K(f_T)\leq\delta-3\epsilon/8+(1-\alpha)^T
		\leq\delta-3\epsilon/8+\frac1{\alpha T}\leq\delta-\epsilon/4 \; .
	\end{equation*}
	The stored history is independent of the input, so by convexity of KL in its second argument the resulting sampler $\porReverseSampler$ satisfies
	\begin{equation*}
		\porKL\big((\porAmpPuzz,\porAmpSol)\,\big\|\,(\porAmpPuzz,\porReverseSampler(\porAmpPuzz))\big)
		\leq\E K(f_T)+\eta<\delta \; .
	\end{equation*}
	All counts are polynomial in $\porSecurityParameter$. The same algorithm runs at every length, and every execution of the test uses a fresh initial state.
	In the quantum-advice model we supply a polynomial tensor power of the test's advice, independent of the challenge.
	This gives an admissible sampler violating KL-hardness on the infinite set $N$, proving Lemma~\ref{lem:pseudoentropy}.
	\hfill$\square$

\input{quantum-vz}

\bibliographystyle{alphaurl}
\bibliography{bib}
\end{document}

%% file: macros.tex
\input{glossary.tex} 

\providecommand{\ind}{\mathbbm{1}}
\providecommand{\Ber}{\mathrm{Ber}} 

\providecommand{\poly}{\mathtt{poly}}
\providecommand{\negl}{\mathrm{negl}}
\providecommand{\norm}[1]{\left\lVert #1\right\rVert}
\providecommand{\concat}{\mathbin{\Vert}}

\renewcommand{\Pr}{\mathrm{Pr}}

\providecommand{\A}{\mathcal{A}}

\providecommand{\N}{\mathbb{N}}
\providecommand{\E}{\mathbb{E}}

\providecommand{\field}{\mathbb{F}}

\providecommand{\security}{\lambda}

\providecommand{\ket}[1]{\left|#1\right\rangle}
\providecommand{\bra}[1]{\left\langle#1\right|}

\providecommand{\tr}{\operatorname{tr}}

\providecommand{\vne}{H}
\providecommand{\pg}{p_{\mathrm{guess}}}

\providecommand{\eveReg}{E}

\providecommand{\completeness}{c}
\providecommand{\soundness}{s}
\providecommand{\trans}{T}
\providecommand{\rand}{R}

\providecommand{\win}{\mathsf{win}}

\providecommand{\samp}{\mathsf{Samp}}
\providecommand{\ver}{\mathsf{Ver}}

\providecommand{\Samp}{\samp}
\providecommand{\Ver}{\ver}

\providecommand{\DistOWPuzz}{\dowpuzzshort}

\providecommand{\IVPoR}{\ivporshort}
\providecommand{\CE}{\ceshort}

\providecommand{\sender}{\mathcal{S}}
\providecommand{\receiver}{\mathcal{R}}

\providecommand{\bit}{b}

\providecommand{\porSecurityParameter}{\security}
\providecommand{\porCompletenessThreshold}{\completeness}
\providecommand{\porSoundnessThreshold}{\soundness}
\providecommand{\porEntropyThreshold}{h}

\providecommand{\porPuzzleAdversary}{\A}
\providecommand{\porProver}{\mathcal{P}}
\providecommand{\porOnlineVerifier}{\mathcal{V}_1}
\providecommand{\porOfflineVerifier}{\mathcal{V}_2}

\providecommand{\porSideInformation}{\eveReg}
\providecommand{\porTranscript}{\trans}
\providecommand{\porVerifierRandomTape}{\rand}
\providecommand{\porOutputBit}{B}
\providecommand{\porQuantumState}{\rho}

\providecommand{\porMinEntropy}{H_{\min}}
\providecommand{\porAcceptanceEvent}{\Omega}

\providecommand{\porSolution}{x}
\providecommand{\porPuzzle}{y}

\providecommand{\porPuzzleLength}{n}

\providecommand{\porSampleOutcome}{w}
\providecommand{\porOutcomeLength}{N}
\providecommand{\porSamplerState}{\Psi}
\providecommand{\porSamplerUnitary}{U_{\Samp}}
\providecommand{\porAmplitude}{\alpha}

\providecommand{\porOutcomeProbability}{q}
\providecommand{\porPuzzleProbability}{p}

\providecommand{\porPuzzleBucketIndex}{j}
\providecommand{\porOutcomeBucketIndex}{k}
\providecommand{\porPuzzleBucketCount}{J}
\providecommand{\porOutcomeBucketCount}{L}
\providecommand{\porBucketPairCount}{D}

\providecommand{\porPuzzleBucket}{S}
\providecommand{\porOutcomeBucket}{W}
\providecommand{\porGoodBucket}{G}

\providecommand{\porBucketMass}{\delta}
\providecommand{\porGoodOutcomeCount}{K}

\providecommand{\porHardRelation}{\mathcal{W}}
\providecommand{\porUniformInversionProbability}{\varepsilon_U}
\providecommand{\porInversionProbability}{\varepsilon}
\providecommand{\porUniformDistribution}{U}

\providecommand{\porPuzzleHash}{\varphi} 
\providecommand{\porHashedPuzzle}{z}

\providecommand{\porHashRow}{\mathbf{h}}  
\providecommand{\porRowIndex}{i}
\providecommand{\porHashRowTail}{u}
\providecommand{\porIHMatrix}{\mathbf{H}}
\providecommand{\porIHKernelVector}{\mathbf{d}}  
\providecommand{\porIHResponses}{t}
\providecommand{\porBranchIndex}{b}
\providecommand{\porIHRowSet}{\mathcal{H}}
\providecommand{\porIHExtractor}{\mathsf{Ext}_{\mathrm{IH}}}
\providecommand{\porIHConstant}{c_{\mathrm{IH}}}
\providecommand{\porIHWitness}{w}

\providecommand{\porIsolationHash}{g}
\providecommand{\porIsolationHashLength}{m}
\providecommand{\porIsolationRangeSize}{M}
\providecommand{\porIsolationHashValue}{v}

\providecommand{\porIsolationPrefix}{\sigma}
\providecommand{\porIsolationCell}{F}
\providecommand{\porCellMass}{Q}

\providecommand{\porIsolationTolerance}{\eta}
\providecommand{\porIsolationConstant}{C}
\providecommand{\porPairCollisionEvent}{\mathcal{E}}
\providecommand{\porUnwantedMass}{Z}
\providecommand{\porOtherOutcome}{u}
\providecommand{\porHonestContinuationLowerBound}{\gamma_0}

\providecommand{\porInnerProductChallenge}{r}
\providecommand{\porHadamard}{H}
\providecommand{\porHadamardOutcome}{d}

\providecommand{\porVirtualInput}{X}
\providecommand{\porVirtualOutput}{A}
\providecommand{\porRelativeSign}{s_\sigma}
\providecommand{\porIdealState}{\Phi}

\providecommand{\porHiddenString}{u}
\providecommand{\porSecretLength}{\ell}
\providecommand{\porExtractionChallenge}{r}

\providecommand{\porInnerProductPredictor}{\mathcal{Q}}
\providecommand{\porPredictionBias}{\beta}
\providecommand{\porVirtualInputPredictor}{\mathcal{Q}}
\providecommand{\porWeightedPredictionAdvantage}{\mathrm{adv}}
\providecommand{\porHidingAdvantageBound}{\epsilon_0}

\providecommand{\porPurification}{\psi}
\providecommand{\porPredictionUnitary}{U}
\providecommand{\porPredictionPhaseOperator}{M}
\providecommand{\porOutputPauliZ}{Z_{\mathrm{out}}}
\providecommand{\porExtractionAmplitude}{\xi}

\providecommand{\porConcatenatedWitness}{u}
\providecommand{\porConcatenatedChallenge}{r}
\providecommand{\porPrefixProbability}{\mu}

\providecommand{\porCHSHChallenge}{Y}
\providecommand{\porChallengeValue}{\iota} 

\providecommand{\porCHSHObservable}{M}
\providecommand{\porPauliZ}{\sigma_Z}
\providecommand{\porPauliX}{\sigma_X}
\providecommand{\porResponseObservableZero}{B_0}
\providecommand{\porResponseObservableOne}{B_1}

\providecommand{\porVisibility}{V}
\providecommand{\porContinuationProbability}{\gamma}
\providecommand{\porWinningContinuationProbability}{W}
\providecommand{\porWeightedViolation}{\Delta}
\providecommand{\porHonestViolation}{\Delta_{\mathrm{hon}}} 
\providecommand{\porConditionalWinProbability}{p}
\providecommand{\porPhaseAPrefix}{\tau} 

\providecommand{\porGuessingError}{e}
\providecommand{\porGuessingErrorZero}{e_0}
\providecommand{\porEveGuessObservable}{G_0}

\providecommand{\porAcceptanceFlag}{\chi} 
\providecommand{\porTestAcceptanceProbability}{p_{\mathrm{test}}}
\providecommand{\porAcceptanceProbability}{p_{\mathrm{acc}}}
\providecommand{\porViolationLowerBound}{\delta_0}
\providecommand{\porLocalScalar}{x}

\providecommand{\porOneWayFunction}{f}
\providecommand{\porOWFInput}{x}
\providecommand{\porOWFImage}{y}

\providecommand{\IVPoQ}{\ivpoqshort}

\providecommand{\CSOWPuzz}{\csowpuzzshort}

\providecommand{\porPrefixTranscript}{T_{\mathrm{pre}}}
\providecommand{\porClassicalProver}{\mathcal{P}^{\mathrm{cl}}}
\providecommand{\porMaliciousProver}{\mathcal{P}^*}
\providecommand{\porHonestAcceptance}{p_{\mathrm{hon}}}
\providecommand{\porCompletenessSlack}{\kappa}

\providecommand{\porJointExecution}{\langle \porProver,\porOnlineVerifier\rangle}
\providecommand{\porUnboundedProver}{\mathcal{P}^{\mathrm{det}}}
\providecommand{\porDeterministicProver}{\mathcal{P}_{\porStrategyIndex}}
\providecommand{\porStrategyIndex}{\omega}
\providecommand{\porStrategyDistribution}{\pi}
\providecommand{\porRoundIndex}{i}
\providecommand{\porProverMessage}{m}
\providecommand{\porProverMessageRV}{M_{\porRoundIndex}}
\providecommand{\porTranscriptPrefix}{t_{<\porRoundIndex}}
\providecommand{\porTranscriptPrefixRV}{T_{<\porRoundIndex}}
\providecommand{\porTranscriptMap}{\Gamma} 

\providecommand{\porDistance}{\Delta_{\mathrm{TV}}}
\providecommand{\porReverseBitCount}{L_{P}}
\providecommand{\porReverseBitCountLog}{n_{P}} 
\providecommand{\porReverseBitIndex}{i}
\providecommand{\porReverseBitIndexRV}{I}
\providecommand{\porReversePrefix}{t} 
\providecommand{\porReversePrefixRV}{T_{<\porReverseBitIndex}}
\providecommand{\porReverseRandomPrefix}{T_{<\porReverseBitIndexRV}}
\providecommand{\porReverseRandomBit}{C_I}
\providecommand{\porReverseBit}{C_i}
\providecommand{\porReverseBitProbability}{\pi_i}
\providecommand{\porReverseSampler}{\mathcal{S}}
\providecommand{\porReverseSamplerProbability}{\widetilde{\pi}_i}
\providecommand{\porEstimatedProbability}{\widehat{\pi}_i}
\providecommand{\porReverseDistancePoly}{p} 
\providecommand{\porReverseDistanceBound}{\xi}
\providecommand{\porReverseGridSize}{M_{\mathrm{grid}}}
\providecommand{\porReverseThreshold}{\theta_i}
\providecommand{\porReverseThresholdVector}{\boldsymbol{\theta}}
\providecommand{\porReverseIdealTranscript}{T^{\mathrm{id}}}
\providecommand{\porReverseActualTranscript}{T^{*}}
\providecommand{\porReverseIdealProver}{\mathcal{P}^{\mathrm{id}}}

\providecommand{\porReverseTrials}{K_{\mathrm{est}}}
\providecommand{\porReverseNextBitSampler}{\Samp_{\mathrm{nb}}}
\providecommand{\porReverseGrid}{\mathsf{Grid}}
\providecommand{\porReverseContinuousThreshold}{\vartheta_i}
\providecommand{\porReverseGoodSet}{\N_{\porReverseSampler}}
\providecommand{\porReversePrefixWeight}{q}
\providecommand{\porReversePrefixProver}{\porReversePrefix^{\mathrm{P}}}
\providecommand{\porReversePrefixVerifier}{\porReversePrefix^{\mathrm{V}}}
\providecommand{\porHonestTranscript}{T_{\mathrm{hon}}}
\providecommand{\porVerifierRandomTapeValue}{r}

\providecommand{\porSecurityCutoff}{\lambda_0}
\providecommand{\porInitialState}{\rho^{\mathrm{in}}}
\providecommand{\porImplementationError}{\nu}
\providecommand{\porIdealContinuationProbability}{\gamma_{\mathrm{id}}}
\providecommand{\porActualContinuationProbability}{\gamma_{\mathrm{act}}}
\providecommand{\porIdealWinningContinuationProbability}{W_{\mathrm{id}}}
\providecommand{\porActualWinningContinuationProbability}{W_{\mathrm{act}}}
\providecommand{\porResponseUnitary}{U}
\providecommand{\porResponseObservable}{B}

\providecommand{\porAmpAlphabet}{\Sigma}
\providecommand{\porAmpPuzz}{\mathsf{Y}}
\providecommand{\porAmpSol}{\mathsf{X}}
\providecommand{\porAmpWit}{\mathsf{C}}
\providecommand{\porAmpDist}{\mathcal{D}}
\providecommand{\porAmpGap}{\delta_{\mathrm{KL}}}
\providecommand{\porAmpGrid}{\Lambda}

\providecommand{\porAmpPair}{\mathsf{D}}

\providecommand{\porAmpGood}{\mathcal{G}}
\providecommand{\porAmpOracle}{\mathcal{O}}
\providecommand{\porAmpAdv}{\mathrm{Adv}}
\providecommand{\porAmpBall}{\mathcal{B}}
\providecommand{\porAmpBound}{\kappa_{\mathrm{D}}}
\providecommand{\porAmpHyb}{\mathsf{Hyb}}
\providecommand{\porKL}{\mathrm{KL}}

%% file: quantum-vz.tex
\clearpage
\section{Quantum pseudoentropy for polynomial-size alphabets}\label{qvz:section}
	We extend the sampling-hardness implication of Vadhan and Zheng~\cite[Lemma~3.7 and Theorem~3.21]{VZ12} to quantum algorithms acting on classical data.
	The reduction accesses a quantum test through independent executions on classical inputs.
	It works for uniform algorithms, for circuits, and for circuits supplied with quantum advice.
	Computational entropy in the quantum setting was first studied by Chen, Chung, Lai, Vadhan and Wu~\cite{CCLVW17}, who extend the leakage chain rule for pseudoentropy to quantum leakage and develop a quantum analogue of the nonuniform min-max theorem.
	Here the data are classical and only the distinguishers are quantum, and we need the uniform characterization of~\cite{VZ12}.

	\subsection{Setting and theorem}
	Let $(\porAmpSol,\porAmpPuzz)$ be a family of pairs of classical strings sampled by a uniform quantum polynomial-time algorithm on input $1^{\porSecurityParameter}$.
	We refer to $\porAmpPuzz$ as the puzzle and to $\porAmpSol$ as the symbol to be sampled given the puzzle.
	Assume that $\porAmpSol$ takes values in $\porAmpAlphabet=\{0,\ldots,q-1\}$, where $q=q(\porSecurityParameter)\geq2$ is polynomially bounded and computable in polynomial time.
	Use a reversible fixed-width encoding of $\porAmpPuzz$ of polynomial length $\ell_{\porAmpPuzz}$, and set $\ell_{\porAmpAlphabet}=\lceil\log_2|\porAmpAlphabet|\rceil$.
	We suppress $1^{\porSecurityParameter}$ in algorithm inputs.
	All entropies are Shannon entropies and all KL divergences are in bits.
	All logarithms are to base two unless written $\ln$, and $h_{\mathrm b}$ denotes binary entropy.

	Fix one of the following classes of \emph{admissible} algorithms throughout the statement and proof.
	\begin{enumerate}[label=(\roman*)]
		\item Uniform quantum polynomial-time algorithms.
		\item Nonuniform polynomial-size quantum circuits with classical advice.
		\item Nonuniform polynomial-size quantum circuits with polynomial-size quantum advice independent of the input sample.
	\end{enumerate}
	Each invocation starts from a fresh initial state.
	In the third class a reduction making polynomially many invocations may take the corresponding tensor product of advice states as its own advice.
	The sampling oracle $\porAmpOracle_Z$ returns an independent classical sample of $Z$ on each query.
	We can implement $\porAmpOracle_{\porAmpPuzz,\porAmpSol}$ by running the given joint sampler.
	A \emph{witness} $\porAmpWit$ is any $\porAmpAlphabet$-valued random variable jointly distributed with $(\porAmpPuzz,\porAmpSol)$, specified by arbitrary conditional laws $\porAmpWit(\cdot\mid y,x)$.
	The conditional laws defining a witness may be arbitrary, even when sampling them is computationally intractable.

	We use the oracle formulation of conditional pseudoentropy from~\cite[Definition~2.12]{VZ12} for all three classes.
	The witness may depend on the test and the requested accuracy.
	\begin{definition}[KL-hardness for sampling~\cite{VZ12}]
		$\porAmpSol$ is \emph{$\porAmpGap$ KL-hard for sampling given $\porAmpPuzz$} if, for every admissible $\porAmpAlphabet$-valued algorithm $\porReverseSampler$ and all sufficiently large $\porSecurityParameter$,
		\begin{equation*}
			\porKL\big(\porAmpPuzz,\porAmpSol\,\big\|\,\porAmpPuzz,\porReverseSampler(\porAmpPuzz)\big)\geq\porAmpGap(\porSecurityParameter) \; .
		\end{equation*}
	\end{definition}
	\begin{definition}[Conditional pseudoentropy~\cite{VZ12}]
		$\porAmpSol$ has \emph{pseudoentropy at least $k$ given $\porAmpPuzz$} if the following holds for every admissible binary oracle test $\porAmpDist$ and every constant $c$.
		There is a family of witnesses $\porAmpWit$ such that for all sufficiently large $\porSecurityParameter$, $\vne(\porAmpWit\mid\porAmpPuzz)\geq k-\porSecurityParameter^{-c}$ and
		\begin{equation*}
			\big|\Pr[\porAmpDist^{\porAmpOracle}(\porAmpPuzz,\porAmpSol)=1]-\Pr[\porAmpDist^{\porAmpOracle}(\porAmpPuzz,\porAmpWit)=1]\big|\leq\porSecurityParameter^{-c} \; ,
			\qquad\porAmpOracle=\porAmpOracle_{\porAmpPuzz,\porAmpSol,\porAmpWit} \; .
		\end{equation*}
	\end{definition}

	\begin{citedtheorem}[Quantum pseudoentropy from KL-hardness]\label{qvz:theorem}
		Suppose $\porAmpSol$ is $\porAmpGap$ KL-hard for sampling given $\porAmpPuzz$, with $\porAmpGap\geq1/\poly(\porSecurityParameter)$ computable in polynomial time.
		Then $\porAmpSol$ has conditional pseudoentropy at least $\vne(\porAmpSol\mid\porAmpPuzz)+\porAmpGap$ given $\porAmpPuzz$ in the same class.
	\end{citedtheorem}

	\paragraph{Proof strategy.}
	Suppose a test distinguishes the honest pair from every candidate of sufficiently high conditional entropy, with its sampling oracle adjusted to each candidate.
	We use multiplicative weights to combine the test's responses to different candidates into a single score function.
	Exponentiating a suitable multiple of that score yields a conditional distribution close to the honest pair in KL divergence.
	The reduction estimates the scores by fresh runs of the quantum test, stores classical oracle answers, and searches over the unknown entropy level and scale.
	The argument follows~\cite[Theorem~3.21]{VZ12}. Bracketed theorem and lemma numbers below refer to that paper.

	\subsection{Scores and conditional distributions}
	For a function $f$ and two random pairs $Z_0,Z_1$, write $\porAmpAdv_f(Z_0,Z_1)=\E[f(Z_0)]-\E[f(Z_1)]$.
	A \emph{generalized distinguisher} is an admissible algorithm that, on input $(y,a)$, outputs a rational number in $[0,\porAmpBound]$ whose numerator and denominator are encoded in binary using polynomially many bits.
	Its expected output on $(y,a)$ defines a score $\porAmpDist(y,a)$, and we use the same letter for the algorithm and the score.
	For any fixed nonnegative score function $\porAmpDist$, write $2^{\porAmpDist}$ for the random symbol with conditional law
	\begin{equation*}
		\Pr[2^{\porAmpDist}=a\mid\porAmpPuzz=y]
		=\frac{2^{\porAmpDist(y,a)}}{\sum_{b\in\porAmpAlphabet}2^{\porAmpDist(y,b)}} \; .
	\end{equation*}
	Unless a different coupling is given, we draw such a symbol independently of $\porAmpSol$ given $\porAmpPuzz$.
	Write $\porKL_{\porAmpPuzz}(A\|B)=\porKL(\porAmpPuzz,A\|\porAmpPuzz,B)$ and $\E_A W=\E[W(\porAmpPuzz,A)]$ for conditional laws with the same puzzle marginal.
	Let $\porAmpBall_r=\{(\porAmpPuzz,\porAmpWit):\vne(\porAmpWit\mid\porAmpPuzz)\geq r\}$, a convex set.

	\paragraph{Information-theoretic facts.}
		The following statements concern fixed functions $\porAmpDist\geq0$ and exact distributions.
		\begin{enumerate}[label=(G\arabic*)]
			\item $\porKL(\porAmpPuzz,\porAmpSol\|\porAmpPuzz,2^{\porAmpDist})=\vne(2^{\porAmpDist}\mid\porAmpPuzz)-\vne(\porAmpSol\mid\porAmpPuzz)-\porAmpAdv_{\porAmpDist}((\porAmpPuzz,\porAmpSol),(\porAmpPuzz,2^{\porAmpDist}))$ [Lemma~3.13].
			To see this, expand $\log\Pr[2^{\porAmpDist}=a\mid\porAmpPuzz=y]$.
			The log normalizer depends only on $y$, so it cancels when we subtract its expectations under the two joint laws.

			\item Let $\epsilon,\delta'>0$. Suppose $\vne(\porAmpSol\mid\porAmpPuzz)\leq\log|\porAmpAlphabet|-\delta'$, and $\porAmpAdv_{\porAmpDist}((\porAmpPuzz,\porAmpSol),(\porAmpPuzz,\porAmpWit))>\epsilon$ for every $\porAmpWit$ with $\vne(\porAmpWit\mid\porAmpPuzz)\geq\vne(\porAmpSol\mid\porAmpPuzz)+\delta'$. Then $\porKL(\porAmpPuzz,\porAmpSol\|\porAmpPuzz,2^{k\porAmpDist})\leq\delta'$ for some $k\in[0,\log|\porAmpAlphabet|/\epsilon]$ [Lemma~3.14].
			Indeed, at $k_0=\log|\porAmpAlphabet|/\epsilon$ the entropy of $2^{k_0\porAmpDist}$ given $\porAmpPuzz$ must be below the stated threshold.
			Otherwise (G1) gives KL divergence strictly below $\log|\porAmpAlphabet|-k_0\epsilon=0$.
			Since at $k=0$ the entropy is $\log|\porAmpAlphabet|$, continuity gives a scale $k\in[0,k_0]$ at which the entropy equals the threshold.
			At that scale (G1) gives the desired KL bound.
			\item We call $(\porAmpPuzz,Q)$ a $\sigma_0$-approximate KL projection of $(\porAmpPuzz,P)$ onto $\porAmpBall_r$ if $(\porAmpPuzz,Q)\in\porAmpBall_r$ and
			\begin{equation*}
				\porKL_{\porAmpPuzz}(\porAmpWit\|Q)\leq\porKL_{\porAmpPuzz}(\porAmpWit\|P)+\sigma_0
				\qquad\text{for every }(\porAmpPuzz,\porAmpWit)\in\porAmpBall_r \; .
			\end{equation*}
			For the exact projection see [Theorem~3.16, Lemmas~3.18, 3.19, A.1, A.2].
			\item Let $\sigma=\|\porAmpDist_1-\porAmpDist_2\|_\infty=\max_{y,a}|\porAmpDist_1(y,a)-\porAmpDist_2(y,a)|$.
			If $\sigma\leq1$, then
			\begin{equation*}
				|\vne(2^{\porAmpDist_1}\mid\porAmpPuzz)-\vne(2^{\porAmpDist_2}\mid\porAmpPuzz)|
				\leq(\vne(2^{\porAmpDist_2}\mid\porAmpPuzz)+1)\,O(\sigma) \; .
			\end{equation*}
			For every $\sigma$ we have
			\begin{equation*}
				|\porKL(\porAmpPuzz,\porAmpSol\|\porAmpPuzz,2^{\porAmpDist_1})-\porKL(\porAmpPuzz,\porAmpSol\|\porAmpPuzz,2^{\porAmpDist_2})|\leq 2\sigma \; .
			\end{equation*}
			Section~\ref{qvz:perturbation} explains the restriction on $\sigma$ in the entropy bound of [Lemma~A.4].
			\item We prove the multiplicative-weights bound we need from the uniform min-max argument of~\cite[Theorem~3.2]{VZ13} (see also [Theorem~3.17]).
			Fix $0\leq r\leq\log|\porAmpAlphabet|$ and $\theta>0$. Start with $P_1$ uniform on $\porAmpAlphabet$ given each puzzle.
			At round $j$, for any $[0,1]$-valued function $W^{(j)}$, set
			\begin{equation*}
				P'_j(a\mid y)=\frac{P_j(a\mid y)\,2^{\theta W^{(j)}(y,a)}}{Z_j(y)} \; ,
				\qquad Z_j(y)=\sum_b P_j(b\mid y)\,2^{\theta W^{(j)}(y,b)} \; ,
			\end{equation*}
			and take $(\porAmpPuzz,P_{j+1})$ to be a $\theta^2$-approximate KL projection of $(\porAmpPuzz,P'_j)$ onto $\porAmpBall_r$.
			For $S\geq\ell_{\porAmpAlphabet}/\theta^2$ and $W^*=S^{-1}\sum_{j=1}^S W^{(j)}$, every $(\porAmpPuzz,\porAmpWit)\in\porAmpBall_r$ satisfies
			\begin{equation*}
				\porAmpAdv_{W^*}((\porAmpPuzz,\porAmpSol),(\porAmpPuzz,\porAmpWit))
				\geq\frac1S\sum_{j=1}^S\porAmpAdv_{W^{(j)}}((\porAmpPuzz,\porAmpSol),(\porAmpPuzz,P_j))-3\theta \; .
			\end{equation*}

			Indeed, (G3) with the uniform comparator ensures inductively that each $P_j$ has full support for every puzzle of positive probability.
			For any $(\porAmpPuzz,\porAmpWit)\in\porAmpBall_r$, (G3) and the update give
			\begin{align*}
				\porKL_{\porAmpPuzz}(\porAmpWit\|P_{j+1})-\porKL_{\porAmpPuzz}(\porAmpWit\|P_j)
				&\leq \E[\log Z_j(\porAmpPuzz)]-\theta\E_{\porAmpWit}W^{(j)}+\theta^2\\
				&\leq \theta\big(\E_{P_j}W^{(j)}-\E_{\porAmpWit}W^{(j)}\big)
				+\left(1+\frac{\ln 2}{8}\right)\theta^2 \; .
			\end{align*}
			The second inequality is Hoeffding's lemma applied conditionally on each puzzle to $(\ln 2)\theta W^{(j)}$.
			Summing over $j$, using $\porKL_{\porAmpPuzz}(\porAmpWit\|P_1)\leq\log|\porAmpAlphabet|$ and the nonnegativity of the final divergence, gives
			\begin{equation*}
				\E_{\porAmpWit}W^*-\frac1S\sum_{j=1}^S\E_{P_j}W^{(j)}
				\leq\frac{\log|\porAmpAlphabet|}{S\theta}+\left(1+\frac{\ln 2}{8}\right)\theta
				\leq 3\theta \; .
			\end{equation*}
			Subtracting both expectations from $\E_{\porAmpSol}W^*$ gives the claimed advantage bound, even when the $W^{(j)}$ are chosen adaptively.
		\end{enumerate}

	\subsection{Estimating scores and computing the projection}
	\begin{lemma}[Estimation for quantum distinguishers]\label{qvz:estimation}
		Let $\tilde\porAmpDist$ be a generalized distinguisher with values in $[0,\porAmpBound]$, where we take an integer upper bound $\porAmpBound\geq1$.
		Fix rational parameters $0<\sigma\leq1/2$ and $0<\gamma<1$. Put
		\begin{equation*}
			\eta=\frac{\sigma^2}{|\porAmpAlphabet|(\porAmpBound+\ell_{\porAmpAlphabet}+2)} \; ,
			\qquad
			m_{\mathrm{est}}=\left\lceil\frac{\porAmpBound^2}{2\sigma^2}
			\left\lceil\log_2\frac{4|\porAmpAlphabet|}{\eta}\right\rceil\right\rceil \; .
		\end{equation*}
		Let $\tilde\porAmpWit$ be the following random variable, jointly distributed with $\porAmpPuzz$.
		On input $y$, for each $b\in\porAmpAlphabet$, average $m_{\mathrm{est}}$ fresh runs of $\tilde\porAmpDist$ on $(y,b)$ and compute $2$ to the power of this average to within $\pm\sigma$, as a rational number $P(y,b)$.
		Normalize these numbers to a distribution $\pi(\cdot\mid y)$, round each $\pi(b\mid y)$ down to a multiple of $2^{-u}$, where $u=\porAmpBound+2\ell_{\porAmpAlphabet}+\lceil\log_2(1/\sigma)\rceil+3$, and add the remaining mass to a symbol maximizing $\pi(\cdot\mid y)$.
		Output $a$ sampled from this dyadic distribution with $u$ fair coins.
		Let $\porAmpDist$ be any function with $\|\porAmpDist-\tilde\porAmpDist\|_\infty\leq\sigma$, let $\porAmpDist'$ be any function into $[0,\kappa']$, and let $\porAmpSol$ be any $\porAmpAlphabet$-valued random variable jointly distributed with $\porAmpPuzz$. The following estimates hold.
		\begin{enumerate}[label=(\roman*)]
			\item $|\E[\porAmpDist'(\porAmpPuzz,\tilde\porAmpWit)]-\E[\porAmpDist'(\porAmpPuzz,2^{\porAmpDist})]|\leq\kappa'\,O(\sigma)$;
			\item $\porKL(\porAmpPuzz,\porAmpSol\|\porAmpPuzz,\tilde\porAmpWit)\leq\porKL(\porAmpPuzz,\porAmpSol\|\porAmpPuzz,2^{\porAmpDist})+O(\sigma)$;
			\item $|\vne(\tilde\porAmpWit\mid\porAmpPuzz)-\vne(2^{\porAmpDist}\mid\porAmpPuzz)|\leq(\vne(2^{\porAmpDist}\mid\porAmpPuzz)+1)\,O(\sigma)$;
			\item each of $\vne(2^{\porAmpDist}\mid\porAmpPuzz)$, $\porAmpAdv_{\porAmpDist}((\porAmpPuzz,\porAmpSol),(\porAmpPuzz,2^{\porAmpDist}))$ and $\porKL(\porAmpPuzz,\porAmpSol\|\porAmpPuzz,2^{\porAmpDist})+\vne(\porAmpSol\mid\porAmpPuzz)$ can be estimated, using samples of $(\porAmpPuzz,\porAmpSol)$, to within $O(\sigma(\porAmpBound+\log|\porAmpAlphabet|))$ with failure probability at most $\gamma$. The running time is polynomial in the bit lengths of the parameters, $\porSecurityParameter$, $|\porAmpAlphabet|$, $\porAmpBound$, $1/\sigma$, $\log(1/\gamma)$, the running time of $\tilde\porAmpDist$ and the cost of drawing one honest sample.
		\end{enumerate}
	\end{lemma}
	The estimation lemma replaces [Lemma~A.3].
	That lemma fixes the coin tosses of $\tilde\porAmpDist$ once, so that a single deterministic estimate is accurate at all inputs simultaneously.
	In the quantum setting we estimate each requested value afresh.
	\begin{proof}
		Fix $y$, and let $G_y$ be the event that all $|\porAmpAlphabet|$ averages are within $\sigma$ of $\tilde\porAmpDist(y,\cdot)$.
		Hoeffding's inequality and a union bound give $\eta_y:=\Pr[\neg G_y]\leq\eta$.
		On $G_y$ the computed numbers $P(y,b)$ satisfy $|\log P(y,b)-\porAmpDist(y,b)|=O(\sigma)$.
		Every average lies in $[0,\porAmpBound]$, on $G_y$ or not, so $P(y,b)\in[1/2,2^{\porAmpBound}+1/2]$ and $\pi(b\mid y)\geq2^{-\porAmpBound-2}/|\porAmpAlphabet|$ for every $b$.
		The rounding therefore removes at most $2^{-u}\leq(\sigma/4)\,\pi(b\mid y)$ from each symbol and adds at most $|\porAmpAlphabet|2^{-u}\leq(\sigma/8)\,\pi(b\mid y)$ to a maximal symbol, whose probability is at least $1/|\porAmpAlphabet|$.
		It multiplies every probability by a factor in $[2^{-\sigma},2^{\sigma}]$, and every rounded probability is at least $2^{-\porAmpBound-3}/|\porAmpAlphabet|$.
		Let $C(\cdot\mid y)$ denote the rounded distribution for the realized estimates.
		On $G_y$, normalization and rounding therefore give
		\begin{equation*}
			C(a\mid y)\in 2^{\porAmpDist}(a\mid y)\,2^{\pm O(\sigma)} \; ,
			\qquad
			\left|\log\frac1{C(a\mid y)}-\log\frac1{2^{\porAmpDist}(a\mid y)}\right|=O(\sigma) \; .
		\end{equation*}
		Averaging over the estimation randomness gives $\tilde\porAmpWit(\cdot\mid y)=(1-\eta_y)\,G(\cdot\mid y)+\eta_y\,R(\cdot\mid y)$, where $G$ is the law of the sampled symbol conditioned on $G_y$ and satisfies the same pointwise bounds, and $R$ is the law on failure (arbitrary if $\eta_y=0$).

		Item~(i) follows from $\sum_a|\tilde\porAmpWit(a\mid y)-2^{\porAmpDist}(a\mid y)|\leq O(\sigma)+2\eta$.
		Item~(ii) follows from $\tilde\porAmpWit(a\mid y)\geq(1-\eta)G(a\mid y)$, which gives $\log\frac1{\tilde\porAmpWit(a\mid y)}\leq\log\frac1{2^{\porAmpDist}(a\mid y)}+O(\sigma)+2\eta$.
		For item~(iii), use
		\begin{equation*}
			(1-\eta_y)\vne(G(\cdot\mid y))\leq\vne(\tilde\porAmpWit(\cdot\mid y))\leq\vne(G(\cdot\mid y))+\eta_y\log|\porAmpAlphabet|+h_{\mathrm b}(\eta_y) \; .
		\end{equation*}
		The pointwise bounds give $|\vne(G(\cdot\mid y))-\vne(2^{\porAmpDist}(\cdot\mid y))|\leq(\vne(2^{\porAmpDist}(\cdot\mid y))+1)O(\sigma)$, and $\eta\log|\porAmpAlphabet|+h_{\mathrm b}(\eta)=O(\sigma)$ by the choice of $\eta$.

		For item~(iv), (G1) reduces the task to estimating $\vne(2^{\porAmpDist}\mid\porAmpPuzz)$ and the advantage.
		The entropy is estimated by averaging the entropy of $C(\cdot\mid y)$, computed to precision $\sigma$, over fresh samples of $y$ and of the estimation randomness.
		The mean of this average differs from $\vne(2^{\porAmpDist}\mid\porAmpPuzz)$ by at most $(\vne(2^{\porAmpDist}\mid\porAmpPuzz)+1)O(\sigma)+\eta\log|\porAmpAlphabet|$.
		To estimate the advantage, sample $(\porAmpPuzz,\porAmpSol)$ and draw $\tilde\porAmpWit$ on the same puzzle.
		Evaluate $\tilde\porAmpDist$ on the two pairs with fresh independent runs and average the differences.
		Replacing $\porAmpDist$ by $\tilde\porAmpDist$ costs at most $2\sigma$ in the two expectations together, and item~(i) bounds the cost of replacing $2^{\porAmpDist}$ by $\tilde\porAmpWit$ by $\porAmpBound\,O(\sigma)$.
		Hoeffding's inequality for the bounded entropy and score estimates gives the stated accuracy, allocating failure probability $\gamma/2$ to each estimate.
		All ceilings of binary logarithms of positive rationals can be computed by integer comparisons with powers of two.
		The range bound on the scores and the lower bound on the rounded probabilities allow exponentiation and entropy evaluation to the indicated absolute precision in polynomial time.
	\end{proof}
	\paragraph{Approximate KL projection.}
	We adapt the search of [Lemma~3.20] to the estimates of Lemma~\ref{qvz:estimation}.
	Let $0<\sigma_0\leq1$ and $0\leq r\leq\log|\porAmpAlphabet|-\sigma_0$.
	Given a generalized distinguisher $\porAmpDist$ with values in $[0,\porAmpBound]$, take the least power of two $M$ with
	\begin{equation*}
		M\geq 3\porAmpBound(3\ell_{\porAmpAlphabet}+2)/\sigma_0 \; .
	\end{equation*}
	For $\beta=i/M$, $1\leq i\leq M$, estimate $\vne(2^{\beta\porAmpDist}\mid\porAmpPuzz)$ to within $\sigma_0/6$.
	Use Lemma~\ref{qvz:estimation}(iv) with $\sigma=\sigma_0/(c_2(\porAmpBound+\ell_{\porAmpAlphabet}))$ for a sufficiently large integer $c_2$, dividing the failure budget equally among the $M$ estimates.
	Return any $\beta$ whose estimate lies in $[r+\sigma_0/6,r+5\sigma_0/6]$, or $\beta=1$ if the search fails.

	Assume all estimates are accurate to within $\sigma_0/6$.
	If the search succeeds, then $r\leq\vne(2^{\beta\porAmpDist}\mid\porAmpPuzz)\leq r+\sigma_0$.
	If $\vne(2^{\porAmpDist}\mid\porAmpPuzz)<r$, the entropy starts at $\log|\porAmpAlphabet|\geq r+\sigma_0$ for $\beta=0$ and ends below $r$ for $\beta=1$.
	By the explicit bound in Section~\ref{qvz:perturbation}, adjacent entropies differ by at most $(3\ell_{\porAmpAlphabet}+2)\porAmpBound/M\leq\sigma_0/3$.
	The first grid point with entropy at most $r+2\sigma_0/3$ then has entropy at least $r+\sigma_0/3$, so its estimate passes the test.
	Thus if the search fails, $\vne(2^{\porAmpDist}\mid\porAmpPuzz)\geq r$.
	In either case $(\porAmpPuzz,2^{\beta\porAmpDist})\in\porAmpBall_r$.

	We verify the KL guarantee directly, since the search may return $\beta<1$ even when $\vne(2^{\porAmpDist}\mid\porAmpPuzz)>r$.
	Write $P=2^{\porAmpDist}$ and $Q=2^{\beta\porAmpDist}$.
	If the search fails, $Q=P$.
	Otherwise fix any $(\porAmpPuzz,\porAmpWit)\in\porAmpBall_r$.
	Since $Q(a\mid y)$ is proportional to $P(a\mid y)^\beta$, the difference
	$\log Q(a\mid y)-\beta\log P(a\mid y)$ depends only on $y$.
	Thus it has the same expectation under $(\porAmpPuzz,\porAmpWit)$ and $(\porAmpPuzz,Q)$.
	Expanding the divergences gives
	\begin{align*}
		\porKL_{\porAmpPuzz}(\porAmpWit\|Q)
		&=\beta\porKL_{\porAmpPuzz}(\porAmpWit\|P)-\beta\porKL_{\porAmpPuzz}(Q\|P)
		+(1-\beta)\bigl(\vne(Q\mid\porAmpPuzz)-\vne(\porAmpWit\mid\porAmpPuzz)\bigr)\\
		&\leq\beta\porKL_{\porAmpPuzz}(\porAmpWit\|P)+(1-\beta)\sigma_0
		\leq\porKL_{\porAmpPuzz}(\porAmpWit\|P)+\sigma_0 \; .
	\end{align*}
	The inequalities use nonnegativity of KL divergence, $0<\beta\leq1$ and
	$\vne(Q\mid\porAmpPuzz)-\vne(\porAmpWit\mid\porAmpPuzz)\leq(r+\sigma_0)-r=\sigma_0$.
	Hence in both cases $Q$ is a $\sigma_0$-approximate KL projection of $P$ onto $\porAmpBall_r$.

	\subsection{Proof of Theorem~\ref{qvz:theorem}}
	\paragraph{Negation.}
		Suppose the conclusion of Theorem~\ref{qvz:theorem} fails for an admissible oracle test $\porAmpDist$ and a constant $c$.
		We may increase $c$ to a positive integer since this only tightens both requirements on the witness. Put $\epsilon=\porSecurityParameter^{-c}$.
		Let $N$ be the set of security parameters at which, writing $\porAmpOracle=\porAmpOracle_{\porAmpPuzz,\porAmpSol,\porAmpWit}$ for each witness,
		\begin{equation*}
			|\porAmpAdv_{\porAmpDist^{\porAmpOracle}}((\porAmpPuzz,\porAmpSol),(\porAmpPuzz,\porAmpWit))|>\epsilon
			\quad\text{for every }\porAmpWit\text{ with }\vne(\porAmpWit\mid\porAmpPuzz)\geq\vne(\porAmpSol\mid\porAmpPuzz)+\porAmpGap-\epsilon \; .
		\end{equation*}
		The set $N$ is infinite, since otherwise choosing a witness at each sufficiently large $\porSecurityParameter$ would give a family satisfying the definition.
		For every $\porSecurityParameter\in N$ we have $\porAmpGap>\epsilon$. Indeed, if $\porAmpGap\leq\epsilon$, then $\porAmpWit=\porAmpSol$ meets the entropy requirement and gives advantage zero with the same oracle in both experiments.
		To bound the honest entropy, consider a sampler which tries up to $\porSecurityParameter$ times to draw a uniform $\ell_{\porAmpAlphabet}$-bit integer smaller than $q$.
		It outputs the first successful draw and defaults to zero if all attempts fail.
		Each attempt succeeds with probability at least $1/2$, so every symbol has probability at least $(1-2^{-\porSecurityParameter})/q$.
		KL-hardness against this sampler therefore gives, for all sufficiently large $\porSecurityParameter$,
		\begin{equation*}
			\porAmpGap\leq\log|\porAmpAlphabet|-\vne(\porAmpSol\mid\porAmpPuzz)-\log(1-2^{-\porSecurityParameter})
			\leq\log|\porAmpAlphabet|-\vne(\porAmpSol\mid\porAmpPuzz)+2^{2-\porSecurityParameter} \; .
		\end{equation*}

	\paragraph{Finding a universal distinguisher.}
		Set $\epsilon'=\epsilon/4$ and let $\theta$ be the largest power of two at most $\epsilon'/8$.
		Let $S$ be the least power of two with $S\geq\ell_{\porAmpAlphabet}/\theta^2$ and set
		\begin{equation*}
			\porAmpBound=\max\{2S\theta,12\ell_{\porAmpAlphabet}/\epsilon\} \; ,
			\qquad
			\gamma=\frac{\epsilon}{16(\porAmpBound+3+\ell_{\porAmpAlphabet})} \; ,
			\qquad
			\gamma'=\frac{\gamma}{6S} \; .
		\end{equation*}
		Here $\porAmpBound$ is an integer upper bound on all the scores used below, and $\porAmpBound=O(\ell_{\porAmpAlphabet}/\epsilon)$.
		Choose a sufficiently large integer $c_1\geq6$ for the sampler grid below, then take $c_2$ sufficiently large compared with $c_1$.
		Use the rational estimation parameters
		\begin{equation*}
			\sigma_{\mathrm{resp}}=\frac{\epsilon}{c_2\ell_{\porAmpAlphabet}} \; ,
			\qquad
			\sigma_{\mathrm{proj}}=\frac{\theta^2}{c_2(\porAmpBound+\ell_{\porAmpAlphabet})} \; ,
			\qquad
			\sigma_{\mathrm{sel}}=\frac{\epsilon}{c_2(\porAmpBound+\ell_{\porAmpAlphabet})} \; .
		\end{equation*}
		Their reciprocals are polynomially bounded. Where a dyadic precision is needed, we round down to the largest power of two at most the indicated tolerance, losing at most a factor of two in the reciprocal.

		For the analysis fix $\porSecurityParameter\in N$ and a radius $r$ with $\vne(\porAmpSol\mid\porAmpPuzz)+\porAmpGap-\epsilon/2\leq r\leq\log|\porAmpAlphabet|-\theta^2$.
		We maintain functions $\porAmpDist_j\geq0$, implemented by generalized distinguishers, with $\porAmpDist_1=0$ and $P_j=2^{\porAmpDist_j}$ as in (G5).
		At each round $j=1,\ldots,S$, condition the analysis on any fixed successful history of the preceding rounds. Then $(\porAmpPuzz,P_j)\in\porAmpBall_r$, initially because $P_1$ is uniform.
		\begin{enumerate}[label=(\alph*)]
			\item \emph{Response.} Let $\tilde\porAmpWit$ be the random variable of Lemma~\ref{qvz:estimation} for $\porAmpDist_j$, with $\sigma=\sigma_{\mathrm{resp}}$. Then $\vne(\tilde\porAmpWit\mid\porAmpPuzz)\geq\vne(2^{\porAmpDist_j}\mid\porAmpPuzz)-\epsilon/4\geq\vne(\porAmpSol\mid\porAmpPuzz)+\porAmpGap-\epsilon$.

			Let $m'$ be the least power of two satisfying
			\begin{equation*}
				m'\geq\frac{72}{\epsilon^2}\big(\ell_{\porAmpPuzz}+\ell_{\porAmpAlphabet}+\lceil\log_2(2/\gamma')\rceil\big) \; .
			\end{equation*}
			Draw $m'$ independent classical oracle transcripts $\Pi_1,\ldots,\Pi_{m'}$.
			Each consists of independent samples of $(\porAmpPuzz,\porAmpSol,\tilde\porAmpWit)$ up to a polynomial upper bound on the number of queries made by $\porAmpDist$. A run that stops early ignores the unused answers.
			Let
			\begin{equation*}
				W^{(j)}(y,a)=\frac1{m'}\sum_I\Pr[\porAmpDist\text{ accepts }(y,a)\text{ with oracle answers }\Pi_I] \; ,
			\end{equation*}
			the probability being over the internal randomness of $\porAmpDist$ and, for the quantum-advice class, a fresh copy of its advice. The stored data consist solely of the classical transcripts. Each evaluation uses a fresh run of $\porAmpDist$.

			For fixed $(y,a)$ the summands are independent, lie in $[0,1]$ and have mean $\porAmpDist^{\porAmpOracle}(y,a)$ for $\porAmpOracle=\porAmpOracle_{\porAmpPuzz,\porAmpSol,\tilde\porAmpWit}$.
			Hoeffding's inequality and a union bound over the encoded inputs give
			\begin{equation*}
				\Pr\!\left[\|W^{(j)}-\porAmpDist^{\porAmpOracle}\|_\infty>\epsilon/12\right]
				\leq 2^{\ell_{\porAmpPuzz}+1}|\porAmpAlphabet|\exp(-m'\epsilon^2/72)\leq\gamma' \; .
			\end{equation*}

			Since $\porSecurityParameter\in N$, $|\porAmpAdv_{\porAmpDist^{\porAmpOracle}}((\porAmpPuzz,\porAmpSol),(\porAmpPuzz,\tilde\porAmpWit))|>\epsilon$.
			On the concentration event, replacing $\porAmpDist^{\porAmpOracle}$ by $W^{(j)}$ changes each expectation by at most $\epsilon/12$, leaving absolute advantage greater than $5\epsilon/6$.
			Estimate this signed advantage on fresh samples and independent runs to within $\epsilon/12$ with failure probability at most $\gamma'$.
			If the estimate is negative, replace $W^{(j)}$ by $1-W^{(j)}$.
			When both estimates succeed, Lemma~\ref{qvz:estimation}(i) with $\kappa'=1$ gives
			\begin{equation*}
				\porAmpAdv_{W^{(j)}}((\porAmpPuzz,\porAmpSol),(\porAmpPuzz,P_j))
				\geq5\epsilon/6-O(\sigma_{\mathrm{resp}})\geq\epsilon' \; .
			\end{equation*}
			\item \emph{Update.} Set $\porAmpDist'_j=\porAmpDist_j+\theta W^{(j)}$, so that $2^{\porAmpDist'_j}=P'_j$ in (G5).
			\item \emph{Projection.} Apply the projection search above with $\sigma_0=\theta^2$ and failure budget $\gamma'$.
			The choice $\sigma_{\mathrm{proj}}$ gives entropy estimates of accuracy $O(\theta^2/c_2)\leq\theta^2/6$.
			For the returned $\beta_{j+1}$ put $\porAmpDist_{j+1}=\beta_{j+1}\porAmpDist'_j$.
			With probability at least $1-\gamma'$, $(\porAmpPuzz,2^{\porAmpDist_{j+1}})$ is a $\theta^2$-approximate KL projection of $(\porAmpPuzz,P'_j)$ onto $\porAmpBall_r$ and hence belongs to $\porAmpBall_r$ by (G3).
			Each $\beta_{j+1}$ is dyadic with $O(\log(\porAmpBound\ell_{\porAmpAlphabet}/\theta^2))$ bits.
		\end{enumerate}
		Each $\porAmpDist_j$ is a nonnegative combination $\sum_iw_iW^{(i)}$ whose weights are products of $\theta$ and the dyadic $\beta$'s, hence dyadic rationals with polynomially many bits, of total size at most $S\theta$.
		If $\sum_iw_i=0$, as for $\porAmpDist_1$, the generalized distinguisher simply outputs $0$.
		Otherwise, let $\Omega_j$ be the least power of two with $\Omega_j\geq\sum_iw_i$, so that $\Omega_j\leq2S\theta\leq\porAmpBound$.
		The generalized distinguisher for $\porAmpDist_j$ selects $i$ with probability $w_i/\Omega_j$, and selects nothing with the remaining probability $1-\sum_iw_i/\Omega_j$.
		These probabilities are dyadic, so the selection uses polynomially many fair coins and is exact.
		If $i$ is selected, it runs $W^{(i)}$ once and outputs $\Omega_j$ times its output. Otherwise it outputs $0$.
		Its expected output is $\sum_i(w_i/\Omega_j)\,\Omega_jW^{(i)}=\porAmpDist_j$ exactly.
		In turn, $W^{(i)}$ chooses $I\in[m']$ uniformly, which is exact because $m'$ is a power of two, and runs $\porAmpDist$ once with oracle answers $\Pi_I$, complementing the output if $W^{(i)}$ was replaced by $1-W^{(i)}$.
		The same construction implements $\porAmpDist'_j$ and $\beta\porAmpDist'_j$ by rescaling the output. To implement $kW^*_r$ below, choose $j\in[S]$ uniformly and multiply the output of $W^{(j)}$ by the rational grid value $k$.
		Given any successful history, the probability that at least one of the three estimates (concentration, sign or projection) fails in the next round is at most $3\gamma'$.
		A union bound over first failures gives success in all rounds with probability at least $1-3S\gamma'=1-\gamma/2$.
		Then (G5) gives, for $W^*_r=S^{-1}\sum_{j=1}^S W^{(j)}$ and every $(\porAmpPuzz,\porAmpWit)\in\porAmpBall_r$,
		\begin{equation*}
			\porAmpAdv_{W^*_r}((\porAmpPuzz,\porAmpSol),(\porAmpPuzz,\porAmpWit))
			\geq\epsilon'-3\theta\geq\epsilon'/2 \; .
		\end{equation*}

	\paragraph{The sampler.}
		In steps~1 and~2, $\porReverseSampler$ constructs the list and selects a distinguisher using fresh samples and runs independent of the input puzzle $y$.
		Only step~3 uses $y$.
		\begin{enumerate}
			\item For every radius $r=i\epsilon/c_1$ with $0\leq i\leq c_1\ell_{\porAmpAlphabet}/\epsilon$, run the construction above to obtain $W^*_r$. Add $kW^*_r$ to a list $L$ for every $k=i'\epsilon/c_1$ with $0\leq i'\leq12c_1\ell_{\porAmpAlphabet}/\epsilon^2$, so that $k\leq3\ell_{\porAmpAlphabet}/\epsilon'\leq\porAmpBound$.
			\item For every $\porAmpDist'\in L$, estimate $\porKL(\porAmpPuzz,\porAmpSol\|\porAmpPuzz,2^{\porAmpDist'})+\vne(\porAmpSol\mid\porAmpPuzz)$ by Lemma~\ref{qvz:estimation}(iv), with parameter $\sigma_{\mathrm{sel}}$ and failure probability $\gamma/(2|L|)$, and select the minimizer $\tilde\porAmpDist$.
			\item On input $y$, use fresh randomness and advice copies to sample from the rounded law of Lemma~\ref{qvz:estimation} for $\tilde\porAmpDist$ with $\sigma=\epsilon/c_1$.
		\end{enumerate}
		The same bounded search runs at every grid radius, without testing membership in $N$ or computing the true entropy.
		For $r>\log|\porAmpAlphabet|-\theta^2$ the projection guarantee need not hold, but the search still returns a $\beta$ and the resulting $W^*_r$ takes values in $[0,1]$.
		Condition on the constructed list. Every candidate has values in $[0,\porAmpBound]$, so the estimates of step~2 have accuracy $O(\sigma_{\mathrm{sel}}(\porAmpBound+\log|\porAmpAlphabet|))\leq\epsilon/c_1$ simultaneously with probability at least $1-\gamma/2$ by a union bound.

		Now take any sufficiently large $\porSecurityParameter\in N$.
		Since $\porAmpGap>\epsilon$ and $c_1\geq6$, the grid of spacing $\epsilon/c_1$ contains a radius
		\begin{equation*}
			r\in[\vne(\porAmpSol\mid\porAmpPuzz)+\porAmpGap-\epsilon/2,\,
			\vne(\porAmpSol\mid\porAmpPuzz)+\porAmpGap-\epsilon/3] \; .
		\end{equation*}
		The upper endpoint is at most $\log|\porAmpAlphabet|-\epsilon/3+2^{2-\porSecurityParameter}\leq\log|\porAmpAlphabet|-\epsilon/6<\log|\porAmpAlphabet|-\theta^2$ by the bound in the negation step.
		Thus with probability at least $1-\gamma$, all rounds at this one radius succeed and all estimates in step~2 have the stated accuracy.

		On this event put $\delta'=\porAmpGap-\epsilon/3>0$.
		Every witness with entropy at least $\vne(\porAmpSol\mid\porAmpPuzz)+\delta'$ lies in $\porAmpBall_r$, so the advantage of $W^*_r$ against it is at least $\epsilon'/2>\epsilon'/3$.
		Apply (G2) with distinguishing threshold $\epsilon'/3$ to obtain $k^*\in[0,3\log|\porAmpAlphabet|/\epsilon']$ with
		$\porKL_{\porAmpPuzz}(\porAmpSol\|2^{k^*W^*_r})\leq\porAmpGap-\epsilon/3$.
		Rounding $k^*$ to the nearest grid value increases this divergence by at most $2\epsilon/c_1$ by (G4), since $0\leq W^*_r\leq1$.
		The term $\vne(\porAmpSol\mid\porAmpPuzz)$ is common to all scores in step~2, so minimizing the estimates costs at most another $2\epsilon/c_1$ in divergence.

		Let $R$ denote the classical data generated in steps~1 and~2, and let $\porReverseSampler_R$ be the randomized sampler in step~3 for those data.
		By Lemma~\ref{qvz:estimation}(ii), on the event above
		\begin{equation*}
			\porKL_{\porAmpPuzz}(\porAmpSol\|\porReverseSampler_R(\porAmpPuzz))
			\leq\porAmpGap-\epsilon/3+O(\epsilon/c_1)\leq\porAmpGap-\epsilon/4
		\end{equation*}
		for sufficiently large $c_1$.
		For every realization of $R$, even on failure, the rounding bound in Lemma~\ref{qvz:estimation} gives each symbol probability at least $2^{-\porAmpBound-3}/|\porAmpAlphabet|$.
		The divergence is therefore always at most $\porAmpBound+3+\ell_{\porAmpAlphabet}$.
		Since $R$ is independent of $\porAmpPuzz$, the joint output law is the mixture of the joint laws for fixed $R$.
		By convexity of KL and our choice of $\gamma$,
		\begin{align*}
			\porKL_{\porAmpPuzz}(\porAmpSol\|\porReverseSampler(\porAmpPuzz))
			&\leq \E_R\!\left[\porKL_{\porAmpPuzz}(\porAmpSol\|\porReverseSampler_R(\porAmpPuzz))\right]\\
			&\leq\porAmpGap-\epsilon/4+\gamma(\porAmpBound+3+\ell_{\porAmpAlphabet})\\
			&=\porAmpGap-3\epsilon/16<\porAmpGap \; .
		\end{align*}
		This contradicts KL-hardness on the infinite set $N$.
		The sampler replaces the predictor of [Theorem~3.21], because a quantum predictor's values at different inputs come from independent runs and do not form a single random function.

	\paragraph{Resources.}
		All counts are polynomial in $\porSecurityParameter$, $|\porAmpAlphabet|$ and $1/\epsilon$, and every implemented distinguisher makes at most one run of $\porAmpDist$.
		For the quantum-advice class, $\porReverseSampler$ receives as many independent copies of the advice of $\porAmpDist$ as it makes runs.
		The advice bound can be chosen in advance by taking a worst-case polynomial upper bound on the number of calls and discarding unused copies.
		The uniform reduction uses only the joint sampler, classical arithmetic and fresh runs of the given test.
		The circuit reduction uses the same operations with polynomial overhead.
		\hfill$\square$

	\subsection{Why the entropy bound in (G4) requires a small perturbation}\label{qvz:perturbation}
		\cite[Lemma~A.4]{VZ12} states the entropy bound in (G4) for arbitrary generalized distinguishers without specifying the range of $\sigma$.
		Its proof invokes~\cite[Lemma~A.3]{VZ12}, whose proof uses $2^{O(\sigma)}-1=O(\sigma)$.
		This estimate holds as $\sigma\to0$.
		We give a counterexample to interpreting the entropy bound with a universal implied constant for all $\sigma$, and then prove the bound for $\sigma\leq1$.

		\paragraph{Counterexample.}
			Let $\porAmpPuzz$ be constant and $\porAmpAlphabet=\{0,1,\ldots,2^m\}$.
			Consider two deterministic generalized distinguishers that both output $0$ on every nonzero symbol.
			On the symbol $0$ they output $\porAmpDist_1(y,0)=m$ and $\porAmpDist_2(y,0)=m+\log m$, respectively.
			Thus $\sigma=\log m$.
			We may take $m$ to be a power of two and $\porSecurityParameter=2^m$, so both outputs are integers and the alphabet has size $\porSecurityParameter+1$.

			For either distinguisher the $2^m$ nonzero symbols each have weight $1$, hence total weight $2^m$.
			The symbol $0$ has weight $2^m$ under the first distinguisher and $m2^m$ under the second.
			Normalizing gives
			\begin{equation*}
				\Pr[2^{\porAmpDist_1}\neq0]=\frac{2^m}{2^m+2^m}=\frac12 \; ,\qquad
				\Pr[2^{\porAmpDist_2}\neq0]=\frac{2^m}{m2^m+2^m}=\frac1{m+1} \; .
			\end{equation*}
			Conditioned on a nonzero outcome, each candidate is uniform on $2^m$ symbols.
			Writing $p$ for the probability of a nonzero outcome, the chain rule therefore gives entropy $h_{\mathrm b}(p)+pm$.
			In particular,
			\begin{equation*}
				\vne(2^{\porAmpDist_1}\mid\porAmpPuzz)=1+\frac m2 \; ,\qquad
				\vne(2^{\porAmpDist_2}\mid\porAmpPuzz)=h_{\mathrm b}\!\left(\frac1{m+1}\right)+\frac m{m+1}\leq2 \; .
			\end{equation*}
			The entropy difference grows as $\Theta(m)$, whereas the right-hand side of the unrestricted bound would be $O(\log m)$.

		\paragraph{Proof of (G4).}
			Write $P_i(a\mid y)=\Pr[2^{\porAmpDist_i}=a\mid\porAmpPuzz=y]$ and $H_i=\vne(2^{\porAmpDist_i}\mid\porAmpPuzz)$.
			For each $y$, the two weights of any symbol differ by a factor of at most $2^\sigma$, and the same holds for their normalizing sums.
			Hence $2^{-2\sigma}\leq P_1(a\mid y)/P_2(a\mid y)\leq2^{2\sigma}$.
			Averaging the log ratio over $(\porAmpPuzz,\porAmpSol)$ gives the KL bound in (G4).
			For the entropy bound, expand
			\begin{align*}
				H_1-H_2
				&=\E_{y\leftarrow\porAmpPuzz}\sum_a\big(P_1(a\mid y)-P_2(a\mid y)\big)\log\frac1{P_2(a\mid y)}\\
				&\quad-\porKL(\porAmpPuzz,2^{\porAmpDist_1}\|\porAmpPuzz,2^{\porAmpDist_2}) \; .
			\end{align*}
			The ratio bounds give $|P_1(a\mid y)-P_2(a\mid y)|\leq(2^{2\sigma}-1)P_2(a\mid y)$ and bound the last term in absolute value by $2\sigma$.
			Thus $|H_1-H_2|\leq(2^{2\sigma}-1)H_2+2\sigma$.
			For $0\leq\sigma\leq1$, convexity gives $2^{2\sigma}-1\leq3\sigma$, proving (G4).